\documentclass[11pt,a4paper]{article}
\usepackage[T1]{fontenc}
\usepackage[utf8]{inputenc}
\usepackage{lmodern}
\usepackage{amsmath,amssymb,amsthm,mathtools}
\usepackage[nopatch=footnote]{microtype}
\usepackage[margin=27mm,top=24mm,bottom=26mm]{geometry}
\usepackage{booktabs,array,tabularx}
\usepackage{xcolor}
\usepackage{tcolorbox}

\definecolor{newrevisionpurple}{RGB}{117,50,160}

\usepackage{placeins}
\usepackage[hidelinks,unicode]{hyperref}
\usepackage{bookmark}
\usepackage{setspace}
\usepackage{comment}
\usepackage{tikz}
\usetikzlibrary{arrows.meta}
\hypersetup{pdftitle={The excitation spectrum of the strongly coupled polaron},pdfsubject={Fixed-index zero-momentum excitations; direct Gaussian-lift comparison}}
\numberwithin{equation}{section}
\newtheorem{theorem}{Theorem}[section]
\newtheorem{lemma}[theorem]{Lemma}
\newtheorem{proposition}[theorem]{Proposition}
\newtheorem{corollary}[theorem]{Corollary}
\theoremstyle{remark}
\newtheorem{remark}[theorem]{Remark}
\DeclareMathOperator{\Tr}{Tr}
\DeclareMathOperator{\Ran}{Ran}
\DeclareMathOperator{\Lip}{Lip}
\DeclareMathOperator{\Rea}{Re}
\newcommand{\R}{\mathbb R}
\newcommand{\F}{\mathcal F}
\newcommand{\Q}{\mathcal Q}

\newcommand{\E}{\mathbb E}
\newcommand{\Prob}{\mathbb P}
\newcommand{\one}{\mathbf 1}
\newcommand{\BL}{\mathrm{BL}^{*}}
\newcommand{\dd}{\,\mathrm d}
\newcommand{\ip}[2]{\langle #1,#2\rangle}
\newcommand{\norm}[1]{\lVert #1\rVert}
\newcommand{\abs}[1]{\lvert #1\rvert}
\allowdisplaybreaks[2]
\title{\Huge The excitation spectrum of the\\ strongly coupled polaron}
\author{David Mitrouskas\thanks{{david.mitrouskas@gmail.com}}}
\date{}
\begin{document}
\begingroup
\makeatletter
\renewcommand{\@fnsymbol}[1]{}
\makeatother
\endgroup
\frenchspacing
\begin{spacing}{1.1}
\maketitle
\vspace{-8mm}
\begin{abstract}
We prove two-term strong-coupling asymptotics for the excited eigenvalues of the Fröhlich Hamiltonian at zero total momentum. The existence of these eigenvalues and the corresponding upper bounds were established in [Pure Appl. Anal. 5 (2023)]. Here we derive the matching lower bounds. The second-order terms are determined by the Bogoliubov correction to the ground-state energy and the internal excitation energies obtained by quantizing the nonzero modes of the Hessian of the classical Pekar functional. Translation invariance gives rise to three zero modes of this Hessian, which generate continuous spectrum in the associated quadratic field operator and prevent its min-max values from resolving the internal excitation energies. To overcome this difficulty, we introduce a collective center coordinate for the phonons and construct a Gaussian lift from fiber states to electron-field states. Combining this construction with the semiclassical results of [Commun. Math. Phys. 404 (2023)], we establish concentration of lifted low-energy states around the centered Pekar minimizer and use this to derive a coercive quadratic lower bound. Together with a sharp evaluation of the energy cost of the lift, this gives the predicted eigenvalue asymptotics.
\end{abstract}
\vspace{-8mm}
\end{spacing}

\begin{spacing}{0.8}
\setcounter{tocdepth}{1}
\tableofcontents
\end{spacing}

\begin{spacing}{1.05}
\section{Introduction and main result}\label{sec:introduction}

The Fr\"ohlich polaron is a model of a quantum particle coupled to a bosonic quantum field. Physically, it describes an electron moving through a polar crystal, where the latter is represented by
a continuous field of optical phonons with constant dispersion relation \cite{Frohlich}. Let
\begin{align}\label{eq:spaces}
\F
&=
\F\bigl(L^2(\R^3)\bigr)
=
\bigoplus_{n=0}^{\infty}L^2_{\rm sym}(\R^{3n})
\end{align}
denote the bosonic Fock space over $L^2(\R^3)$, and consider the Hilbert space
\begin{align}
\mathcal H
&=
L^2(\R^3_x)\otimes\F,
\end{align}
where $x$ denotes the electron coordinate. We call $\mathcal H$ the electron-field space.

In strong-coupling units, with $\alpha>0$ denoting the coupling constant,
the Fr\"ohlich Hamiltonian, which acts on the electron-field space, is given by
\begin{align}\label{eq:model}
H_\alpha
&=
-\Delta_x+\alpha^{-2}N-\alpha^{-1}\Phi(v_x),
\end{align}
where
\begin{align}\label{eq:form:factor}
v_x(y)
&=
v(x-y),\qquad \qquad \qquad
v(y) =
\frac{1}{2\pi^2|y|^2}.
\end{align}
Here $N=\mathrm d\Gamma(I)$ is the phonon number operator and
\begin{align}
\Phi(f)
=
a^*(f)+a(f)
\end{align}
denotes the field operator. The creation and annihilation operators satisfy
the usual canonical commutation relations
$[a(f),a^*(g)]=\ip{f}{g}$ and $[a(f),a(g)]=0$.
Since $v_x\notin L^2(\R^3)$, the $x$-dependent field operator $\Phi(v_x)$
is understood in the sense of quadratic forms. The Lieb--Yamazaki
commutator argument \cite{LiebYamazaki}, recalled in Appendix \ref{app:weighted-maps}, yields the required form bounds and
allows one to define $H_\alpha$ as a lower-bounded self-adjoint operator with
form domain
\begin{align}
\mathcal Q(H_\alpha)
&=D(|\nabla_x|)\cap D(N^{1/2})
\subset\mathcal H.
\end{align}
We refer to \cite{GriesemerWuensch} for a detailed discussion.

An important feature of the Fr\"ohlich Hamiltonian is its translation
invariance. Simultaneous spatial translations of the electron and the
phonon field leave the Hamiltonian unchanged. The generator of these joint
translations is the total momentum operator
\begin{align}
\widehat P
=
-i\nabla_x+P_f
\qquad \text{with} \qquad
P_f=\textnormal{d}\Gamma(-i\nabla).
\end{align}
Since each component of the total momentum commutes with the Hamiltonian $H_\alpha$, one can define the
joint energy-momentum spectrum $\sigma(H_\alpha,\widehat P)$, which is
conveniently characterized through the fiber decomposition of $H_\alpha$.  This decomposition is obtained by the Lee--Low--Pines transformation
$U=F_{x\mapsto p}\circ e^{iP_f x}$, where $F_{x\mapsto p}$ denotes the
Fourier transform in the electron coordinate. The transformation $U$ maps
$\mathcal H$ unitarily onto $\int_{\R^3}^{\oplus}\F\,\dd P$, and
\begin{align}\label{eq:fibers}
U H_\alpha U^*
&=
\int_{\R^3}^{\oplus}H_\alpha(P)\,\dd P,
\end{align}
where the fiber Hamiltonians are given by
\begin{align} \label{def:fiber:Ham}
H_\alpha(P)
&=
(P-P_f)^2+\alpha^{-2}N-\alpha^{-1}\Phi(v),
\qquad P\in\R^3.
\end{align}
Each fiber Hamiltonian acts on $\F$ and has quadratic form
domain
\begin{align}
\mathcal Q(H_\alpha(p))
&=D(|P_f|)\cap D(N^{1/2})
\subset\mathcal F.
\end{align}

In this representation, the energy-momentum spectrum is encoded in the
spectra of the individual fibers:
\begin{align}
\sigma(H_\alpha,\widehat P)
&=
\bigl\{
(E,P)\in\mathbb R\times\mathbb R^3:
E\in\sigma(H_\alpha(P))
\bigr\}.
\end{align}
Writing $E_\alpha(P)=\inf\sigma(H_\alpha(P))$ for the ground-state energy band, it is known that it attains its unique global
minimum at $P=0$. See \cite{LMM,Polzer}. Consequently, the ground-state
energy of the electron-field Hamiltonian coincides with the zero-momentum fiber
energy
\begin{align}
E_\alpha
:=
\inf\sigma(H_\alpha)
&=
\inf_{P\in\R^3}E_\alpha(P)
=
E_\alpha(0).
\end{align}
Moreover, due to the constant dispersion relation of the phonons, the
essential spectrum of the fiber Hamiltonian is independent of $P$ and is
given by
\begin{align}\label{eq:inf:essential}
\sigma_{\rm ess}(H_\alpha(P))
&=
[E_\alpha(0)+\alpha^{-2},\infty)
\end{align}
for every $P\in\mathbb R^3$. We refer to \cite{Moller,LMM}. In particular, for
momenta near $P=0$, the ground-state energy band lies strictly below the essential spectrum. 

This raises the question whether there are further discrete eigenvalues
between $E_\alpha(P)$ and the bottom of the essential spectrum.
This question was answered positively in the strong-coupling regime
in \cite{MS}, where it was shown that the number of excited bound-state energy bands diverges as $\alpha\to\infty$.
The aim of the present work is to determine the asymptotic location of these eigenvalues at zero total momentum. Since the bottom of the essential spectrum lies exactly
$\alpha^{-2}$ above the ground-state energy at $P=0$, the relevant energy scale for the excitations is $\alpha^{-2}$. The upper bounds obtained in \cite{MS} already predict the corresponding asymptotic coefficients. Our main objective is to establish matching lower bounds.

For completeness, we also mention that
the discrete spectrum behaves differently at weak coupling: in this regime, $H_\alpha(0)$ has no discrete eigenvalues other than its ground-state
energy $E_\alpha$. See \cite{Dahlbaek,SeiringerWeak,MitrouskasWeak}.

To place the excited-state problem in its semiclassical context, we first
recall the strong-coupling asymptotics of the ground-state energy. As predicted by Landau and Pekar \cite{LandauPekar,Pekar}, in the
limit $\alpha\to\infty$, the phonon field acquires an effective
description through the classical field energy functional
\begin{align}\label{eq:pekar-energy}
\mathcal E(\eta)
&=
\inf\sigma(-\Delta+V_\eta)+\norm{\eta}^2,
&
V_\eta(x)
&=
-2\,\Re\ip{v_x}{\eta},
\end{align}
and the Pekar energy
\begin{align}\label{eq:Pekar:energy}
e^{\rm Pek}
&=
\inf_{\eta\in L^2(\R^3)}\mathcal E(\eta).
\end{align}
The infimum of $\mathcal E$ is attained at a localized field $\phi$, which is unique modulo spatial
translations \cite{LiebChoquard}. We shall denote by $\phi$ the centered radial minimizer. The convergence of the quantum ground state energy to the semiclassical Pekar energy, $E_\alpha\to e^{\rm Pek}$ as
$\alpha\to\infty$, was first proved by Donsker and Varadhan
\cite{DonskerVaradhan} using a probabilistic formulation based on the
Feynman--Kac formula, with Lieb and Thomas later giving a quantitative
operator-theoretic proof \cite{LiebThomas}.

The classical field energy provides also the starting point for
understanding the next-order correction of $E_\alpha$. Expanding $\mathcal E$ around its
minimizer, one defines for real $\eta\in L^2(\R^3)$, the Hessian of the Pekar field energy at $\phi$ by
\begin{align}\label{eq:field-hessian-expansion-intro}
\mathcal E(\phi+\varepsilon\eta)
&=
e^{\rm Pek}
+
\varepsilon^2\ip{\eta}{(I-K)\eta}
+
o(\varepsilon^2) \qquad \text{as} \qquad
\varepsilon\to0.
\end{align}
An explicit definition of $I-K$ and its spectral properties are given in Section~\ref{sec:Pekar}. Thus, at the classical level, small fluctuations
around the Pekar field are described by the quadratic form associated with
$I-K$.

The next-order quantum correction is obtained by quantizing these quadratic
fluctuations. The corresponding normal-mode frequencies are described by
$\sqrt{I-K}$ and produce a zero-point energy relative to the free phonon
vacuum, given by
\begin{align}\label{eq:cBog}
c_{\rm Bog}
&=
\frac12\Tr\bigl(\sqrt{I-K}-I\bigr).
\end{align}
Since quantum fluctuations around the classical field are of size $\alpha^{-1}$, their
quadratic energy contributes at order $\alpha^{-2}$. Accordingly, the
ground-state energy has the expansion
\begin{align}\label{eq:ground-second-order-intro}
E_\alpha
&=
e^{\rm Pek}
+
\alpha^{-2}c_{\rm Bog}
+
o(\alpha^{-2}),
\end{align}
as predicted many decades ago in the works of Bogoliubov, Tjablikov and Allcock \cite{Bogoliubov,Tjablikov,Allcock}.

Mathematically, the second-order strong-coupling correction was first proved for a confined
polaron model in \cite{FrankSeiringer}, where the confinement removes the
translational degeneracy of the Pekar minimizer. The translation invariant
model, restricted to a fixed-size torus, was treated in \cite{FeliciangeliSeiringer}.
In that setting, the degeneracy of the Pekar minimizer gives rise to three translational zero modes, which can be interpreted as the Goldstone modes associated with the spontaneous breaking of the translation symmetry. The absence of an energy increase along these directions makes the analysis substantially more challenging. For the translation invariant model on $\R^3$,
the two-term upper bound follows as the special case $P=0$ of
\cite{MMS}, while the matching lower bound was established in \cite{BS}.
Together, these results yield \eqref{eq:ground-second-order-intro}.

The zero-point correction \eqref{eq:cBog} describes only the ground-state energy of the
quantized quadratic theory. Excitations of this quadratic theory give
the corresponding second-order corrections to the low-lying eigenvalues. More
precisely, the excitations are obtained by quantizing the nonzero modes
of the Pekar Hessian. Denoting their excitation energies below the one-phonon
threshold by
$0=\Lambda_1<\Lambda_2\leq\Lambda_3\leq\cdots<1$, our main result shows that the low-lying eigenvalues of $H_\alpha(0)$ are obtained by
adding these excitation energies to the zero-point correction. Concretely, for every $n\ge 1$, and as $\alpha \to \infty$, we shall prove that
\begin{align}\label{eq:intro:excitation:spec}
\mu_n(H_\alpha(0))
&=
e^{\rm Pek}
+
\alpha^{-2}\bigl(c_{\rm Bog}+\Lambda_n\bigr)
+
o(\alpha^{-2}).
\end{align}

The main difficulty in proving this result is the non-coercivity of the classical Pekar energy around a minimizer, which is a direct consequence of the three translational zero modes of its Hessian $I-K$. These modes do not describe internal excitations of the phonon cloud. Instead, they are associated with collective translations of the entire polaron. The internal excitation energies $\Lambda_n$ are obtained from the quadratic theory after removing these three zero modes. In the unrestricted quadratic theory, the translational modes give rise to free kinetic operators whose continuous spectrum prevents the min-max values from resolving the internal excitation energies.\footnote{For comparison, in the confined setting, where the zero modes of the Hessian are absent, full asymptotic expansions of the low-energy eigenvalues were obtained in \cite{BrooksMitrouskas}.}

Our strategy is to construct a lift from low-energy fiber states into the electron-field Hilbert space, using a collective center coordinate defined implicitly through the phonon configuration. By localizing this collective coordinate, the lift incurs an energy cost of order $\alpha^{-2}$, so that lifted low-energy fiber states remain in the low-energy regime of the electron-field Hamiltonian. Unlike general low-energy states, however, the lifted states are concentrated around the centered Pekar minimizer $\phi$. With this information,  we obtain quantitative control of the translational degrees of freedom, allowing us to replace the quadratic Bogoliubov operator by a coercive one in which the translational modes have frequency one. In this way, we obtain a quadratic lower bound that resolves the internal excitation energies of the polaron. Section~\ref{sec:roadmap} provides a more detailed roadmap of the proof.

\subsection{Pekar functionals and the field Hessian}
\label{sec:Pekar}

The semiclassical counterpart of the Fr\"ohlich Hamiltonian is described by the energy
\begin{align}\label{eq:pekar-functional}
\mathcal G(u,\eta)
&=
\ip{u}{(-\Delta+V_\eta)u}+\norm{\eta}^2,
\end{align}
where $u\in H^1(\mathbb R^3)$ with
$\norm{u}=1$ and $\eta\in L^2(\mathbb R^3)$ describe the electron and the classical field,
respectively. The potential $V_\eta$, defined in \eqref{eq:pekar-energy}, acts on the electron and is generated by the classical field $\eta$. Minimizing over the field variable gives the usual Pekar--Choquard
functional 
\begin{align}
\mathcal K(u) = 
\int_{\R^3}|\nabla u(x)|^2\dd x
-\frac{1}{4\pi }
\int_{\R^3}\int_{\R^3}
\frac{|u(x)|^2|u(y)|^2}{|x-y|}
\dd x\dd y,
\end{align}
The normalized minimizer of $\mathcal K$ is unique up to translations
and multiplication by a constant phase \cite{LiebChoquard}. We denote by $\psi$ the positive radial minimizer centered at the origin. The Pekar energy \eqref{eq:Pekar:energy} satisfies $e^{\rm Pek} = \mathcal K(\psi)$.

For the present work, it is more convenient to minimize $\mathcal G$ first over the
electron variable. This gives the Pekar field functional \eqref{eq:pekar-energy}, and its centered positive minimizer is given by
\begin{align}\label{eq:pekar}
\phi(y)
&=
\int v_x(y)\psi(x)^2\dd x. 
\end{align}
We further introduce the following electron operators acting on $L^2(\R^3)$
\begin{align}\label{eq:electron}
P
&=
|\psi\rangle\langle\psi|,
&
Q
&=
I-P,
&
A_{\rm el}
&=
-\Delta+V_\phi- \inf\sigma(-\Delta+V_\phi) ,
&
A_Q
&=
QA_{\rm el}Q ,
\end{align}
and use the same notation for the respective tensor extensions to $\mathcal H$. The state $\psi$ is the nondegenerate ground state of $A_{\rm el}$ with
$A_{\rm el}\psi=0$, and there is a spectral gap $g_{\rm el}>0$ such that
$A_Q \geq g_{\rm el} Q $. We write $A_Q^{-1}$ for the inverse of $A_Q$ on $\operatorname{Ran}Q$.

The quadratic fluctuations of the classical field are governed by the
Hessian of the field energy \eqref{eq:pekar-energy} around $\phi$.
On the real subspace $L^2(\R^3;\R)$, it is represented by $I-K$, where
the operator $K$ is defined through
\begin{align}\label{eq:hessian}
\ip{\eta}{K\zeta}
&=
\ip{Q(V_\eta\psi)}
{A_Q^{-1}Q(V_\zeta\psi)},
\qquad
\eta,\zeta\in L^2(\R^3;\R).
\end{align}
We use the same notation $K$ for its complex-linear extension to $L^2(\R^3)$. The operator $I-K$ satisfies \eqref{eq:field-hessian-expansion-intro}, and we call it the Hessian throughout
the paper. The following lemma collects the spectral properties of the Hessian that
will be used throughout the paper.

\begin{lemma}\label{lem:pekar-hessian}
The Hessian satisfies $0\leq I-K\leq I$ and has kernel
\begin{align}\label{eq:pekar-facts}
\ker(I-K)
&=
\operatorname{span}
\{\partial_1\phi,\partial_2\phi,\partial_3\phi\}.
\end{align}
Let $\Pi$ denote the orthogonal projection onto $\ker(I-K)$. Then, 
\begin{align}\label{eq:hessian-gap}
\omega^2
:=
\inf\sigma\!\big(
(I-K)\big|_{\Ran(I-\Pi)}
\big)
&>
0.
\end{align}
Moreover,
\begin{align}\label{eq:hessian-trace}
\Tr\!\big(I-\sqrt{I-K}\big)
&<
\infty.
\end{align}
In particular, $K\in\mathfrak S_1$. The restriction $(I-K)|_{\Ran(I-\Pi)}$ has infinitely many eigenvalues in
$(0,1)$, which can accumulate only at $1$.
\end{lemma}

The properties \eqref{eq:pekar-facts}--\eqref{eq:hessian-trace} are proved
in \cite[Lemma~1.1]{MMS}, with their operator $H^{\mathrm{Pek}}$
corresponding to $I-K$ in our notation. The existence of infinitely many
eigenvalues in $(0,1)$ follows from \cite[Lemma~2.2(v)]{MS}, with the
ultraviolet cutoff used there set to infinity. Finally,
\eqref{eq:hessian-trace} implies $K\in\mathfrak S_1$, since $
K
= (I-\sqrt{I-K})
(I+\sqrt{I-K} ) $,
and the second factor is bounded. Since $K$ is compact, the eigenvalues of
$I-K$ below $1$ can accumulate only at $1$.

We shall use the constants
\begin{align}\label{eq:constants}
c_{\rm Bog}
&=
\frac12\Tr\!\left(\sqrt{I-K}-I\right),
&
G
&=
\norm{\partial_1\phi}^2
=
\frac13\norm{\nabla\phi}^2.
\end{align}
We call $c_{\rm Bog}$ the Bogoliubov correction to the Pekar energy. The
identity defining $G$ follows from the radial symmetry of $\phi$.

\subsection{Internal excitation energies and the main result}
\label{subsec:levels}

The three zero modes do not correspond to internal excitations of the
polaron. We therefore remove these modes and consider the Hessian on
their orthogonal complement. We set
\begin{align}
\label{eq:internal-space}
S_{\rm int}
&=
\sqrt{(I-K)|_{\Ran(I-\Pi)}} \quad \text{and}\quad
\mathbb D_{\rm int}
=
\mathrm d\Gamma(S_{\rm int})
\quad \text{on}\quad \F(\Ran(I-\Pi)).
\end{align}
By Lemma~\ref{lem:pekar-hessian}, we have
$\omega I\leq S_{\rm int}\leq I$, and the spectrum of
$S_{\rm int}$ below one consists of infinitely many discrete
eigenvalues. We denote these eigenvalues, counted with multiplicity, by
\begin{align}
0<\nu_1\leq\nu_2\leq\cdots<1.
\end{align}
Then $\nu_1=\omega$ and $\nu_j\longrightarrow1$ as $j\to\infty$.

The operator $\mathbb D_{\rm int}$ describes the internal quadratic
excitations of the quantum field. Its spectrum below one consists of
the bosonic occupation energies
\begin{align}
\label{eq:occupation-sums}
\sum_{j\geq1}m_j\nu_j
&<
1
\quad\text{with}\quad
m_j\in\mathbb N_0,
\quad
\sum_{j\geq1}m_j<\infty,
\end{align}
where the choice $m_j=0$ for all $j$ corresponds to the vacuum energy
zero. Since each excitation costs at least $\omega>0$, and only
finitely many $\nu_j$ lie below any fixed $\lambda<1$, the spectral
projection of $\mathbb D_{\rm int}$ below $\lambda$ has finite rank.
We can therefore enumerate its eigenvalues below one, counted with
multiplicity, as
\begin{align}
\label{eq:excitation-levels}
0=\Lambda_1
<
\Lambda_2
\leq
\Lambda_3
\leq
\cdots
<
1.
\end{align}
The lowest nonzero occupation energy is $\nu_1=\omega$, so that
$\Lambda_2=\omega$. Moreover, the infinitely many one-particle
eigenvalues $\nu_j<1$, together with the finite-rank property above,
imply that $\Lambda_n\longrightarrow1$ as $n\to\infty$.

The numbers $\Lambda_j$ describe the internal excitation energies that enter the strong-coupling spectrum. They agree with the excitation energies introduced in \cite[Section~2B]{MS}. We note that our indexing starts at one,
so that $\Lambda_n$ corresponds to $\Lambda^{(n-1)}$ in the
notation of \cite{MS}.

For every fixed $n\geq1$ and every $\varepsilon>0$,
\cite[Theorem~2.5]{MS} gives the following upper bound for the
$n$th min-max value of $H_\alpha(0)$:
\begin{align}
\label{eq:upper}
\mu_n(H_\alpha(0))
&\leq
e^{\rm Pek}
+\frac{c_{\rm Bog}+\Lambda_n}{\alpha^2}
+ \frac{
C_{n,\varepsilon}}{\alpha^{5/2-\varepsilon}}
\end{align}
for sufficiently large $\alpha$, with the Pekar energy and the zero-point correction defined in \eqref{eq:Pekar:energy} and \eqref{eq:cBog}, respectively.\footnote{There is a typographical
error in the statement of \cite[Theorem~2.5]{MS}: the factor $1/2$
in front of $\Tr(\sqrt{H^{\mathrm{Pek}}}-I)$ is missing.
Thus, in our notation, the formula as printed contains
$2c_{\rm Bog}$ instead of $c_{\rm Bog}$. The correct factor $1/2$
follows from \cite[Equations~(2-23b) and~(2-45)]{MS}.}
Since $\Lambda_n<1$ for all $n\ge 1$, choosing $\varepsilon<1/2$ and using
\eqref{eq:ground-second-order-intro} and \eqref{eq:upper} yields
\begin{align}
\mu_n(H_\alpha(0))
&<
E_\alpha+\alpha^{-2}
\end{align}
for every $n\geq1$ and sufficiently large $\alpha$. By \eqref{eq:inf:essential}, these min-max values lie below the
essential spectrum of $H_\alpha(0)$ and are thus discrete eigenvalues, counted with multiplicity.

Our main result provides the matching lower bounds.

\begin{theorem}\label{thm:main}
There exist constants $C>0$ and $\alpha_0\geq1$ such that
\begin{align}\label{eq:main}
\mu_n(H_\alpha(0))
&\geq
 e^{\rm Pek} +\frac{c_{\rm Bog}+\Lambda_n}{\alpha^2} 
 -\frac{C}{\alpha^{2+1/58}}
\end{align}
for every $n\geq1$ and $\alpha\geq\alpha_0$.
\end{theorem}

We note that the lower bound in Theorem~\ref{thm:main} is uniform in the min-max index $n$. Combining it with the upper bound \eqref{eq:upper}, we obtain the two-term expansion
\begin{align}
\label{eq:main-asymptotic}
\mu_n(H_\alpha(0))
&=
e^{\rm Pek}
+\alpha^{-2}(c_{\rm Bog}+\Lambda_n)
+
O(\alpha^{-(2+1/58)})
\end{align}
for every fixed $n\ge 1$ as $\alpha\to\infty$. Thus, to second order, the low-lying
eigenvalues are obtained by adding the internal Bogoliubov
excitation energies $\Lambda_n$ to the ground-state energy.\medskip

\begin{remark}
Since $\mu_1(H_\alpha(0))=E_\alpha$ and $\Lambda_1=0$,
we may express the asymptotics relative to the exact
ground-state energy:
\begin{align}
\label{eq:excitation-asymptotic}
\mu_n(H_\alpha(0))
&=
E_\alpha
+\alpha^{-2}\Lambda_n
+
O(\alpha^{-(2+1/58)}).
\end{align}
Together with \eqref{eq:inf:essential}, this gives, for every fixed
$n\geq1$,
\begin{align}
\lim_{\alpha\to\infty}
\alpha^2\bigl(
\inf\sigma_{\rm ess}(H_\alpha(0))
-
\mu_n(H_\alpha(0))
\bigr)
&=
1-\Lambda_n.
\end{align}
Since $\Lambda_n\longrightarrow1$ as $n\to\infty$, the limiting
rescaled excitation energies form an infinite sequence accumulating
at the one-phonon threshold. In particular, the number of discrete
eigenvalues of $H_\alpha(0)$ below the essential spectrum diverges
as $\alpha\to\infty$, as already follows from the upper bounds
\eqref{eq:upper}.
\end{remark}

As a direct corollary of the above theorem, we obtain a spectral gap above the
ground state energy that remains uniformly positive on the natural
$\alpha^{-2}$ energy scale. This observation may be of
independent interest.

\begin{corollary}\label{cor:gap}
The spectral gap above the ground state energy satisfies
\begin{align}
\lim_{\alpha\to\infty}
\alpha^2\bigl(
\mu_2(H_\alpha(0))
-\mu_1(H_\alpha(0))
\bigr)
&=\omega>0.
\end{align}
\end{corollary}

In the remainder of the first section, we introduce the empirical phonon measure, recall the semiclassical description of low-energy states, and outline the strategy of the proof.

\subsection{The empirical phonon measure and its observables}
\label{subsec:configuration-laws}

Following \cite[Section~2]{Brooks}, we formulate several of our localization arguments in terms of the empirical phonon measure, which provides a convenient way to describe the semiclassical structure of states in both the electron-field and fiber representations. 

Let
\begin{align}
\mathfrak Y
&=
\bigsqcup_{n\geq0}(\R^3)^n
\end{align}
denote the phonon configuration space, with the convention $(\R^3)^0=\{\emptyset\}$. Every configuration $Y\in\mathfrak Y$ belongs to a unique $n$-phonon sector and can therefore be written as $Y=(y_1,\ldots,y_n)\in(\R^3)^n$. Throughout the paper, we shall typically suppress the sector index $n$.

For $Y=(y_1,\ldots,y_n)\in(\R^3)^n$, we define the empirical phonon measure by
\begin{align}\label{eq:empirical}
\rho_\alpha(Y)
&=
\alpha^{-2}\sum_{i=1}^n\delta_{y_i},
\end{align}
with $\rho_\alpha(\emptyset)=0$. Here $\delta_{y_i}$ denotes the
Dirac measure concentrated at $y_i$. Thus
$\rho_\alpha:\mathfrak Y\to\mathcal M_+(\R^3)$, where
$\mathcal M_+(\R^3)$ denotes the space of finite nonnegative
Borel measures on $\R^3$.

For a measure $\rho$, we write $\rho(A)$ for the mass assigned
to a Borel set $A$. In particular, the total mass of the empirical
measure is
\begin{align}
\label{eq:rho:R3}
\rho_\alpha(Y)(\R^3)
&=
\alpha^{-2}n \qquad \text{for} \qquad Y\in (\mathbb R^3)^n.
\end{align}

A normalized Fock-space state $u=(u_n)_{n\geq0}\in\F$ induces
a probability distribution on $\mathfrak Y$, with density
$|u_n(Y)|^2$ on the $n$-phonon sector. Similarly, a normalized
electron-field state $\Psi=(\Psi_n)_{n\geq0}\in\mathcal H$ induces
a distribution of the phonon configuration after integrating out
the electron coordinate $x$.

By a measure functional we mean a measurable map
$\mathfrak G:\mathcal M_+(\R^3)\to\R$. Its composition with
$\rho_\alpha$ defines a random variable on the phonon configuration
space. For normalized $u\in\F$ and $\Psi\in\mathcal H$, we write
\begin{align}
\label{eq:measure-functional-expectations}
\E_u[\mathfrak G(\rho_\alpha)]
&:=
\sum_{n\geq0}\int_{\R^{3n}}
|u_n(Y )|^2
\mathfrak G(\rho_\alpha(Y))\dd Y ,
\\
\E_\Psi[\mathfrak G(\rho_\alpha)]
&:=
\sum_{n\geq0}\int_{\R^{3n}}\int_{\R^3}
|\Psi_n(x,Y )|^2
\mathfrak G(\rho_\alpha(Y ))
\dd x\,\dd Y ,
\end{align}
whenever these expressions are well defined.

A class of measure functionals used in the semiclassical estimates
below is obtained from bounded $k$-body kernels. For a bounded,
real-valued measurable function $F_k:(\R^3)^k\to\R$ and
$\rho\in\mathcal M_+(\R^3)$, set
\begin{align}
\label{eq:kernel-functional}
\mathfrak G_{F_k}(\rho)
&=
\int_{(\R^3)^k}
F_k(y_1,\ldots,y_k)
\dd\rho(y_1)\cdots\dd\rho(y_k).
\end{align}
Evaluating $\mathfrak G_{F_k}$ at the empirical phonon measure
$\rho_\alpha$ gives rise to a multiplication operator
$\widehat{\mathfrak G}_{F_k,\alpha}$ on $\F$, defined sectorwise by
\begin{align}\label{eq:sigma:operator}
\bigl(\widehat{\mathfrak G}_{F_k,\alpha}u\bigr)_n(Y)
&=
\mathfrak G_{F_k}(\rho_\alpha(Y ))u_n(Y ),
\end{align}
on its natural domain. On $\mathcal H$ we use the same notation
for its tensor extension
$I_{L^2_x}\otimes\widehat{\mathfrak G}_{F_k,\alpha}$.

\begin{remark}
\label{rem:full-vs-fiber}
The empirical measure has different geometric meanings in the electron-field and fiber representations. In the electron-field
representation, $Y =(y_1,\ldots,y_n)$ gives the phonon positions
in a fixed frame, while $x$ denotes the electron position.
In the fiber representation, $Z =(z_1,\ldots,z_n)$ describes
the phonon configuration relative to the electron, so that
$y_j=z_j+x$. Hence the corresponding empirical measures
differ by a spatial translation. Writing $\tau_x\rho$ for the
translated measure defined by $(\tau_x\rho)(A)=\rho(A-x)$,
we have
\begin{align}
\rho_\alpha(Y )
&=
\tau_x\rho_\alpha(Z ).
\end{align}
In particular, any translation invariant measure functional
$\mathfrak G$, satisfying
\begin{align}
\mathfrak G(\tau_x\rho)
&=
\mathfrak G(\rho),
\end{align}
takes the same value in both representations.
\end{remark}

For later comparison with the empirical phonon measure, we
introduce the translated Pekar field and the corresponding
Pekar measure
\begin{align}
\phi^q
&=
\phi(\cdot-q),
&
\rho_0^q
&=
|\phi^q|^2\,\dd y,
\qquad q\in\R^3.
\end{align}
For the centered Pekar measure, we simply write
\begin{align}
\rho_0
&=
|\phi|^2\,\dd y.
\end{align}
In particular, $\rho_0^q=\tau_q\rho_0$.

\subsection{Semiclassical structure of low-energy states}
\label{subsec:inputs}

For $f\in L^2(\R^3)$, we denote the Weyl operator by
\begin{align}
W(f)=\exp(a^*(f)-a(f))
\end{align} 
and use the same notation for its tensor extension to $\mathcal H$. 

A central input to our analysis is the semiclassical description of
low-energy states obtained by Brooks and Seiringer \cite{BS}.
Roughly speaking, their result shows that the phonon field of a
low-energy state is concentrated, at the level of suitable observables,
near the classical Pekar manifold. More precisely, for states with energy close to the Pekar energy, the expectation values of these
observables are asymptotically described by averages over the
translated Pekar measures $\rho_0^q$ with respect to a probability
measure $\mu$ on $\R^3$. The same probability measure also controls
the phonon number after a Weyl displacement by a prescribed
reference field.

In our proof, we need a slightly strengthened version of \cite[Theorem~3.2]{BS}.
The latter is formulated for a fixed degree of the
$k$-body kernel. Its proof, however, readily yields the same probability measure
$\mu$ for any fixed finite collection of such degrees. Indeed, in the
proof of \cite[Lemma~7.5]{BS}, the measure $\mu$ is constructed
immediately after \cite[(7.24)]{BS} from the lower-symbol measures
and a partition of the finite-dimensional field space, independently
of the degree of the kernel. The degree enters only the moment
bounds and the constants in the subsequent estimates. Thus, the
same construction applies simultaneously to finitely many degrees.
In our notation, the resulting statement reads as follows.

\begin{proposition}[Brooks--Seiringer]
\label{prop:Brooks-Seiringer}
Fix $C_0>0$, an integer $M\geq1$, and $b\in L^2(\R^3)$.
Let $\Psi\in\Q(H_\alpha)$ be normalized and satisfy
\begin{equation}
    \one_{\{\alpha^{-2}N\leq C_0\}}\Psi=\Psi,
    \qquad
    \ip{\Psi}{H_\alpha\Psi}\leq e^{\rm Pek}+\varepsilon_\alpha,
    \qquad
    0\leq\varepsilon_\alpha\leq1.
\end{equation}
Then there exist a probability measure $\mu$ on $\R^3$ and a
constant $C_{M,C_0,b}>0$ such that, for every $1\leq k\leq M$
and every bounded real-valued $k$-body kernel $F_k$,
\begin{align}
    \left|
    \langle\Psi,\widehat{\mathfrak G}_{F_k,\alpha}\Psi\rangle
    -
    \int_{\R^3}\mathfrak G_{F_k}(\rho_0^q)\dd\mu(q)
    \right|
    &\leq
    C_{M,C_0,b}\norm{F_k}_\infty
    \max\left\{\sqrt{\varepsilon_\alpha},\alpha^{-2/29}\right\},
    \label{eq:moment}
    \\
    \left|
    \alpha^{-2}\norm{N^{1/2}W(\alpha b)^*\Psi}^2
    -
    \int_{\R^3}\norm{\phi^q-b}^2\dd\mu(q)
    \right|
    &\leq
    C_{M,C_0,b}
    \max\left\{\sqrt{\varepsilon_\alpha},\alpha^{-2/29}\right\},
    \label{eq:shifted-input}
\end{align}
where $\norm{F_k}_\infty$ denotes the pointwise supremum norm of $F_k$.
\end{proposition}

The first estimate compares expectation values of $k$-body
observables of the empirical phonon measure, see \eqref{eq:sigma:operator}, with the corresponding
averages over translated Pekar densities.

The second estimate describes the phonon number after a Weyl
displacement by a given reference field $b$. In this way,
the shifted number operator measures fluctuations relative to
$b$, which are described on the classical level by the squared distance
$\norm{\phi^q-b}^2$. We will use $b=0$ to control the total
phonon number and $b=\phi$ to measure fluctuations around the
centered Pekar field.

\begin{remark}
Theorem~3.2 of \cite{BS} is formulated for the Fröhlich
Hamiltonian with a finite ultraviolet cutoff
$\Lambda\geq\alpha^{8/29}$. Let $v_{\leq\Lambda}$ be the
cutoff form factor defined in \eqref{eq:fourier-split} and
denote by $H_{\alpha,\Lambda}$ the Hamiltonian obtained from
$H_\alpha$ by replacing $v_x$ with $v_{\leq\Lambda,x}$.
To obtain the proposition in the form stated above, it
suffices to apply \cite[Theorem~3.2]{BS} with $\Lambda=\alpha^4$.

Indeed, let $\Psi$ satisfy the assumptions of the proposition.
By the high-frequency Lieb--Yamazaki estimate
\eqref{eq:tail-bound-full}, we have 
\begin{equation}
    \left|
    \ip{\Psi}{(H_{\alpha,\Lambda}-H_\alpha)\Psi}
    \right|
    \leq
    C\Lambda^{-1/2}\alpha^{-1}
    \norm{(N+1)^{1/2}\Psi}
    \norm{\nabla_x\Psi}.
\end{equation}
The number cutoff and \eqref{eq:coercivity-full} uniformly
bound $\alpha^{-1}\norm{(N+1)^{1/2}\Psi}$ and
$\norm{\nabla_x\Psi}$ on this class of states. Hence
\begin{equation}
    \ip{\Psi}{H_{\alpha,\Lambda}\Psi}
    \leq
    e^{\rm Pek}+\varepsilon_\alpha+C\Lambda^{-1/2}.
\end{equation}
With $\Lambda=\alpha^4$, the additional energy excess is
$O(\alpha^{-2})$ and can therefore be absorbed into the error in the proposition.

Finally, let us note that the Weyl operators in \cite{BS}
use an opposite sign convention.
\end{remark}

\subsection{Outline of the proof}\label{sec:roadmap}

\noindent\textbf{The collective center and the Gaussian lift.}
A state in the zero-momentum fiber describes the phonon configuration
relative to the electron, but does not specify an absolute position
of the polaron. To construct a corresponding electron-field state,
we associate a collective center coordinate $b_\alpha(Y)\in\R^3$
with each phonon configuration $Y=(y_1,\ldots,y_n)$ whose empirical measure is sufficiently close to a
translated Pekar measure, that is, 
$\rho_\alpha(Y)\approx\rho_0^q$ for some $q\in\R^3$.
The collective center is characterized by the implicit equation
\begin{align}
\sum_{j=1}^n
\frac{\nabla\phi(y_j-b_\alpha(Y))}
     {\phi(y_j-b_\alpha(Y))}
=0.
\end{align}
This equation determines a unique center coordinate in a
suitable neighborhood of $q$. The solution is, in
particular, translation covariant, meaning
$b_\alpha(Y+a)=b_\alpha(Y)+a$ for every $a\in\R^3$.
For fiber states $u\in\mathcal F$ supported on configurations whose
empirical measures lie in a sufficiently small neighborhood
of the Pekar manifold, we can then define the Gaussian lift $J_\alpha$ by
\begin{align}\label{eq:roadmap-lift}
(J_\alpha u)_n(x,Y)
&=(\pi\ell^2)^{-3/4}
e^{-|b_\alpha(Y)|^2/(2\ell^2)}u_n(Y-x),
\qquad \ell^2=(2G\alpha^2)^{-1}.
\end{align}
The factor $u_n(Y-x)$ expresses the fiber state in electron-field
coordinates, while the Gaussian factor localizes the collective center
on the length scale $\alpha^{-1}$ around the origin.

To make this construction precise, we formulate the above implicit equation at the level of measures.
In Section~\ref{sec:center}, we construct a translation-covariant
map $B$ on a fixed neighborhood of the Pekar manifold in the
bounded--Lipschitz topology. The collective center of a phonon
configuration is then given by
$b_\alpha(Y)=B(\rho_\alpha(Y))$.
In this formulation, we can control the change of the
collective center when a single phonon is added, see
\eqref{eq:center-increment}.
The localization arguments of Sections~\ref{sec:vertices}
and \ref{sec:orbit} allow us to restrict low-energy fiber states
to this neighborhood at a negligible energy cost.
By translation covariance of the collective center, the lift
is isometric on the resulting subspace.
Moreover, it preserves the kinetic-energy and phonon-number
expectations, while the interaction energy changes by a term
of order $\alpha^{-2}$.

A related construction of electron-field states from fiber states
appears in \cite[Section~3.2]{Brooks}, where the localization is
based on a regularized median of the empirical phonon measure.
In our analysis, we instead use an implicitly defined center
on a fixed neighborhood of the Pekar manifold and a Gaussian
localization profile whose energy cost can be evaluated sharply.

\medskip
\noindent\textbf{Centered condensation of lifted states.}
Using the semiclassical estimates from
Proposition~\ref{prop:Brooks-Seiringer}, we establish in
Lemma~\ref{lem:condensation} a criterion for centered condensation
of low-energy electron-field states satisfying a spectral
phonon-number bound.
The additional assumption is an upper bound of order $\alpha^{-2}$
on the expectation of the fourth-degree centering observable
constructed in Section~\ref{subsec:polynomial}. Later in the proof, we verify the assumptions of this criterion
for lifted low-energy states, that is, states of the form
$J_\alpha u\in\mathcal H$ for suitable low-energy fiber states
$u\in\mathcal F$.
The lift preserves the spectral phonon-number bound, while
a preliminary estimate on the interaction cost of the lift,
established in Lemma~\ref{lem:lift-interaction}, yields the
required energy bound.
Moreover, the explicit form of the lift allows us to obtain
the required bound on the centering observable, as shown in
Lemma~\ref{lem:lift-density}.

Consequently, the probability measure over Pekar translates
associated with a lifted low-energy state concentrates near the origin.
In particular, after the Weyl displacement by the centered Pekar
field, the expected number of phonon fluctuations is small compared
to $\alpha^2$, and the component orthogonal to the Pekar electron
state $\psi$ is small in norm.
Together with the Gaussian localization, these concentration
estimates allow us to obtain quantitative control of the fluctuations
in the directions of the translational zero modes.  This control is an important ingredient in the quadratic comparison
discussed below.
\medskip

\medskip
\noindent\textbf{Comparison of the fiber and electron-field energies.}
Since the lift leaves the kinetic-energy and phonon-number
expectations unchanged, it remains to determine the change
in the interaction energy.
If the addition of a single phonon shifts the collective center by
$d\in\R^3$, the corresponding Gaussian localization profiles
in neighboring phonon-number sectors have overlap
$e^{-|d|^2/(4\ell^2)}$.
By the center-increment formula \eqref{eq:center-increment},
we have $d=O(\alpha^{-2})$, so that the overlap differs from one
by $O(\alpha^{-2})$.
Combining this observation with the centered condensation
estimates, we obtain the sharp energy cost of the lift
\begin{align}\label{eq:roadmap-sharp-interaction}
\langle J_\alpha u,H_\alpha J_\alpha u\rangle
&=\langle u,H_\alpha(0)u\rangle
+\frac{3}{4\alpha^2}
+O(\alpha^{-(2+1/58)}).
\end{align}
This estimate holds uniformly for normalized low-energy fiber states
supported on configurations whose empirical measures lie in a
sufficiently small neighborhood of the Pekar manifold.
It is established in Proposition~\ref{prop:sharp-lift}.

\medskip
\noindent\textbf{Quadratic comparison.}
In Section~\ref{sec:quadratic}, by completing the square in the
electron variable, we derive a lower bound for the electron-field
Hamiltonian in terms of the quadratic Bogoliubov field operator
\begin{align}
\mathbb B
&=N-\frac14\Phi K\Phi,
\end{align}
which acts only on Fock space. Here $\Phi K\Phi$ denotes the quadratic form defined in
\eqref{eq:quadratic-field}. More specifically, after the Weyl
displacement by the centered Pekar field, we impose the spectral
phonon-number bound $N\leq\theta\alpha^2$ and obtain the lower bound
\begin{align}\label{eq:outline:lower}
\alpha^2\langle z,(W(\alpha\phi)^*H_\alpha W(\alpha\phi)
-e^{\rm Pek})z\rangle
&\geq
\langle u_z,\mathbb B u_z\rangle
+\langle Qz,NQz\rangle
-C\sqrt\theta\langle u_z,(N+1)u_z\rangle,
\end{align}
where $u_z=(\langle\psi|\otimes I_{\mathcal F})z$ is the
electron-ground-state component of the Weyl-transformed state.  The precise estimate is given in
Proposition~\ref{prop:electron-comparison}. This quadratic comparison can be viewed as the quantum counterpart
of the Hessian expansion \eqref{eq:field-hessian-expansion-intro}.
The difficulty is that the translational zero modes of the Hessian
give rise to free kinetic operators in $\mathbb B$, as can be seen
from \eqref{eq:B:explicit:form}. As a consequence, all min-max
values of $\mathbb B$ coincide with the bottom of its spectrum,
i.e., $\mu_n(\mathbb B)=\inf\sigma(\mathbb B)$ for all $n\geq1$.
Thus, a direct application of the min-max principle to the lower
bound \eqref{eq:outline:lower} does not resolve the internal
excitation energies.

For the centered lifted states, however, the Gaussian
localization together with the centered condensation estimates
allows us to control the quadratic field contribution
associated with the translational zero modes.
More precisely, choosing $\theta=\alpha^{-1/29}$,
Lemma~\ref{lem:translation-constraint} implies that
\begin{align}
\frac14\langle u_z,\Phi\Pi\Phi u_z\rangle
&\leq \frac34
+C\alpha^{-1/58}\langle z,(N+1)z\rangle,
\end{align}
where $\Pi$ is the orthogonal projection onto the translational
zero modes of the Hessian and $z$ is obtained from the lifted
state by Weyl displacement, the number cutoff and normalization.
For these states, we can thus replace $\mathbb B$ in the quadratic
lower bound \eqref{eq:outline:lower} by the coercive operator
\begin{align}\label{eq:roadmap:phiphi}
\mathbb B_0
&=\mathbb B+\frac14\Phi\Pi\Phi
=N-\frac14\Phi(K-\Pi)\Phi.
\end{align}
Unlike $\mathbb B$, the operator $\mathbb B_0$ has no free kinetic
terms in the zero mode directions and controls the
phonon number in the sense that
\begin{align}
\mathbb B_0+L\geq c(N+1)
\end{align}
for suitable constants $c,L>0$,
see \eqref{eq:number-by-B0}.
Using this coercivity of $\mathbb B_0$ and the nonnegative
number operator contribution from the electron-orthogonal
component in \eqref{eq:outline:lower}, we obtain
\begin{align}\label{eq:outline:2}
\alpha^2\langle z,(W(\alpha\phi)^*H_\alpha W(\alpha\phi)
-e^{\rm Pek})z\rangle
&\geq (1-C\alpha^{-1/58})
\langle u_z,\mathbb B_0u_z\rangle
-\frac34-C\alpha^{-1/58},
\end{align}
as established in Corollary~\ref{cor:coercive-comparison}.

The difference between $\mathbb B$ and $\mathbb B_0$
lies entirely in the translational modes.
Indeed, Proposition~\ref{prop:quadratic-levels} establishes
the unitary diagonalization
\begin{align}\label{eq:outline:infimum:B0}
\mathbb U\mathbb B_0\mathbb U^*
&=\mathrm d\Gamma\bigl(\sqrt{I-K+\Pi}\bigr)
+c_{\rm Bog}+\frac32,
\end{align}
where the one-particle operator $\sqrt{I-K+\Pi}$ acts as the
identity on the translational zero modes and agrees with
$\sqrt{I-K}$ on their orthogonal complement. More concretely, in $\mathbb B_0$ the original zero modes are now described by three number operators with excitation energy one, while the internal modes remain unchanged. 

Consequently, the excitation energies of $\mathbb B_0$ below one,
measured relative to its ground-state energy $c_{\rm Bog}+\frac32$,
coincide with the internal excitation energies $\Lambda_n$ from
\eqref{eq:excitation-levels}, and we have
\begin{align}\label{eq:outline:minmax}
\mu_n(\mathbb B_0)
&=c_{\rm Bog}+\frac32+\Lambda_n
\end{align}
for all $n\geq1$.

\medskip
\noindent\textbf{Conclusion.}
The quadratic estimate  \eqref{eq:outline:2} introduces an
additional energy subtraction of $3/(4\alpha^2)$.
Together with the interaction cost of the Gaussian lift in
\eqref{eq:roadmap-sharp-interaction}, this gives a total
subtraction of $3/(2\alpha^2)$.
This shift precisely compensates for the additional constant in \eqref{eq:outline:minmax}, and thus we obtain a lower bound in terms of the Bogoliubov ground state correction and the desired internal excitation energies.

Since all maps involved in the construction are injective
on the relevant low-energy trial spaces, the dimension of
the initial low-energy fiber trial space is preserved.
The min-max principle therefore yields
\begin{align}\label{eq:roadmap:comparison}
\mu_n(H_\alpha(0))
&\geq e^{\rm Pek}
+\alpha^{-2}\left(\mu_n(\mathbb B_0)-\frac32\right)
-C\alpha^{-(2+1/58)}
\notag\\
&=e^{\rm Pek}+\alpha^{-2}(c_{\rm Bog}+\Lambda_n)
-C\alpha^{-(2+1/58)}.
\end{align}
The error estimate is uniform in $n$, which proves
Theorem~\ref{thm:main}.

\medskip
\noindent\textbf{The choice of the Gaussian profile.} In principle, the lift \eqref{eq:roadmap-lift} could be constructed using a different
normalized localization function. To understand our
choice of the Gaussian, consider a smooth, real-valued
localization function of width $\alpha^{-1}$, written as
$g_\alpha(q)=\alpha^{3/2}h(\alpha q)$, with $\|h\|_2=1$,
$\nabla h\in L^2(\R^3)$ and $|\cdot |h\in L^2(\R^3)$.

The interaction cost of the lift arises from the overlap of the
localization profiles. Adding a phonon changes the collective center
by a displacement $d=O(\alpha^{-2})$, so that
\begin{align}
\int g_\alpha(q)g_\alpha(q+d)\,\dd q
&=1-\frac12\int|g_\alpha(q+d)-g_\alpha(q)|^2\,\dd q
\notag\\
&=1-\frac12\int|d\cdot\nabla g_\alpha(q)|^2\,\dd q
+o(\alpha^{-2}).
\end{align}
Since the original fiber interaction corresponds to an overlap
factor of one, the interaction cost of the lift is determined by
the deviation of this overlap from one.
Using the center-increment formula \eqref{eq:center-increment}
and the radial symmetry of the centered Pekar field, we formally
obtain the leading interaction cost
\begin{align}
\frac{1}{4G\alpha^2}
\int_{\R^3}|\nabla h(q)|^2\,\dd q.
\end{align}

On the other hand, the field operators associated with the
translational zero modes effectively measure the displacement
of the phonon cloud from the centered Pekar profile.
Their quadratic contribution in \eqref{eq:roadmap:phiphi}
is therefore controlled by the squared collective center,
whose expectation under the lift is
$\int |q|^2|g_\alpha(q)|^2\,\dd q$.
In the rescaled quadratic comparison, this formally gives
the contribution
\begin{align}
G\int_{\R^3}|q|^2|h(q)|^2\,\dd q.
\end{align}

The two contributions have opposite dependences on the
localization width: a wider profile reduces the interaction
cost of the lift but increases the quadratic contribution
of the translational modes.
The total leading-order energy subtraction, measured in units
of $\alpha^{-2}$, thus formally takes the form
\begin{align}
\varepsilon(h)
&=\frac{1}{4G}\int_{\R^3}|\nabla h(q)|^2\,\dd q
+G\int_{\R^3}|q|^2|h(q)|^2\,\dd q,
\qquad \|h\|_2=1.
\end{align}
This is the energy functional of a three-dimensional harmonic
oscillator, which attains its minimum for the normalized Gaussian
\begin{align}
h_g(q)=\left(\frac{2G}{\pi}\right)^{3/4}e^{-G|q|^2},
\qquad \varepsilon(h_g)=\frac32.
\end{align}
The corresponding localization width is exactly the one chosen
in \eqref{eq:roadmap-lift}, and the interaction and zero-mode
contributions are both equal to $3/4$.

This formal argument motivates both the choice of the Gaussian
profile and its precise width. The minimum of the oscillator
functional exactly matches the additional constant in the
spectrum of $\mathbb B_0$.
In the proof, we establish the corresponding quantitative
estimates for the Gaussian profile.\bigskip

\noindent\textbf{Acknowledgments.}
The author thanks Morris Brooks for many helpful and inspiring discussions and for valuable comments on an earlier version of this manuscript. Support from the German Research Foundation (DFG) within the scientific network A(E)MP (Grant No.\ 569490025) is gratefully acknowledged.\bigskip

\noindent\textbf{Use of AI.}
The author used ChatGPT (primarily GPT-5.6 Sol) to assist in developing parts of the mathematical arguments, including the approach based on the collective center coordinate, as well as for proofreading and suggestions for improving the exposition. All mathematical arguments have been independently checked by the author, who takes full responsibility for the content of the paper.\bigskip

\noindent\textbf{Lean formalization.}
The statement of Theorem~\ref{thm:main} has been formalized in Lean~4 using the Mathlib library with the assistance of ChatGPT and Codex. The formalized theorem relies only on the foundational Lean axioms \texttt{propext}, \texttt{Classical.choice}, and \texttt{Quot.sound}. Further details are provided in Appendix~\ref{app:lean}. The code and verification instructions are available at
\begin{center}
\url{https://github.com/PolaronFormalization/Lower-bounds-excitation-spectrum}.
\end{center}

\begin{center}
*\, *\, *
\end{center}

\section{The collective center of the phonons}\label{sec:center}

The family of Pekar translates enters the proof in two important ways. We first construct a translation-covariant center coordinate on a fixed measure
tube around this family. We then construct a fourth-degree polynomial in bounded density observables whose value on Pekar translates controls their displacement from the centered profile. Its polynomial structure allows us to apply the semiclassical estimates for finite-body observables from Proposition \ref{prop:Brooks-Seiringer}.

\subsection{Neighborhoods of the Pekar manifold}
\label{subsec:measure-tubes}

The collective center coordinate will be defined for measures lying in a fixed neighborhood of the Pekar manifold. We therefore begin by introducing a translation invariant notion of distance to the family of Pekar translates.

Recall $\mathcal M_+(\R^3)$ from Section~\ref{subsec:configuration-laws}, and let $\mathcal M(\R^3)$ denote the finite signed measures on $\R^3$. For $\sigma\in\mathcal M(\R^3)$ define
\begin{equation}
    \norm{\sigma}_{\BL}
    =
    \sup_{\norm{f}_\infty+\Lip(f)\leq1}
    \left|\int f\dd\sigma\right|,
    \qquad
    \norm{\sigma}_{\mathrm{TV}}
    =
    |\sigma|(\R^3),
\end{equation}
where $|\sigma|$ denotes the total-variation measure. The first norm is the bounded--Lipschitz (or Fortet--Mourier) norm. On probability measures, its associated distance is equivalent to the Wasserstein--$1$ distance for a truncated ground metric. For $\rho\in\mathcal M_+(\R^3)$ we set
\begin{equation}\label{eq:orbit-distance}
    d(\rho)
    =
    \inf_{q\in\R^3}
    \norm{\rho-\rho_0^q}_{\BL},
    \qquad
    \mathcal U_\delta
    =
    \{\rho\in\mathcal M_+(\R^3):d(\rho)<\delta\}.
\end{equation}
Thus $\mathcal U_\delta$ consists of measures that are close, in bounded--Lipschitz distance, to some Pekar translate. This choice of distance is convenient in particular because the empirical measures $\rho_\alpha(Y)$ are discrete, whereas the Pekar measures $\rho_0^q$ are absolutely continuous.

Recall the translated measure $\tau_a\rho$ from Remark~\ref{rem:full-vs-fiber}. Translation preserves the class of test functions in the bounded--Lipschitz norm and maps Pekar translates to Pekar translates. Consequently,
\begin{equation}\label{eq:distance-properties}
    d(\tau_a\rho)
    =
    d(\rho),
    \qquad
    |d(\rho)-d(\sigma)|
    \leq
    \norm{\rho-\sigma}_{\BL}
    \leq
    \norm{\rho-\sigma}_{\mathrm{TV}}.
\end{equation}
In particular, $d$ is Lipschitz with respect to the bounded--Lipschitz norm.

Since the constant function $1$ is an admissible test function, the distance $d$
also controls the total mass:
\begin{align}
 \bigl|\rho(\R^3)-\norm{\phi}^2\bigr|\leq d(\rho).
\end{align}
In particular, $d(\rho_\alpha(Y ))<\delta$ implies
$|\alpha^{-2}n-\norm{\phi}^2|<\delta$.
Thus localization to a fixed tube also imposes a phonon-number cutoff of order $\alpha^2$.

When $\rho$ is the empirical measure $\rho_\alpha(Y)$ defined in \eqref{eq:empirical}, the map $Y \longmapsto d\bigl(\rho_\alpha(Y )\bigr)$ is continuous on every $n$-phonon sector. Indeed,
\begin{equation}
    \norm{\rho_\alpha(Y )-\rho_\alpha(Y')}_{\BL}
    \leq
    \alpha^{-2}\sum_{i=1}^n |y_i-y_i'|.
\end{equation}

\subsection{Test functions for Pekar translations}\label{subsec:scores}

We next introduce three bounded test functions that help us detect translations of the Pekar density. To this end, recall that
\begin{equation}
    G
    =
    \norm{\partial_1\phi}^2
    =
    \frac13\norm{\nabla\phi}^2,
    \qquad
    \rho_0
    =
    \phi^2\dd y.
\end{equation}
The functions below are normalized so that, for a small displacement $q$, their integrals against the translated density $\rho_0^q$ recover $q$ to first order.

\begin{lemma}\label{lem:scores}
The functions
\begin{equation}\label{eq:scores}
    f_j(y)
    =
    -\frac{\partial_j\phi(y)}{2G\phi(y)},
    \qquad
    1\leq j\leq3,
\end{equation}
belong to $C_b^2(\R^3)$ and satisfy
\begin{equation}\label{eq:calibration}
    \int f_j\dd\rho_0
    =
    0,
    \qquad
    \int\partial_kf_j\dd\rho_0
    =
    \delta_{jk},
    \qquad
    \int|f|^2\dd\rho_0
    =
    \frac{3}{4G},
\end{equation}
where $f=(f_1,f_2,f_3)$. Moreover,
\begin{equation}\label{eq:density-tail}
    \rho_0(\{|y|>R\})
    \leq
    \frac{C}{R}
    \qquad
   \forall R\geq1.
\end{equation}
\end{lemma}

\begin{proof}
The Pekar electron state $\psi$ and its first three derivatives obey exponential bounds by \cite[Appendix~A]{Brooks}. Equation \eqref{eq:pekar} then implies
\begin{equation}\label{eq:field-decay}
 \phi(y)\geq c (1+|y|)^{-2},\qquad
 |D^k\phi(y)|\leq C_k(1+|y|)^{-2-k},\quad 0\leq k\leq3.
\end{equation}
Here is a derivation of the derivative estimate that avoids differentiating the singular kernel at its pole. At a fixed large $|y|=r$, split $\psi^2$ with a smooth cutoff equal to one on $|x|\leq r/2$ and zero for $|x|\geq3r/4$. On its support, derivatives of $v_x(y)$ of order $k\leq3$ are bounded by $C_kr^{-2-k}$. On the complementary term, integrate by parts in $x$ to move these derivatives to the electron density and cutoff. The resulting functions have $L^\infty$ and $L^2$ norms bounded by $Ce^{-c r}$. Convolution with $|x-y|^{-2}$ is bounded by those two norms: use its $L^1$ norm for $|x-y|\leq1$ and its $L^2$ norm on the complement. This contribution is therefore exponentially small as well. The cutoff is fixed while taking the derivative at the chosen point. The lower bound in \eqref{eq:field-decay} follows by restricting the positive integral to a fixed ball of positive electron mass. Positivity and smoothness on compact sets complete the bounds for the ratios in \eqref{eq:scores} and their first two derivatives. Integration of $C(1+|y|)^{-4}$ outside a ball gives \eqref{eq:density-tail}.

Radial symmetry gives $\ip{\partial_j\phi}{\partial_k\phi}=G\delta_{jk}$. Oddness yields the first identity in \eqref{eq:calibration}. Integration by parts gives
\begin{equation}
 \int\partial_kf_j\,\phi^2
 =-2\int f_j\phi\partial_k\phi
 =G^{-1}\ip{\partial_j\phi}{\partial_k\phi}
 =\delta_{jk}.
\end{equation}
The decay in \eqref{eq:field-decay} makes the boundary terms vanish. Equations \eqref{eq:scores} and the orthogonality of the translation vectors give the remaining identities in \eqref{eq:calibration}.
\end{proof}

\begin{remark}
Since
\begin{equation}
    \int f(y)\dd\rho_0^q(y)
    =
    \int f(y+q)\dd\rho_0(y),
\end{equation}
the identities in \eqref{eq:calibration}, together with the boundedness of the second derivatives of $f$, imply
\begin{equation}
    \int f\dd\rho_0^q
    =
    q+O(|q|^2),
    \qquad
    q\to0.
\end{equation}
Thus the three integrals of $f$ provide, to first order, the displacement of a Pekar translate from the centered profile. This observation is relevant for the collective center coordinate and the density-observable estimates below.
\end{remark}

\subsection{The collective center coordinate}\label{subsec:center}

In this section we construct a collective center coordinate, called $B(\rho) \in \mathbb R^3$, for each measure in a fixed neighborhood of the Pekar manifold. On the family of Pekar translates, it is chosen such that it agrees exactly with the translation parameter:
\begin{equation}
    B(\rho_0^q)=q.
\end{equation}
Moreover, it is covariant under spatial translations, meaning that for all $a\in \mathbb R^3$
\begin{equation}
    B(\tau_a\rho)=B(\rho)+a ,
\end{equation}
where $(\tau_a\rho)(A)=\rho(A-a)$. Thus translating the measure by $a$ shifts its collective center coordinate by the same amount. This covariance will later be essential in the construction of the lift from the zero-momentum fiber to the electron-field Hilbert space. 

\begin{lemma}
\label{lem:center}
There are $\delta_0>0$ and a measurable map
$B:\mathcal U_{\delta_0}\to\R^3$ such that
\begin{equation}
\label{eq:center-equation}
\int f(y-B(\rho))\dd\rho(y)=0\qquad \text{and}
\qquad
B(\tau_q\rho)=B(\rho)+q.
\end{equation}
Moreover, if $d(\rho)<\delta\leq\delta_0$, then $
\norm{\tau_{-B(\rho)}\rho-\rho_0}_{\BL}\leq C\delta$, and  
\begin{equation}
\label{eq:center-estimates}
A_\rho:=\int Df(y-B(\rho))\dd\rho(y),
\qquad
\norm{A_\rho-I_3}\leq C\delta.
\end{equation}
In particular, the matrix
$A_\rho$ is invertible, with uniform bound $
\norm{A_\rho^{-1}}
\leq C$ for all $\rho\in\mathcal U_{\delta_0}$. If $\alpha^{-2}<\delta_0/4$, then we have 
uniformly in $\rho\in\mathcal U_{\delta_0/4}$ and $y\in\R^3$
\begin{equation}
\label{eq:center-increment}
\left|
B(\rho+\alpha^{-2}\delta_y)-B(\rho)
-\alpha^{-2}A_\rho^{-1}f(y-B(\rho))
\right|
\leq C\alpha^{-4}.
\end{equation}
\end{lemma}

\begin{figure}[t]
\centering\vspace{-2mm}
\hspace{10mm}\includegraphics[width=0.9\textwidth]{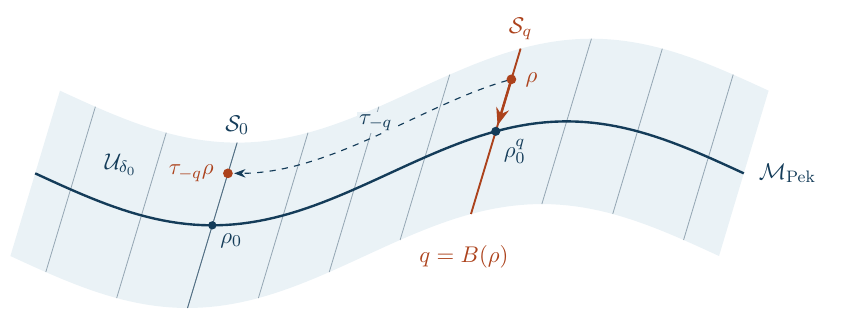}
\caption{Geometric interpretation of the collective center. The solid arrow indicates the projection of $\rho$ onto the Pekar manifold $\mathcal M_{\rm Pek}$ along the slice $\mathcal S_q$, where $q=B(\rho)$.}
\label{fig:collective-center}
\end{figure}

Before proving the lemma, we briefly discuss the geometric interpretation of the collective center coordinate. For each $q\in\R^3$, consider the set
\begin{align}
\mathcal S_q
&=\left\{\rho\in\mathcal M_+(\R^3):
\int f(y-q)\,\dd\rho(y)=0\right\}.
\end{align}
By \eqref{eq:calibration}, we have $\rho_0^q\in\mathcal S_q$ and, for small $a\in\R^3$,
\begin{align}
\int f(y-q)\,\dd\rho_0^{q+a}(y)
&=\int f(y+a)\,\dd\rho_0(y)
=a+O(|a|^2),\quad |a|\to 0. 
\end{align}
Thus, $\mathcal S_q$ intersects the Pekar manifold transversally at $\rho_0^q$. As shown in the proof below, for sufficiently small $r>0$, the slices
\begin{align}
\mathcal S_q^{(r)}
&=\left\{\rho\in\mathcal S_q:
\norm{\rho-\rho_0^q}_{\BL}<r\right\}
\end{align}
are pairwise disjoint and cover a sufficiently small neighborhood of the Pekar manifold. In particular, every measure $\rho$ in this neighborhood belongs to exactly one such local slice, and the collective center $B(\rho)$ is its translation parameter $q$. Accordingly, the map $\rho\mapsto\rho_0^{B(\rho)}$ can be viewed as a projection onto the Pekar manifold along these slices. Moreover, by translation covariance, the recentered measure $\tau_{-B(\rho)}\rho$ belongs to the slice $\mathcal S_0$, see Figure~\ref{fig:collective-center}.

\begin{proof}[Proof of Lemma \ref{lem:center}.]
Fix $0<\delta\leq\delta_0$ and $\rho\in\mathcal U_\delta$. Choose
$q_0\in\R^3$ such that
\begin{equation}
\label{eq:center-near-orbit}
\norm{\rho-\rho_0^{q_0}}_{\BL}<2\delta
\end{equation}
and define
\begin{equation}
\label{eq:center-map-F}
F_\rho(q):=\int f(y-q)\dd\rho(y),
\qquad q\in\R^3.
\end{equation}
By the calibration identities \eqref{eq:calibration}, we have
\begin{equation}
\label{eq:center-exact-calibration}
F_{\rho_0^{q_0}}(q_0)= 0,
\qquad
D_qF_{\rho_0^{q_0}}(q_0)
=
-I_3.
\end{equation}
By Lemma~\ref{lem:scores}, in particular \eqref{eq:scores} and
\eqref{eq:field-decay}, one has $f\in C_b^2(\R^3;\R^3)$. Hence $f$ and
$Df$ are bounded and Lipschitz, while $D^2f$ is bounded. Here $Df=(\partial_{y_k}f_j)_{j,k=1}^3$ is the Jacobian of $f$, and $I_3$ denotes the $3\times3$ identity matrix.

The definition of the bounded--Lipschitz norm and
\eqref{eq:center-near-orbit} give a constant $C_0<\infty$ such that
\begin{equation}
\label{eq:center-F-small}
|F_\rho(q_0)|\leq C_0\delta.
\end{equation}
Moreover,
\begin{equation}
\label{eq:center-DqF}
D_qF_\rho(q)
=
-\int Df(y-q)\dd\rho(y).
\end{equation}
Using \eqref{eq:center-near-orbit}, the second calibration identity in
\eqref{eq:calibration}, and the boundedness of $D^2f$, there is
$C_1<\infty$ such that
\begin{equation}
\label{eq:center-DF-small}
\norm{D_qF_\rho(q)+I_3}
\leq
C_1\bigl(\delta+|q-q_0|\bigr).
\end{equation}
Indeed, the contribution at $q=q_0$ is controlled componentwise by
\eqref{eq:center-near-orbit}, while the change from $q_0$ to $q$ is bounded
by $\norm{D^2f}_\infty |q-q_0|$ times the total mass of $\rho$. This mass
is uniformly bounded because the constant function $1$ is an admissible
bounded--Lipschitz test.

For $r>0$, we denote the open ball by
\begin{equation}
\mathcal B_r(q_0)
:=
\{q\in\R^3:|q-q_0|<r\}.
\end{equation}
Choose $r>0$ and then decrease $\delta_0>0$ so that
\begin{equation}
\label{eq:center-contraction-parameters}
C_1r\leq\frac18,
\qquad
C_1\delta_0\leq\frac18,
\qquad
2C_0\delta_0<\frac r4.
\end{equation}
It follows from \eqref{eq:center-DF-small} that
\begin{equation}
\label{eq:center-contraction-derivative}
\norm{D_qF_\rho(q)+I_3}
\leq\frac14,
\qquad
q\in\mathcal B_r(q_0).
\end{equation}

Next, we set
\begin{equation}
T_\rho(q):=q+F_\rho(q).
\end{equation}
For $q,q'\in\mathcal B_r(q_0)$, we apply the fundamental theorem of calculus and
\eqref{eq:center-contraction-derivative} to obtain
\begin{align}
|T_\rho(q)-T_\rho(q')| = \left| \int_0^1
D_qT_\rho\bigl(q'+t(q-q')\bigr)(q-q')\dd t \right|
&\leq
\frac14|q-q'|.
\label{eq:center-contraction}
\end{align}
Thus $T_\rho$ is a contraction on $\mathcal B_r(q_0)$ with Lipschitz
constant at most $1/4$.

If $|q-q_0|\leq2C_0\delta$, then
\begin{align}
|T_\rho(q)-q_0|
\leq
|T_\rho(q)-T_\rho(q_0)|+|F_\rho(q_0)| \leq
\frac14|q-q_0|+C_0\delta <
2C_0\delta.
\end{align}
Therefore $T_\rho$ maps the closed ball
$\overline{\mathcal B_{2C_0\delta}(q_0)}$ into itself. By the Banach
fixed-point theorem, it has a unique fixed point inside that ball. We define this
fixed point to be $B(\rho)$. The fixed-point equation is equivalent to
\begin{equation}
F_\rho(B(\rho))=0,
\end{equation}
which proves the first identity in \eqref{eq:center-equation}. Moreover,
\eqref{eq:center-contraction} implies that any two zeros of $F_\rho$ contained
in $\mathcal B_r(q_0)$ coincide.

We next show that the construction does not depend on the choice of $q_0$.
First note that for every $s>0$, one has
\begin{equation}
\label{eq:orbit-separation}
\inf_{|q|\geq s}
\norm{\rho_0-\rho_0^q}_{\BL}>0.
\end{equation}
For $q$ in a compact set not containing the origin, this follows from
continuity of $q\mapsto\rho_0^q$ and the absence of nonzero translation
periods of the nonzero integrable density $\rho_0$. For $|q|\to\infty$, a
compactly supported Lipschitz function with positive integral against
$\rho_0$ separates $\rho_0$ from $\rho_0^q$.

Suppose that $q_1$ also satisfies $
\norm{\rho-\rho_0^{q_1}}_{\BL}<2\delta$. Then
\begin{equation}
\norm{\rho_0^{q_1}-\rho_0^{q_0}}_{\BL}<4\delta.
\end{equation}
Applying \eqref{eq:orbit-separation} with $s=r/4$ and decreasing $\delta_0$
if necessary gives
\begin{equation}
|q_1-q_0|<\frac r4.
\end{equation}
The fixed point constructed from $q_1$ lies within $2C_0\delta<r/4$ of
$q_1$, and therefore belongs to $\mathcal B_r(q_0)$. It is a zero of the
same function $F_\rho$, so uniqueness in $\mathcal B_r(q_0)$ implies that
the two constructions coincide. Hence $B(\rho)$ is well defined on
$\mathcal U_{\delta_0}$. In particular,
\begin{equation}
\label{eq:center-exact-orbit}
B(\rho_0^q)=q.
\end{equation}

For translation covariance, let $a\in\R^3$. A change of variables gives
\begin{align}
\int
f\bigl(y-(B(\rho)+a)\bigr)
\dd(\tau_a\rho)(y)
&=
\int f(z-B(\rho))\dd\rho(z) =
0.
\end{align}
Moreover, $B(\rho)+a$ lies within $2C_0\delta$ of the translated
representative $q_0+a$. Uniqueness therefore gives
\begin{equation}
B(\tau_a\rho)=B(\rho)+a.
\end{equation}

The same contraction estimate also gives local continuity of $B$ in the
bounded--Lipschitz norm. Indeed, suppose that $\rho$ and $\sigma$ are both
sufficiently close to the same translate $\rho_0^{q_0}$, so that the
corresponding fixed-point maps $T_\rho$ and $T_\sigma$ are contractions on
the same ball $\mathcal B_r(q_0)$. Then
\begin{align}
|B(\rho)-B(\sigma)|
&=
|T_\rho(B(\rho))-T_\sigma(B(\sigma))| \leq
\frac14|B(\rho)-B(\sigma)|
+
C\norm{\rho-\sigma}_{\BL}.
\end{align}
Thus
\begin{equation}
|B(\rho)-B(\sigma)|
\leq
C\norm{\rho-\sigma}_{\BL}.
\end{equation}
Since for every $\rho\in\mathcal U_{\delta_0}$ there exists a neighborhood
of $\rho$ such that the corresponding fixed-point maps are contractions on
a common ball in $\R^3$, the estimate above shows that $B$ is locally
Lipschitz continuous in the bounded--Lipschitz norm. In particular, $B$ is
continuous and hence measurable.

From the fixed-point construction,
\begin{equation}
\label{eq:center-coordinate-close}
|B(\rho)-q_0|\leq2C_0\delta.
\end{equation}
Translation invariance of the bounded--Lipschitz norm,
\eqref{eq:center-near-orbit}, and
\begin{equation}
\norm{\rho_0^{q_0}-\rho_0^{B(\rho)}}_{\BL}
\leq
\| \phi\|^2 |q_0-B(\rho)|
\end{equation}
therefore imply
\begin{equation}
\norm{\tau_{-B(\rho)}\rho-\rho_0}_{\BL}
\leq
C\delta.
\end{equation}

Moreover,
\begin{align}
A_\rho
&:=
\int Df(y-B(\rho))\dd\rho(y)
=
\int Df(z)\dd(\tau_{-B(\rho)}\rho)(z).
\end{align}
Using the second calibration identity in \eqref{eq:calibration} and applying
the bounded--Lipschitz estimate componentwise to the entries of $Df$, we obtain
\begin{align}\label{eq:center-A-explicit}
\norm{A_\rho-I_3}
&=
\left\|
\int Df(z)\dd\bigl(\tau_{-B(\rho)}\rho-\rho_0\bigr)(z)
\right\|
\le 
C\norm{\tau_{-B(\rho)}\rho-\rho_0}_{\BL}
\leq
C\delta.
\end{align}
After decreasing $\delta_0$, $A_\rho$ is therefore uniformly invertible on
$\mathcal U_{\delta_0}$. This proves \eqref{eq:center-estimates}.

It remains to prove \eqref{eq:center-increment}. Let
$\rho\in\mathcal U_{\delta_0/4}$ and assume $\alpha^{-2}<\delta_0/4$.
By \eqref{eq:distance-properties},
\begin{equation}
d(\rho+\alpha^{-2}\delta_y)
\leq
d(\rho)+\alpha^{-2}
<
\frac{\delta_0}{2},
\end{equation}
so both collective center coordinates below are defined. Applying the local Lipschitz estimate for $B$ proved above, with
$\sigma=\rho+\alpha^{-2}\delta_y$, gives
\begin{align}\label{eq:center-increment-coarse}
\left|
B(\rho+\alpha^{-2}\delta_y)-B(\rho)
\right|
&\leq
C\norm{\alpha^{-2}\delta_y}_{\BL}
\leq
C\alpha^{-2}.
\end{align}

Finally, set $\Delta B=B(\rho+\alpha^{-2}\delta_y)-B(\rho)$. The center equation
\eqref{eq:center-equation} for $\rho+\alpha^{-2}\delta_y$ reads
\begin{align}
0
&=
\int
f\bigl(z-B(\rho)-\Delta B\bigr)
\dd\rho(z)
+
\alpha^{-2}
f\bigl(y-B(\rho)-\Delta B\bigr).
\end{align}
Subtracting the center equation for $\rho$ and expanding in $\Delta B$
gives
\begin{align}\label{eq:A:Delta:b}
0
&=
-A_\rho\Delta B
+
\alpha^{-2}f(y-B(\rho))
+
R_\alpha,
\end{align}
where the remainder satisfies
\begin{align}
|R_\alpha|
&\leq
C\left(
|\Delta B|^2
+
\alpha^{-2}|\Delta B|
\right).
\end{align}
Indeed, the first error comes from the second-order Taylor remainder in the
$\rho$-integral, while the second comes from expanding the contribution of
the added point mass. By \eqref{eq:center-increment-coarse},
$|\Delta B|\leq C\alpha^{-2}$, and therefore
\begin{align}
|R_\alpha|
&\leq
C\alpha^{-4}.
\end{align}
Multiplying \eqref{eq:A:Delta:b} by $A_\rho^{-1}$ proves
\eqref{eq:center-increment}.
\end{proof}

We conclude the discussion of the center coordinate with a simple
small-displacement expansion that will be used below in the estimation
of density observables on Gaussian-lifted states.

\begin{lemma}\label{lem:center-expansion}
Let $0<\delta\leq\delta_0$ and let $\sigma\in\mathcal U_{\delta_0}$ satisfy
\begin{align}
B(\sigma)&=0,
&
\norm{\sigma-\rho_0}_{\BL}&\leq C\delta.
\end{align}
Then, uniformly for $q$ in a fixed neighborhood of the origin,
\begin{align}\label{eq:center-expansion}
\int f\dd(\tau_q\sigma)
&=
A_\sigma q+O(|q|^2),
&
\int \phi^2\dd(\tau_q\sigma)
&=
\int\phi^4+O(\delta+|q|),
\end{align}
where, since $B(\sigma)=0$,
$A_\sigma=\int (Df)(y)\dd\sigma(y)$.
\end{lemma}

\begin{proof}
Since $B(\sigma)=0$, the center equation
\eqref{eq:center-equation} gives
$\int f\dd\sigma=0$. By the definition of the translated measure,
\begin{align}
\int f\dd(\tau_q\sigma)
&=
\int f(y+q)\dd\sigma(y).
\end{align}
Taylor expansion of $f$ therefore gives
\begin{align}
\int f\dd(\tau_q\sigma)
&=
\int
\left(
f(y)+(Df)(y)q+O(|q|^2)
\right)
\dd\sigma(y) = 
A_\sigma q+O(|q|^2).
\end{align}
The remainder is uniform because $D^2f$ is bounded and the total mass of
$\sigma$ is uniformly bounded for
$\norm{\sigma-\rho_0}_{\BL}\leq C\delta$.

For the second expansion, recall that
$\rho_0=\phi^2\dd y$. Since $\phi^2$ is bounded and Lipschitz, the
bounded--Lipschitz estimate gives
\begin{align}
\int\phi^2\dd\sigma
&=
\int\phi^2\dd\rho_0+O(\delta)
=
\int\phi^4+O(\delta).
\end{align}
Moreover,
\begin{align}
\int\phi^2\dd(\tau_q\sigma)
&=
\int\phi^2(y+q)\dd\sigma(y)
=
\int\phi^2\dd\sigma+O(|q|),
\end{align}
again uniformly for $\sigma$ in the stated neighborhood. This proves \eqref{eq:center-expansion}.
\end{proof}

\subsection{A fourth-degree centering observable}
\label{subsec:polynomial}

To construct a suitable observable that controls translations along the entire Pekar manifold, we combine the three test functions
$f_j$ from \eqref{eq:scores} with an additional overlap
observable. 

Set $a_0=\int\phi^4$ and define
\begin{equation}\label{eq:def:F0:S0}
F_0(q)=\int f\,\dd\rho_0^q,
\qquad
S_0(q)=\int\phi^2\,\dd\rho_0^q,
\qquad q\in\R^3.
\end{equation}
By the calibration identities \eqref{eq:calibration},
we have $F_0(0)=0$ and
$\partial_{q_k}F_{0,j}(0)=\delta_{jk}$. Hence
\begin{align}
F_0(q)&=q+O(|q|^2)
\qquad\text{as}\qquad |q|\to0.
\end{align}
On the other hand, the decay estimates from
Lemma~\ref{lem:scores} imply
\begin{align}
F_0(q)&\longrightarrow0
\qquad\text{as}\qquad |q|\to\infty.
\end{align}
Thus, $F_0$ detects small translations but cannot distinguish
the centered Pekar density from distant translates. The second observable is added to provide this distinction. Indeed,
\begin{equation}
S_0(q)
=
\int_{\R^3}\phi(y)^2\phi(y-q)^2\,\dd y
\end{equation}
measures the overlap between the centered Pekar density
and its translate by $q$. By Cauchy--Schwarz,
$S_0(q)\leq a_0$, with equality only for $q=0$.
Moreover,
\begin{align}
S_0(q)&\longrightarrow0
\qquad\text{as}\qquad |q|\to\infty,
\end{align}
and the regularity of $\phi$ implies
\begin{equation}
0\leq a_0-S_0(q)\leq C|q|^2
\end{equation}
for sufficiently small $|q|$.

We may therefore fix $r_0>0$ sufficiently small so that
\begin{equation}
|F_0(q)|\geq\frac12|q|,
\qquad
0\leq a_0-S_0(q)\leq C|q|^2
\end{equation}
for all $|q|\leq r_0$. Since $S_0$ has its unique
maximum at the origin and vanishes at infinity,
we can further choose $\gamma>0$ such that
\begin{equation}
a_0-S_0(q)\geq 2\gamma
\qquad\text{for all}\qquad |q|\geq r_0.
\end{equation}

Combining the local control provided by $F_0$ with the separation of distant translates provided by $S_0$, we obtain a polynomial that controls the displacement from the centered Pekar profile uniformly along the entire Pekar manifold.

\begin{lemma}\label{lem:polynomial}
There exist constants $\lambda,c,C>0$ such that the polynomial
\begin{align}\label{eq:polynomial}
P_4(z,t)
&=
|z|^2
+
\lambda(t-a_0)^2
\bigl((t-a_0)^2-\gamma^2\bigr),
\qquad z\in\R^3,\ t\in\R,
\end{align}
satisfies
\begin{align}\label{eq:polynomial-orbit}
P_4(F_0(q),S_0(q))
&\geq c\min\{|q|^2,1\},\qquad
\norm{\phi^q-\phi}^2
\leq C P_4(F_0(q),S_0(q))
\end{align}
for every $q\in\R^3$.
\end{lemma}
\begin{proof}
For $|q|\leq r_0$, the preceding estimates give
\begin{equation}
|F_0(q)|^2\geq\frac14|q|^2,
\qquad
0\leq a_0-S_0(q)\leq C|q|^2.
\end{equation}
The negative part of the quartic term in
\eqref{eq:polynomial} is therefore bounded below by
$-\lambda\gamma^2C^2|q|^4$.
Choosing $\lambda>0$ sufficiently small, we obtain
\begin{equation}
P_4(F_0(q),S_0(q))
\geq\frac18|q|^2
\qquad\text{for}\qquad |q|\leq r_0.
\end{equation}

For $|q|\geq r_0$, we have
$a_0-S_0(q)\geq2\gamma$, and hence
\begin{equation}
P_4(F_0(q),S_0(q))
\geq 12\lambda\gamma^4>0.
\end{equation}
Combining the two regions proves the first estimate
in \eqref{eq:polynomial-orbit}.

Finally, the fundamental theorem of calculus and
the triangle inequality give
\begin{equation}
\norm{\phi^q-\phi}^2
\leq
\min\left\{
|q|^2\norm{\nabla\phi}^2,
4\norm{\phi}^2
\right\}
\leq C\min\{|q|^2,1\}.
\end{equation}
The second estimate in \eqref{eq:polynomial-orbit}
now follows from the first.
\end{proof}

\section{A priori estimates and localization tools}

\label{sec:vertices}

The weighted Lieb--Yamazaki bounds and the Fock-space IMS formula
used in this section are collected in
Appendices~\ref{app:weighted-maps} and \ref{app:configuration-ims}.
We first derive kinetic-energy and phonon-number bounds,
then introduce the broad envelope map, which allows us to transfer
estimates from the electron-field space to the zero-momentum fiber,
and finally specify the phonon-number and empirical-measure
cutoffs used later in the proof.

\subsection{Kinetic energy and phonon-number bounds}
\label{subsec:closed-forms}

For completeness, we state the standard lower bounds for the Hamiltonian obtained from the
Lieb--Yamazaki estimates of Lemma~\ref{lem:weighted} with the trivial weight
$R_n\equiv1$. These bounds will be used repeatedly to control the kinetic
energy and phonon number of low-energy states.

\begin{lemma}\label{lem:energy-window-bounds}
There exist constants $c_*,C_*>0$ such that, for all $\alpha\geq1$,
\begin{align}
\ip{\Psi}{H_\alpha\Psi}
&\geq
c_*\left(
\|\nabla_x\Psi\|^2
+
\alpha^{-2}\|N^{1/2}\Psi\|^2
\right)
-
C_*\|\Psi\|^2,
\label{eq:coercivity-full}
\\
\ip{u}{H_\alpha(0)u}
&\geq
c_*\left(
\|P_fu\|^2
+
\alpha^{-2}\|N^{1/2}u\|^2
\right)
-
C_*\|u\|^2.
\label{eq:coercivity}
\end{align}
\end{lemma}

\begin{proof}
We split $v=v_{\leq\Lambda}+v_{>\Lambda}$ and apply
Lemma~\ref{lem:weighted} with $R_n\equiv1$ to the high-frequency
part and the annihilation operator bounds
\eqref{eq:creation-bounds} and \eqref{eq:full-creation-bounds}
to the low-frequency part.
Choosing $\Lambda$ sufficiently large and using
$2ab\leq\varepsilon a^2+\varepsilon^{-1}b^2$ with $\varepsilon$
sufficiently small, we can absorb the interaction terms into
the kinetic-energy and phonon-number terms, up to a constant
times the squared norm. This yields the stated bounds.
\end{proof}

\subsection{The broad envelope map}\label{subsec:envelope}

The condensation estimates \eqref{eq:moment}--\eqref{eq:shifted-input}
are formulated for states in the electron-field Hilbert space, whereas later we need
their consequences for states of the zero-momentum
fiber. We therefore introduce a map from fiber states to electron-field states
that preserves translation invariant functions of the empirical phonon
measure.  

For $Y=(y_1,\ldots,y_n)\in(\R^3)^n$ and $x\in\R^3$, we write
\begin{align}\label{eq:Y-x:notation}
Y-x=(y_1-x,\ldots,y_n-x).
\end{align}
We fix a real-valued function $\xi\in C_c^\infty(\R^3)$ with
$\|\xi\|_2=1$ and set $\xi_R(x)=R^{-3/2}\xi(x/R)$ for $R>0$.
We then define the linear map $E_R:\F\to\mathcal H$ by
\begin{equation}\label{eq:envelope}
(E_Ru)_n(x,Y)=\xi_R(x)u_n(Y-x).
\end{equation}
The substitution $Y=Z+x$ shows that $E_R$ is an isometry and
preserves the phonon-number expectation.
Moreover, differentiating with respect to $x$ at fixed $Y$, we obtain
\begin{align}
\norm{\nabla_x E_Ru}^2
&=\norm{P_fu}^2+\norm{\nabla\xi_R}^2\norm{u}^2,
\end{align}
where the cross term vanishes since
$\int_{\R^3}\xi_R(x)\nabla\xi_R(x)\dd x=0$.
In particular, $E_R$ maps $\mathcal Q(H_\alpha(0))$ into
$\mathcal Q(H_\alpha)$.
Since $v_x(z+x)=v(z)$, the interaction energy is also preserved.
Consequently,
\begin{equation}\label{eq:envelope-energy}
\ip{E_Ru}{H_\alpha E_Ru}
=\ip{u}{H_\alpha(0)u}+\|\nabla\xi_R\|^2\|u\|^2,
\qquad u\in\mathcal Q(H_\alpha(0)).
\end{equation}
Since $H_\alpha\geq E_\alpha\geq e^{\rm Pek}-C\alpha^{-2}$
and $\|\nabla\xi_R\|^2=R^{-2}\|\nabla\xi\|^2$,
letting $R\to\infty$ yields the bound
\begin{equation}\label{eq:ground-fiber}
\ip{u}{H_\alpha(0)u}
\geq(e^{\rm Pek}-C\alpha^{-2})\|u\|^2.
\end{equation}

For any nonnegative measurable functional $\mathfrak G$ satisfying
$\mathfrak G(\tau_a\rho)=\mathfrak G(\rho)$ for all $a\in\R^3$,
the same substitution gives
\begin{equation}\label{eq:envelope-statistics}
\E_{E_Ru}[\mathfrak G(\rho_\alpha)]
=\E_u[\mathfrak G(\rho_\alpha)],
\qquad \|u\|=1.
\end{equation}
For a general measure functional, the left-hand side instead
involves an average of $\mathfrak G(\tau_x\rho_\alpha(Z))$
against $|\xi_R(x)|^2\dd x$ and need not agree with the
right-hand side.

\subsection{Configuration cutoffs and the IMS estimate}
\label{subsec:ims}

We now introduce the two pairs of multiplication cutoffs used in the localization arguments below. For each pair, we specify the corresponding multipliers $\ell_{i,n}(Y)$, $i=1,2$, in the notation of Lemma~\ref{lem:configuration-ims}, and verify the one-phonon increment bound \eqref{eq:cutoff-increment} required for the IMS estimates \eqref{eq:ims-full} and \eqref{eq:ims}.

To this end, we choose a smooth cutoff profile $\chi:[0,\infty)\to[0,1]$, equal to one on $[0,1/2]$ and equal to zero on $[1,\infty)$, such that $\chi^\perp=\sqrt{1-\chi^2}$ is smooth.

\medskip
\noindent\textbf{Phonon-number localization.}
For $C_0>0$, to be chosen in Section~\ref{subsec:coarse-number}, we take
\begin{align}
\ell_{1,n}(Y)&=\chi\!\left(\frac{n}{2C_0\alpha^2}\right),
&
\ell_{2,n}(Y)&=\chi^\perp\!\left(\frac{n}{2C_0\alpha^2}\right).
\end{align}
The corresponding multiplication operators on $\F$ are
\begin{align}\label{eq:number-cutoff-operators}
\chi_0&=\chi\!\left(\frac{N}{2C_0\alpha^2}\right),
&
\chi_0^\perp&=\chi^\perp\!\left(\frac{N}{2C_0\alpha^2}\right).
\end{align}
Thus, for every $u\in\F$, the state $\chi_0u$ satisfies the spectral phonon-number bound $N\leq 2C_0\alpha^2$, while $\chi_0^\perp u$ is spectrally supported in $N\geq C_0\alpha^2$. By the boundedness of the derivatives of $\chi$ and $\chi^\perp$, we have the increment bound
\begin{align}\label{eq:number-cutoff-increment}
\sum_{i=1}^2
\left|\ell_{i,n+1}(Y,y)-\ell_{i,n}(Y)\right|^2
&\leq C\alpha^{-4}.
\end{align}

\medskip
\noindent\textbf{Localization near the Pekar manifold.}
For $\delta>0$, we instead take
\begin{align}
\ell_{1,n}(Y)&=\chi\!\left(\frac{d(\rho_\alpha(Y))}{\delta}\right),
&
\ell_{2,n}(Y)&=\chi^\perp\!\left(\frac{d(\rho_\alpha(Y))}{\delta}\right).
\end{align}
We denote the corresponding operators on $\F$ by $L_{\delta,\alpha}$ and $L_{\delta,\alpha}^\perp$, respectively, so that
\begin{align}\label{eq:density-cutoff}
(L_{\delta,\alpha}u)_n(Y)&=\ell_{1,n}(Y)u_n(Y),
&
(L_{\delta,\alpha}^\perp u)_n(Y)&=\ell_{2,n}(Y)u_n(Y).
\end{align}
Thus, for every $u\in\F$, the state $L_{\delta,\alpha}u$ is supported on configurations satisfying $d(\rho_\alpha(Y))\leq\delta$, while $L_{\delta,\alpha}^\perp u$ is supported on configurations satisfying $d(\rho_\alpha(Y))\geq\delta/2$. Since $\rho_\alpha(Y,y)=\rho_\alpha(Y)+\alpha^{-2}\delta_y$, \eqref{eq:distance-properties} implies
\begin{align}
|d(\rho_\alpha(Y,y))-d(\rho_\alpha(Y))|
&\leq\alpha^{-2}.
\end{align}
By the boundedness of the derivatives of $\chi$ and $\chi^\perp$, we thus obtain the increment bound
\begin{align}\label{eq:density-cutoff-increment}
\sum_{i=1}^2
\left|\ell_{i,n+1}(Y,y)-\ell_{i,n}(Y)\right|^2
&\leq \frac{C}{\alpha^4\delta^2}.
\end{align}

Both pairs of multipliers are translation invariant and their squares sum to one. Hence the fiber IMS estimate \eqref{eq:ims} applies with $\kappa=C\alpha^{-4}$ in the first case and $\kappa=C\alpha^{-4}/\delta^2$ in the second.

The two pairs of cutoff operators will be used in Lemmas~\ref{lem:coarse-number} and \ref{lem:fixed-tube-cutoff}, respectively. In both cases, we apply the localization bound established in Lemma~\ref{lem:gap-localization}. Given an energy gap on the exterior region and a bound on the IMS error, this lemma allows us to control both the loss of norm and the increase in energy upon localization and normalization.

\subsection{Phonon-number localization}
\label{subsec:coarse-number}

The Brooks--Seiringer estimates \eqref{eq:moment}--\eqref{eq:shifted-input}
require a spectral phonon-number bound $N\leq C\alpha^2$. We impose this
bound on low-energy fiber trial spaces using the cutoff operators
$\chi_0$ and $\chi_0^\perp$ defined in \eqref{eq:number-cutoff-operators}.

\begin{lemma}\label{lem:coarse-number}
For every $D_0>0$, there are $C_0,C>0$ and $\alpha_0\geq1$ such that,
for $\alpha\geq\alpha_0$ and normalized $u\in \mathcal Q(H_\alpha(0))$ with
$\langle u,H_\alpha(0)u\rangle\leq e^{\rm Pek}+D_0\alpha^{-2}$,
\begin{align}\label{eq:energy-window}
 \|\chi_0^\perp u\|^2&\leq C\alpha^{-2},
 &\frac{\langle\chi_0u,H_\alpha(0)\chi_0u\rangle}{\|\chi_0u\|^2}
 &\leq\langle u,H_\alpha(0)u\rangle+C\alpha^{-4}.
\end{align}
In particular, $\chi_0$ is injective on every trial space whose unit
sphere lies in this energy window.
\end{lemma}
\begin{proof}
By \eqref{eq:coercivity}, choose $C_0$ sufficiently large so that
\begin{align}\label{eq:number-exterior-fiber}
\langle v,H_\alpha(0)v\rangle
&\geq(e^{\rm Pek}+1)\|v\|^2
\qquad\text{when}\qquad \one_{\{N\geq C_0\alpha^2\}}v=v.
\end{align}
In particular, this lower bound applies to $\chi_0^\perp u$. The assumed energy bound on $u$ together with
\eqref{eq:coercivity} then gives
\begin{align}
\norm{P_fu}^2+\alpha^{-2}\norm{N^{1/2}u}^2\leq C.
\end{align}
Combining \eqref{eq:number-cutoff-increment} with the IMS
estimate \eqref{eq:ims}, we thus obtain an IMS error of order
$\alpha^{-4}$.

We can therefore apply Lemma~\ref{lem:gap-localization} with
$T=H_\alpha(0)$, $X=\chi_0$, $Y=\chi_0^\perp$,
$E=e^{\rm Pek}$, $a=C\alpha^{-2}$, $d=D_0\alpha^{-2}$,
$g=1$, and $\varepsilon=C\alpha^{-4}$.
The required global lower bound follows from
\eqref{eq:ground-fiber}.
For sufficiently large $\alpha$, this proves both estimates
in \eqref{eq:energy-window} and the injectivity statement.
\end{proof}

\section{Localization and centered condensation }
\label{sec:orbit}

In this section, we derive the localization and condensation estimates needed in the remainder of the proof. We first show that low-energy states concentrate near the Pekar manifold, initially in the electron-field space and then in the zero-momentum fiber. This allows us to localize low-energy fiber trial spaces to a fixed neighborhood of the Pekar manifold, where the collective center coordinate $B(\rho)$ from Section~\ref{subsec:center} is well-defined. We then establish a criterion for condensation around the centered Pekar state in terms of the fourth-degree observable from Section~\ref{subsec:polynomial} and derive estimates for fluctuations of bounded density observables. In Section~\ref{sec:lift}, we verify the assumptions of this criterion for Gaussian-lifted states and use the fluctuation estimates to evaluate the energy cost of the lift.

\subsection{Concentration of electron-field states near the Pekar manifold}
\label{subsec:orbit-concentration}

We begin in the electron-field space, where we can apply Proposition~\ref{prop:Brooks-Seiringer}. While this proposition provides estimates for finite-body observables of the empirical phonon measure, we need to show that $\rho_\alpha$ lies, with high probability, in a fixed bounded--Lipschitz neighborhood of the Pekar manifold. The main technical ingredient for deducing this concentration property from the finite-body estimates is provided in Appendix~\ref{app:finite-body-detection}.

For a normalized vector $\Psi\in\mathcal H$, the expectation $\E_\Psi$ was
defined in \eqref{eq:measure-functional-expectations}. We use the
corresponding probability notation
\begin{align}\label{eq:configuration-probability}
\Prob_\Psi\{\rho_\alpha\in A\}
&:=
\E_\Psi\!\left[\one_A(\rho_\alpha)\right],
\end{align}
where $A\subset\mathcal M_+(\R^3)$ is Borel with respect to the topology
induced by $\norm{\cdot}_{\BL}$.

For fixed $C_0>0$ and $0\leq\varepsilon_\alpha\leq1$, we consider the class of low-energy states with spectral phonon-number cutoff
\begin{align}\label{eq:low-energy-class}
\mathcal C_\alpha
&=
\left\{
\Psi\in\mathcal Q(H_\alpha):
\norm{\Psi}=1,\ 
\one_{\{N\leq C_0\alpha^2\}}\Psi=\Psi,\ 
\ip{\Psi}{H_\alpha\Psi}\leq e^{\rm Pek}+\varepsilon_\alpha
\right\}.
\end{align}
The following lemma provides a quantitative concentration estimate near the Pekar manifold, uniformly over all states in $\mathcal C_\alpha$.

\begin{lemma}\label{lem:translated-pekar-concentration}
For every $\delta>0$ there is $C_{\delta,C_0}>0$ such that,
for all sufficiently large $\alpha$,
\begin{align}\label{eq:full-orbit-concentration}
\sup\limits_{\Psi\in\mathcal C_\alpha}
\Prob_\Psi\{d(\rho_\alpha)>\delta\}
&\leq
C_{\delta,C_0}\left(\sqrt{\varepsilon_\alpha}+\alpha^{-2/29}\right).
\end{align}
\end{lemma}

\begin{proof}
We fix $\delta>0$. By Corollary~\ref{cor:finite-measure-detection}, applied to $\rho_*=\rho_0$, there exist an integer $k\geq1$, a bounded real translation invariant $k$-body kernel $F$, and a constant $c_\delta>0$ such that
\begin{align}\label{eq:orbit-detector-bound}
\one_{\{d(\rho)>\delta\}}
&\leq c_\delta^{-2}
\left(
\abs{\rho(\R^3)-\rho_0(\R^3)}^2
+\abs{\mathfrak G_F(\rho)-\mathfrak G_F(\rho_0)}^2
\right)
\end{align}
for every $\rho\in\mathcal M_+(\R^3)$.

We now evaluate \eqref{eq:orbit-detector-bound} at the empirical phonon measure $\rho=\rho_\alpha(Y)$ and take expectations with respect to $\Psi\in\mathcal C_\alpha$. Expanding both squares, we apply Proposition~\ref{prop:Brooks-Seiringer} with $M=2k$ and $b=0$ to the constant kernels of degrees one and two, as well as to $F$ and $F\otimes F$. Using $\mathfrak G_{F\otimes F}(\rho)=\mathfrak G_F(\rho)^2$ and recombining the resulting classical terms into squares, we obtain
\begin{align}
\Prob_\Psi\{d(\rho_\alpha)>\delta\}
&\leq c_\delta^{-2}
\E_\Psi\left[
\abs{\rho_\alpha(\R^3)-\rho_0(\R^3)}^2
+\abs{\mathfrak G_F(\rho_\alpha)-\mathfrak G_F(\rho_0)}^2
\right]\nonumber\\
&\leq c_\delta^{-2}\int_{\R^3}
\left(
\abs{\rho_0^q(\R^3)-\rho_0(\R^3)}^2
+\abs{\mathfrak G_F(\rho_0^q)-\mathfrak G_F(\rho_0)}^2
\right)\dd\mu(q)\nonumber\\
&\quad+C_{\delta,C_0}\left(\sqrt{\varepsilon_\alpha}+\alpha^{-2/29}\right).
\end{align}
By translation invariance, the integrand vanishes identically. Since the error bound is uniform for $\Psi\in\mathcal C_\alpha$, this proves the claim.
\end{proof}

\subsection{Concentration of fiber states near the Pekar manifold}
\label{subsec:fiber-concentration}

The preceding concentration result is formulated in the electron-field space. To transfer it to the zero-momentum fiber, we use the broad envelope map from Section~\ref{subsec:envelope}, which increases the energy only by the kinetic energy of the envelope and preserves the expectation of every translation invariant functional of the empirical phonon measure, see \eqref{eq:envelope-statistics}.

We fix $C_0>0$ and ${0\leq\varepsilon_\alpha\leq1/2}$, and consider the class
\begin{align}
\mathcal C_\alpha^{\rm fib}
=
\left\{
u\in\mathcal Q(H_\alpha(0)) :\norm{u}=1,
\ \one_{\{N\leq C_0\alpha^2\}}u=u,
\ \ip{u}{H_\alpha(0)u}\leq e^{\rm Pek}+\varepsilon_\alpha
\right\}.
\end{align}
\begin{corollary}\label{cor:fiber-orbit}
For every $\delta>0$ there is $C_{\delta,C_0}>0$ such that,
for all sufficiently large $\alpha$,
\begin{align}\label{eq:fiber-orbit-concentration}
\sup\limits_{u\in\mathcal C_\alpha^{\rm fib}}
\Prob_u\{d(\rho_\alpha)>\delta\}
&\leq
C_{\delta,C_0}\left(\sqrt{\varepsilon_\alpha}+\alpha^{-2/29}\right).
\end{align}
\end{corollary}
\begin{proof}
Let $u\in\mathcal C_\alpha^{\rm fib}$ and consider the  map $E_R$ from \eqref{eq:envelope} with $R=\alpha^2$. By \eqref{eq:envelope-energy}, we have
\begin{align}
\ip{E_Ru}{H_\alpha E_Ru}
&=\ip{u}{H_\alpha(0)u}+O(\alpha^{-4}) \leq e^{\rm Pek}+\varepsilon_\alpha+C\alpha^{-4},
\end{align}
uniformly for $u\in\mathcal C_\alpha^{\rm fib}$. Moreover, $E_R$ preserves the norm and the spectral phonon-number bound. By \eqref{eq:distance-properties}, the functional $\rho\mapsto\one_{\{d(\rho)>\delta\}}$ is translation invariant. Hence \eqref{eq:envelope-statistics} gives
\begin{align}
\Prob_{E_Ru}\{d(\rho_\alpha)>\delta\}
&=\Prob_u\{d(\rho_\alpha)>\delta\}.
\end{align}
Applying Lemma~\ref{lem:translated-pekar-concentration} to $E_Ru$ with energy excess $\varepsilon_\alpha+C\alpha^{-4}$ then proves \eqref{eq:fiber-orbit-concentration}.
\end{proof}

\subsection{Exterior energy gap and localization near the Pekar manifold}
\label{subsec:fixed-cutoff}

In Corollary~\ref{cor:fiber-orbit}, we showed that, for low-energy fiber states satisfying a spectral phonon-number bound, the component outside any fixed neighborhood of the Pekar manifold has vanishing norm as $\alpha\to\infty$. We now use this concentration estimate to establish a uniform positive energy gap above $e^{\rm Pek}$ for states satisfying the same phonon-number bound and supported outside a fixed neighborhood of the Pekar manifold. Combining this exterior energy gap with the IMS estimate \eqref{eq:ims} then allows us to localize low-energy fiber states to any fixed neighborhood of the Pekar manifold with quantitative control of the loss of norm and the increase in energy.

\begin{lemma}\label{lem:outer-gap}
For every $\delta>0$ and $C_0>0$, there exist
$\epsilon_{\delta,C_0}>0$ and $\alpha_{\delta,C_0}\geq1$ such that, for all
$\alpha\geq\alpha_{\delta,C_0}$ and every
$u\in\mathcal Q(H_\alpha(0))$ satisfying $
\one_{\{N\leq C_0\alpha^2\}}u=u$ and $
\one_{\{d(\rho_\alpha)\geq\delta\}}u=u$, one has
\begin{equation}\label{eq:outer-gap}
\ip{u}{H_\alpha(0)u}
\geq
(e^{\rm Pek}+\epsilon_{\delta,C_0})\norm{u}^2.
\end{equation}
\end{lemma}

\begin{proof}
We fix $\delta>0$ and $C_0>0$. Let $C_{\delta/2,C_0}$ be the constant from Corollary~\ref{cor:fiber-orbit} applied with radius $\delta/2$. Choose $0<\epsilon_{\delta,C_0}\leq1/2$ sufficiently small that $C_{\delta/2,C_0}\sqrt{\epsilon_{\delta,C_0}}<1/3$, and then choose $\alpha_{\delta,C_0}$ sufficiently large that Corollary~\ref{cor:fiber-orbit} applies and $C_{\delta/2,C_0}\alpha^{-2/29}<1/3$ for all $\alpha\geq\alpha_{\delta,C_0}$.

Suppose that a normalized $u$ satisfies the support conditions of the lemma but $\ip{u}{H_\alpha(0)u}\leq e^{\rm Pek}+\epsilon_{\delta,C_0}$. Applying Corollary~\ref{cor:fiber-orbit} with energy excess $\epsilon_{\delta,C_0}$ then yields the contradiction
\begin{align}
1
&=\Prob_u\left\{d(\rho_\alpha)>\frac{\delta}{2}\right\}
\leq C_{\delta/2,C_0}
\left(\sqrt{\epsilon_{\delta,C_0}}+\alpha^{-2/29}\right)<1.
\end{align}
Hence \eqref{eq:outer-gap} holds for normalized $u$, and the general case follows by homogeneity.
\end{proof}

The above argument yields a positive energy gap for every fixed $\delta>0$, but provides no quantitative information on the dependence of $\epsilon_{\delta,C_0}$ on $\delta$. We note that this is sufficient for our purposes, since the tube radius will be chosen independently of $\alpha$.

We now combine the exterior energy gap with the IMS estimate \eqref{eq:ims} for the multiplication operators $L_{\delta,\alpha}$ and $L_{\delta,\alpha}^\perp$ defined in \eqref{eq:density-cutoff}.

\begin{lemma}\label{lem:fixed-tube-cutoff}
Fix $\delta>0$, $C_0>0$, and $D_0>0$. Then there exist $C>0$ and
$\alpha_0\geq1$, depending only on these fixed parameters, such that, for all
$\alpha\geq\alpha_0$ and every normalized
$u\in\mathcal Q(H_\alpha(0))$ satisfying
\begin{equation}
\one_{\{N\leq C_0\alpha^2\}}u=u,
\qquad
\ip{u}{H_\alpha(0)u}
\leq
e^{\rm Pek}+D_0\alpha^{-2},
\end{equation}
one has
\begin{equation}\label{eq:fixed-tube-mass}
  \norm{L_{\delta,\alpha}^\perp u}^2
\leq
C\alpha^{-2}   \qquad \text{and}   \qquad  \frac{
\ip{L_{\delta,\alpha}u}
{H_\alpha(0)L_{\delta,\alpha}u}
}{
\norm{L_{\delta,\alpha}u}^2
}
\leq
\ip{u}{H_\alpha(0)u}
+
C\alpha^{-4} 
\end{equation}
Moreover, for sufficiently large $\alpha$, the map
$L_{\delta,\alpha}$ is injective on every trial space whose unit sphere
satisfies the above assumptions.
\end{lemma}
\begin{proof}
The operators $L_{\delta,\alpha}$ and $L_{\delta,\alpha}^\perp$ commute with $N$ and hence preserve the spectral phonon-number bound $N\leq C_0\alpha^2$. Since $L_{\delta,\alpha}^\perp u$ is supported in $d(\rho_\alpha)\geq\delta/2$, Lemma~\ref{lem:outer-gap} gives
\begin{align}
\ip{L_{\delta,\alpha}^\perp u}
{H_\alpha(0)L_{\delta,\alpha}^\perp u}
&\geq
(e^{\rm Pek}+\epsilon_{\delta/2,C_0})\norm{L_{\delta,\alpha}^\perp u}^2.
\end{align}

By \eqref{eq:density-cutoff-increment}, the multipliers corresponding to $L_{\delta,\alpha}$ and $L_{\delta,\alpha}^\perp$ satisfy \eqref{eq:cutoff-increment} with $\kappa =C\alpha^{-4}/\delta^2$. Moreover, the assumed energy bound on $u$ together with \eqref{eq:coercivity} gives
\begin{align}
\norm{P_fu}^2+\alpha^{-2}\norm{N^{1/2}u}^2\leq C.
\end{align}
Since $\delta$ is fixed, the IMS estimate \eqref{eq:ims} thus yields
\begin{align}\label{eq:fixed-tube-ims}
\ip{L_{\delta,\alpha}u}{H_\alpha(0)L_{\delta,\alpha}u}
+
\ip{L_{\delta,\alpha}^\perp u}
{H_\alpha(0)L_{\delta,\alpha}^\perp u}
&\leq
\ip{u}{H_\alpha(0)u}
+C\alpha^{-4}.
\end{align}

We now apply Lemma~\ref{lem:gap-localization} with $T=H_\alpha(0)$, $X=L_{\delta,\alpha}$, $Y=L_{\delta,\alpha}^\perp$, $E=e^{\rm Pek}$, $a=C\alpha^{-2}$, $d=D_0\alpha^{-2}$, $g=\epsilon_{\delta/2,C_0}$, and $\varepsilon=C\alpha^{-4}$. The required global lower bound follows from \eqref{eq:ground-fiber}. Since $\epsilon_{\delta/2,C_0}>0$ is independent of $\alpha$, all assumptions of the lemma are satisfied for sufficiently large $\alpha$. This proves \eqref{eq:fixed-tube-mass} and the injectivity statement.
\end{proof}

\subsection{A criterion for centered condensation}
\label{subsec:centered-class}

The following lemma provides a sufficient criterion for centered condensation in terms of the fourth-degree polynomial introduced in Lemma~\ref{lem:polynomial}. The key observation is that, when evaluated on translated Pekar measures, this polynomial controls the displacement from the centered Pekar measure. Together with Proposition~\ref{prop:Brooks-Seiringer}, this implies that, for low-energy states whose expectation of the polynomial is bounded above by $C\alpha^{-2}$, the associated probability measure $\mu$ over translations concentrates near the origin. The criterion is one-sided, since the polynomial need not be nonnegative on arbitrary empirical measures.

\begin{lemma}\label{lem:condensation}
Fix $C_0,D_0>0$. Let $\Psi\in\mathcal Q(H_\alpha)$ be normalized and satisfy $\one_{\{N\leq C_0\alpha^2\}}\Psi=\Psi$ and
\begin{align}\label{eq:centered-input}
\ip{\Psi}{H_\alpha\Psi}
&\leq e^{\rm Pek}+D_0\alpha^{-2},
&
\mathbb E_\Psi\!\left[
P_4\!\left(\int f\,\dd\rho_\alpha,\int\phi^2\,\dd\rho_\alpha\right)
\right]
&\leq D_0\alpha^{-2}.
\end{align}
Set $w=W(\alpha\phi)^*\Psi$. Then there exists a constant $C>0$, depending only on $C_0$ and $D_0$, such that, for all sufficiently large $\alpha$,
\begin{align}\label{eq:condensation}
\alpha^{-2}\ip{w}{Nw}
&\leq C\alpha^{-2/29},
&
\ip{w}{A_{\rm el}w}
&\leq C\alpha^{-1/29},
&
\norm{Qw}
&\leq C\alpha^{-1/58},
\end{align}
where $A_{\rm el}$ and $Q$ are defined in \eqref{eq:electron}. Moreover, we have $\norm{\nabla_xw}\leq C$.
\end{lemma}

\begin{proof}
The energy estimate \eqref{eq:coercivity-full}, together with the first estimate in \eqref{eq:centered-input}, gives $\norm{\nabla_x\Psi}+\alpha^{-1}\norm{N^{1/2}\Psi}\leq C$. Since $W(\alpha\phi)$ acts only on the phonon variables, it follows that $\norm{\nabla_xw}\leq C$.

We apply Proposition~\ref{prop:Brooks-Seiringer} with $M=4$, $b=\phi$ and $\varepsilon_\alpha=D_0\alpha^{-2}$, and let $\mu$ be the resulting probability measure. In particular, the errors in \eqref{eq:moment} and \eqref{eq:shifted-input} are both of order $\alpha^{-2/29}$.

Expanding the polynomial $P_4$ defined in \eqref{eq:polynomial} and using the boundedness of $f$ and $\phi^2$, we find a constant $c\in\R$ and bounded real kernels $K_k$ on $(\R^3)^k$, $1\leq k\leq4$, such that
\begin{align}
P_4\left(\int f\dd\rho,\int\phi^2\dd\rho\right)
&=
c+\sum_{k=1}^4\mathfrak G_{K_k}(\rho).
\end{align}
Using the definitions of $F_0$ and $S_0$ in \eqref{eq:def:F0:S0}, we therefore obtain from \eqref{eq:moment} that
\begin{align}
\left|
\E_\Psi\left[
P_4\left(\int f\dd\rho_\alpha,\int\phi^2\dd\rho_\alpha\right)\right]
-
\int P_4(F_0(q),S_0(q))\dd\mu(q)
\right|
&\leq C\alpha^{-2/29}.
\end{align}
Combining this with the second assumption in \eqref{eq:centered-input} and \eqref{eq:polynomial-orbit} yields
\begin{align}
0\leq
\int P_4(F_0(q),S_0(q))\dd\mu(q)
&\leq C\alpha^{-2/29},
\label{eq:orbit-centering-small}\\
\int\min\{|q|^2,1\}\dd\mu(q)
&\leq C\alpha^{-2/29}.
\end{align}
In particular, the probability measure $\mu$ concentrates near the origin in the sense that
\begin{align}\label{eq:mixing-centering}
\mu\{|q|\geq r\}
&\leq \frac{C}{\min\{r^2,1\}}\alpha^{-2/29}
\qquad\forall r>0.
\end{align}
Finally, the shifted-number estimate \eqref{eq:shifted-input} and the second estimate in \eqref{eq:polynomial-orbit} give
\begin{align}\label{eq:shifted-condensation}
\alpha^{-2}\ip{w}{Nw}
&\leq
\int\norm{\phi^q-\phi}^2\dd\mu(q)
+C\alpha^{-2/29}
\leq C\alpha^{-2/29}.
\end{align}

The Weyl relations and the Pekar equation yield the identity
\begin{align}\label{eq:weyl-hamiltonian}
W(\alpha\phi)^*H_\alpha W(\alpha\phi)
&=
e^{\rm Pek}
+
A_{\rm el}
+
\alpha^{-2}N
+
\alpha^{-1}\Phi(\phi-v_x).
\end{align}
Indeed, conjugation of the scaled number operator produces the additional terms $\alpha^{-1}\Phi(\phi)+\norm{\phi}^2$, while conjugation of the interaction produces the potential $V_\phi$. Using Lemma~\ref{lem:weighted} with $R_n\equiv1$, the standard creation and annihilation operator bounds, the estimate $\norm{\nabla_xw}\leq C$ established above and \eqref{eq:shifted-condensation}, we obtain
\begin{align}
\left|
\alpha^{-1}
\ip{w}{\Phi(\phi-v_x)w}
\right|
&\leq
C\sqrt{\alpha^{-2}\ip{w}{Nw}+\alpha^{-2}}
\leq C\alpha^{-1/29}.
\end{align}
Since $A_{\rm el}\geq0$ and $N\geq0$, the first estimate in \eqref{eq:centered-input} and \eqref{eq:weyl-hamiltonian} imply $\ip{w}{A_{\rm el}w}\leq C\alpha^{-1/29}$. The spectral gap $A_{\rm el}\geq g_{\rm el}Q$ then gives $\norm{Qw}\leq C\alpha^{-1/58}$.
\end{proof}

\subsection{Fluctuations of bounded density observables}
\label{subsec:fixed-observables}

We conclude this section by using the same probability measure over Pekar translates as in the proof of Lemma~\ref{lem:condensation} to control fluctuations of bounded density observables. These estimates will be applied in Lemma~\ref{lem:response-matrix} to the entries of the center-response matrix $A_{\rho_\alpha}$, which enter the sharp evaluation of the energy cost of the Gaussian lift.

\begin{lemma}\label{lem:observable-variance}
There exists a constant $C>0$ such that, for every $g\in L^\infty(\R^3;\R)$ and every state $\Psi\in\mathcal Q(H_\alpha)$ satisfying the assumptions of Lemma~\ref{lem:condensation}, we have
\begin{align}\label{eq:observable-variance}
\E_\Psi\!\left[\left|
\int g\dd\rho_\alpha-\int g\dd\rho_0\right|^2\right]
&\leq C\norm{g}_\infty^2\alpha^{-2/29}.
\end{align}
\end{lemma}
\begin{proof}
Let $\mu$ be the probability measure obtained in the proof of Lemma~\ref{lem:condensation}. Expanding the square and applying Proposition~\ref{prop:Brooks-Seiringer} with the same $\mu$ to the kernels $g$ and $g\otimes g$, we obtain
\begin{align}
\E_\Psi\!\left[
\left|\int g\dd\rho_\alpha-\int g\dd\rho_0\right|^2\right]
&=\int\left|\int g\dd\rho_0^q-\int g\dd\rho_0\right|^2\dd\mu(q)
+O(\norm{g}_\infty^2\alpha^{-2/29}).
\end{align}
By the Cauchy--Schwarz inequality and translation invariance of the $L^2$-norm, we have
\begin{align}
\left|\int g\dd\rho_0^q-\int g\dd\rho_0\right|
&\leq \norm{g}_\infty\int\left|(\phi^q)^2-\phi^2\right|\dd y \leq 2\norm{g}_\infty\norm{\phi}\norm{\phi^q-\phi}.
\end{align}
Combining this estimate with \eqref{eq:orbit-centering-small} and the second estimate in \eqref{eq:polynomial-orbit}, we obtain
\begin{align}
\int\left|\int g\dd\rho_0^q-\int g\dd\rho_0\right|^2\dd\mu(q)
&\leq C\norm{g}_\infty^2\int\norm{\phi^q-\phi}^2\dd\mu(q)\le C\norm{g}_\infty^2\alpha^{-2/29},
\end{align}
which proves \eqref{eq:observable-variance}.
\end{proof}

\section{Quadratic lower bound and the Bogoliubov operator}
\label{sec:quadratic}

In this section, we establish a quadratic lower bound for the electron-field Hamiltonian in terms of the coercive Bogoliubov operator $\mathbb B_0$. The main difficulty is the presence of the three translational zero modes in the quadratic approximation of $H_\alpha$. We first introduce a cutoff in the number of phonon fluctuations around the centered Pekar field. We then use the empirical-density observables $\alpha^{-2}\mathrm d\Gamma(f_j)$, $j=1,2,3$, with $f_j$ defined in \eqref{eq:scores}, to control the field operators associated with the translational zero modes. Combined with a completion of the square in the electron variable, this yields a lower bound in terms of $\mathbb B_0$, at the expense of an explicit energy subtraction of $3/(4\alpha^2)$ and a small error. The required second-moment estimates for the density observables will be established for Gaussian-lifted fiber states in Section~\ref{sec:lift}.

\subsection{Localization in the number of phonon fluctuations}
\label{subsec:shifted-number}

The bounds on the number of phonon fluctuations around the centered
Pekar field from Lemma~\ref{lem:condensation} allow us to impose a smooth
cutoff on the Weyl-shifted phonon number, with only a small loss of norm
and energy. Since the electron operator and the number operator commute
with this cutoff, the IMS error arises solely from the linear field term.

\begin{lemma}\label{lem:shifted-cutoff}
Let $\Psi$ satisfy the assumptions of Lemma~\ref{lem:condensation}, set
$w=W(\alpha\phi)^*\Psi$, and define
\begin{align}
w_{\rm in}
&=
\chi(\alpha^{-2}N/\theta)w,
&
\alpha^{-2}
&\leq
\theta
\leq
1,
\end{align}
where $\chi$ is the cutoff function from Section~\ref{subsec:ims}.
If $\alpha^{-2/29}/\theta$ is sufficiently small, then
\begin{align}\label{eq:shifted-mass}
1-\norm{w_{\rm in}}^2
&\leq
C\alpha^{-2/29}/\theta
<
\frac12.
\end{align}
Moreover, $w_{\rm in}$ is supported in the spectral subspace
$N\leq\theta\alpha^2$ and satisfies
\begin{align}\label{eq:shifted-energy}
\frac{
\ip{w_{\rm in}}{W(\alpha\phi)^*H_\alpha W(\alpha\phi) w_{\rm in}}
}{
\norm{w_{\rm in}}^2
}
&\leq
\ip{\Psi}{H_\alpha\Psi}
+
C\left(
\frac{\alpha^{-(2+2/29)}}{\theta}
+
\frac{\alpha^{-4}}{\theta^2}
\right)
\end{align}
and, for the electron projection $Q$ introduced in
\eqref{eq:electron},
\begin{align}\label{eq:localized-electron}
\norm{Qw_{\rm in}}^2
&\leq
C\alpha^{-1/29}\norm{w_{\rm in}}^2.
\end{align}
\end{lemma}
\begin{proof}
Set
$w_{\rm out}=\chi^\perp(\alpha^{-2}N/\theta)w$ and
$\beta=\norm{w_{\rm out}}^2=1-\norm{w_{\rm in}}^2$. Since the
complementary cutoff is supported in
$N\geq\theta\alpha^2/2$, we have
\begin{align}
\beta
&\leq
\frac{2}{\theta\alpha^2}\ip{w}{Nw}
\leq
C\frac{\alpha^{-2/29}}{\theta},
\end{align}
where the last inequality follows from \eqref{eq:condensation}. This proves
\eqref{eq:shifted-mass}.

We next estimate the energy cost of the localization. In the Weyl-shifted
Hamiltonian \eqref{eq:weyl-hamiltonian}, the terms $A_{\rm el}$ and
$\alpha^{-2}N$ commute with the cutoff and therefore split exactly. For the
field term, the squared increments of the cutoff between neighboring
phonon sectors are bounded by $C\alpha^{-4}/\theta^2$. Together with
Lemma~\ref{lem:weighted} and the kinetic- and number-energy estimates, this
bounds the corresponding IMS error by
$C\alpha^{-4}/\theta^2$. 

Hence
\begin{align}
&\ip{w_{\rm in}}{W(\alpha\phi)^* H_\alpha W(\alpha\phi) w_{\rm in}}
+
\ip{w_{\rm out}}{W(\alpha\phi)^*H_\alpha W(\alpha\phi) w_{\rm out}}
\notag \le 
\ip{\Psi}{H_\alpha\Psi}
+
C\frac{\alpha^{-4}}{\theta^2}.
\end{align}

The lower bound $H_\alpha\geq e^{\rm Pek}-C\alpha^{-2}$ gives
\begin{align}
\ip{w_{\rm out}}{W(\alpha\phi)^*H_\alpha W(\alpha\phi) w_{\rm out}}
&\geq
\left(e^{\rm Pek}-C\alpha^{-2}\right)\beta.
\end{align}
Subtracting this estimate from the preceding IMS bound and using
$\norm{w_{\rm in}}^2=1-\beta$, we obtain
\begin{align}
\frac{
\ip{w_{\rm in}}{W(\alpha\phi)^*H_\alpha W(\alpha\phi) w_{\rm in}}
}{
\norm{w_{\rm in}}^2
}
-
\ip{\Psi}{H_\alpha\Psi}
&\leq
\frac{
\left(
\ip{\Psi}{H_\alpha\Psi}
-e^{\rm Pek}
+C\alpha^{-2}
\right)\beta
+
C\alpha^{-4}/\theta^2
}{
1-\beta
}.
\end{align}
By \eqref{eq:centered-input}, the coefficient of $\beta$ is
$O(\alpha^{-2})$. Together with \eqref{eq:shifted-mass} and
$1-\beta\geq1/2$, this yields
\begin{align}
\frac{
\ip{w_{\rm in}}{W(\alpha\phi)^*H_\alpha W(\alpha\phi) w_{\rm in}}
}{
\norm{w_{\rm in}}^2
}
&\leq
\ip{\Psi}{H_\alpha\Psi}
+
C\left(
\frac{\alpha^{-(2+2/29)}}{\theta}
+
\frac{\alpha^{-4}}{\theta^2}
\right),
\end{align}
which proves \eqref{eq:shifted-energy}.

Finally, since $Q$ acts only on the electron variable, it commutes with
$\chi(\alpha^{-2}N/\theta)$. Hence, by Lemma~\ref{lem:condensation},
\begin{align}
\norm{Qw_{\rm in}}^2
&=
\norm{\chi(\alpha^{-2}N/\theta)Qw}^2
\leq
\norm{Qw}^2
\leq
C\alpha^{-1/29}.
\end{align}
Since \eqref{eq:shifted-mass} implies
$\norm{w_{\rm in}}^2\geq1/2$, we conclude \eqref{eq:localized-electron}.
\end{proof}

\subsection{Control of the translational zero modes}
\label{subsec:translation-quadratures}

Recall that the kernel of the Pekar Hessian is spanned by the
normalized translational modes
\begin{equation}\label{eq:translation-quadratures}\zeta_j=\frac{\partial_j\phi}{\sqrt G},
\qquad 1\leq j\leq3.
\end{equation}
Thus $\Pi=\sum_{j=1}^3|\zeta_j\rangle\langle \zeta_j|$, and we write
\begin{equation}\label{eq:Phi-Pi-definition}
\langle z,\Phi\Pi\Phi z\rangle
:=
\sum_{j=1}^3\|\Phi(\zeta_j)z\|^2.
\end{equation}
The test functions $f_j$ defined in \eqref{eq:scores} are related to these modes by
$f_j\phi=-\zeta_j/(2\sqrt G)$. Weyl conjugation therefore gives
the exact identity
\begin{equation}\label{eq:weyl-density}
F_{j,\alpha}
:=
W(\alpha\phi)^*\bigl(\alpha^{-2}\mathrm d\Gamma(f_j)\bigr)W(\alpha\phi)
=
-\frac{1}{2\alpha\sqrt G}\Phi(\zeta_j)
+\alpha^{-2}\mathrm d\Gamma(f_j),
\end{equation}
where the constant term vanishes by \eqref{eq:calibration}.
This identity allows us to control the field operators associated
with the translational zero modes through the corresponding
empirical-density observables. The following lemma makes this
precise after localizing the number of phonon fluctuations.

\begin{lemma}\label{lem:translation-constraint}
Fix $D_1>0$. Let $\Psi$ satisfy the assumptions of Lemma~\ref{lem:condensation} and suppose that
\begin{align}\label{eq:density-moment-hypothesis}
\mathbb E_\Psi\left[
\left|\int f\,\dd\rho_\alpha\right|^2\right]
&\leq \frac{3}{4G\alpha^2}+D_1\alpha^{-2-1/29}.
\end{align}
Let $\chi$ be the cutoff profile introduced in Section~\ref{subsec:ims}. We set $\theta=\alpha^{-1/29}$ and
\begin{align}\label{eq:theta-choice}
z&=
\frac{\chi(N/(\theta\alpha^2))W(\alpha\phi)^*\Psi}
{\|\chi(N/(\theta\alpha^2))W(\alpha\phi)^*\Psi\|}.
\end{align}
Then there exists a constant $C>0$, depending only on $C_0,D_0$ and $D_1$, such that, for all sufficiently large $\alpha$, the denominator is nonzero and
\begin{align}\label{eq:translation-constraint}
\frac14\langle z,\Phi\Pi\Phi z\rangle
&\leq
\frac34+C\alpha^{-1/58}\langle z,(N+1)z\rangle.
\end{align}
\end{lemma}
\begin{proof}
Let us write $w=W(\alpha\phi)^*\Psi$ and $X=\chi(N/(\theta\alpha^2))$. By Lemma~\ref{lem:shifted-cutoff}, we have
\begin{align}\label{eq:quadrature-norm-loss}
1-\|Xw\|^2
&\leq C\alpha^{-2/29}/\theta
=C\alpha^{-1/29}.
\end{align}
In particular, $z$ is well defined for sufficiently large $\alpha$.

To estimate the commutator of $\Phi(\zeta_j)$ with $X$, we note that
\begin{align}
\bigl([a(\zeta_j),X]w\bigr)_n
&=
\left(
\chi\!\left(\frac{n+1}{\theta\alpha^2}\right)
-\chi\!\left(\frac{n}{\theta\alpha^2}\right)
\right)
\bigl(a(\zeta_j)w\bigr)_n.
\end{align}
An analogous identity holds for the creation operator, with $n+1$ replaced by $n-1$ for $n\geq1$. By the Lipschitz continuity of $\chi$, the differences of the cutoff functions are bounded by $C/(\theta\alpha^2)$. The standard creation and annihilation operator estimates therefore yield
\begin{align}\label{eq:one-step-commutator}
\|[\Phi(\zeta_j),X]w\|
&\leq
\frac{C}{\theta\alpha^2}
\|(N+1)^{1/2}w\|.
\end{align}

Since $\mathrm d\Gamma(f_j)$ commutes with $X$, the identity \eqref{eq:weyl-density} and the bound $\|(N+1)^{1/2}w\|\leq C\alpha$ from Lemma~\ref{lem:condensation} imply
\begin{align}\label{eq:density-cutoff-commutator}
\|[F_{j,\alpha},X]w\|
&\leq
\frac{C}{\theta\alpha^3}
\|(N+1)^{1/2}w\|
\leq
\frac{C}{\theta\alpha^2}.
\end{align}
By the definition of $F_{j,\alpha}$ and unitarity of $W(\alpha\phi)$, we have
\begin{align}
\sum_{j=1}^3\|F_{j,\alpha}w\|^2
&=
\sum_{j=1}^3
\|\alpha^{-2}\mathrm d\Gamma(f_j)\Psi\|^2
=
\mathbb E_\Psi\left[
\left|\int f\,\dd\rho_\alpha\right|^2
\right],
\end{align}
where the second equality follows from the definition of the empirical phonon measure. Hence, \eqref{eq:density-moment-hypothesis} gives the bound
\begin{align}
G\alpha^2\sum_{j=1}^3\|F_{j,\alpha}w\|^2
&\leq \frac34+C\alpha^{-1/29}.
\end{align}
Using $F_{j,\alpha}Xw=XF_{j,\alpha}w+[F_{j,\alpha},X]w$, the bound $\|X\|\leq1$ and \eqref{eq:density-cutoff-commutator}, we obtain
\begin{align}\label{eq:localized-density-moment}
G\alpha^2\sum_{j=1}^3\|F_{j,\alpha}z\|^2
&\leq
\frac{1}{\|Xw\|^2}
\left(
\sqrt{\frac34+C\alpha^{-1/29}}
+\frac{C}{\theta\alpha}
\right)^2
\leq
\frac34+C\alpha^{-1/29}.
\end{align}
Here the last inequality follows from \eqref{eq:quadrature-norm-loss} and $\theta=\alpha^{-1/29}$.

Rearranging \eqref{eq:weyl-density} gives
\begin{align}
\frac12\Phi(\zeta_j)z
&=
-\alpha\sqrt G\,F_{j,\alpha}z
+\frac{\sqrt G}{\alpha}\mathrm d\Gamma(f_j)z.
\end{align}
Applying $\|a+b\|^2\leq(1+s)\|a\|^2+(1+s^{-1})\|b\|^2$ for $s>0$, using $\|\mathrm d\Gamma(f_j)z\|\leq\|f_j\|_\infty\|Nz\|$ and summing over $j$, we obtain
\begin{align}
\frac14\langle z,\Phi\Pi\Phi z\rangle
&\leq
(1+s)G\alpha^2\sum_{j=1}^3\|F_{j,\alpha}z\|^2
+
C(1+s^{-1})\alpha^{-2}\|Nz\|^2.
\end{align}
Since $z$ satisfies the spectral phonon-number bound $N\leq\theta\alpha^2$, we have
\begin{align}
\alpha^{-2}\|Nz\|^2
&\leq
\theta\langle z,Nz\rangle.
\end{align}
Choosing $s=\sqrt\theta=\alpha^{-1/58}$ and using \eqref{eq:localized-density-moment} proves \eqref{eq:translation-constraint}.
\end{proof}

\subsection{Completion of the square and quadratic lower bound}
\label{subsec:electron-comparison}

For a nonnegative trace-class operator $T=\sum_j t_j|e_j\rangle\langle e_j|$ on $L^2(\R^3)$, with a real-valued orthonormal eigenbasis $(e_j)$, we define, analogously to \eqref{eq:Phi-Pi-definition}, the quadratic form
\begin{align}\label{eq:quadratic-field}
\ip{w}{\Phi T\Phi\,w}
&:=
\sum_j t_j\norm{\Phi(e_j)w}^2.
\end{align}
For a real unit vector $u\in L^2(\R^3)$, note that
\begin{align}
\Phi(u)^2
&\leq
\Phi(u)^2+\bigl(i(a^*(u)-a(u))\bigr)^2
=
4a^*(u)a(u)+2.
\end{align}
Taking $u=e_j$, multiplying by $t_j$ and summing over $j$, we obtain
\begin{align}\label{eq:trace-field-bound}
0
\leq
\ip{w}{\Phi T\Phi\,w}
&\leq
4\norm{T}\ip{w}{Nw}
+
2\Tr(T)\norm{w}^2.
\end{align}
We use the same notation for the corresponding quadratic form on the electron-field space $\mathcal H$.

We now derive a lower bound for the Hamiltonian $H_\alpha$ by completing the square in the electron variable. The resulting quadratic Bogoliubov operator is
\begin{align}\label{eq:free-quadratic}
\mathbb B
&:=N-\frac14\Phi K\Phi.
\end{align}
The argument relies on the identity
\begin{align}\label{eq:off-diagonal}
\norm{A_Q^{-1/2}Q\Phi(v_x)Pw}^2
&=
\frac14\ip{Pw}{\Phi K\Phi\,Pw}
\end{align}
with $P,Q$ and $A_Q$ defined in \eqref{eq:electron} and $K$ in \eqref{eq:hessian}. To see this, let $(e_j)$ be a real-valued orthonormal eigenbasis of $K$ with corresponding eigenvalues $k_j$. By \eqref{eq:hessian}, the vectors $A_Q^{-1/2}Q(V_{e_j}\psi)$ are mutually orthogonal and have squared norms $k_j$. Writing $Pw=\psi\otimes u_w$ and using \eqref{eq:pekar-energy}, we obtain the expansion
\begin{align}
A_Q^{-1/2}Q\Phi(v_x)Pw
&=-\frac12\sum_j A_Q^{-1/2}Q(V_{e_j}\psi)\otimes\Phi(e_j)u_w,
\end{align}
where the series converges in $\mathcal H$ by \eqref{eq:trace-field-bound} and the trace-class property of $K$, provided that $w\in\mathcal Q(N)$. Taking the squared norm gives \eqref{eq:off-diagonal}.

The following proposition provides a quadratic lower bound while preserving the positive contribution of the number operator in the electron-orthogonal component, which will be needed below.

\begin{proposition}\label{prop:electron-comparison}
There exist $C>0$ and $\theta_0>0$ such that, for $\alpha^{-2}\leq\theta\leq\theta_0$ and $z\in\mathcal Q(H_\alpha)$ with $\one_{\{N\leq\theta\alpha^2\}}z=z$, the vector $u_z\in\mathcal F$ defined by $
Pz =\psi\otimes u_z$
satisfies
\begin{align}\label{eq:electron-square-comparison}
\alpha^2\langle z,(W(\alpha\phi)^*H_\alpha W(\alpha\phi)-e^{\rm Pek})z\rangle
&\geq\langle u_z,\mathbb B u_z\rangle
+\langle Qz,NQz\rangle
-C\sqrt\theta\langle u_z,(N+1)u_z\rangle.
\end{align}
\end{proposition}
\begin{proof}
By \eqref{eq:weyl-hamiltonian}, we have
\begin{align}
W(\alpha\phi)^*H_\alpha W(\alpha\phi)-e^{\rm Pek}
&=A_{\rm el}+\alpha^{-2}N+\alpha^{-1}\Phi(\phi-v_x).
\end{align}
Write $z_\parallel=Pz=\psi\otimes u_z$ and $z_\perp=Qz$. Since $V_\phi$ is bounded and $A_Q\geq g_{\rm el}Q$,
\begin{align}
\|\nabla_xz_\perp\|^2+\|z_\perp\|^2
&\leq C\langle z_\perp,A_Qz_\perp\rangle.
\end{align}
The number cutoff, $\theta\geq\alpha^{-2}$, and Lemma~\ref{lem:weighted} give
\begin{align}\label{eq:Q-diagonal}
\left|\alpha^{-1}\langle z_\perp,\Phi(\phi-v_x)z_\perp\rangle\right|
&\leq C_1\sqrt\theta\langle z_\perp,A_Qz_\perp\rangle.
\end{align}
The $P$-diagonal field term vanishes by \eqref{eq:pekar}, and $\Phi(\phi)$ has no electron off-diagonal part. We choose $\theta_0$ sufficiently small so that $d_\theta:=1-C_1\sqrt\theta\geq1/2$. By completing the square and using \eqref{eq:off-diagonal}, we obtain
\begin{align}
&d_\theta\|A_Q^{1/2}z_\perp\|^2
-2\alpha^{-1}\Rea\langle A_Q^{1/2}z_\perp,
A_Q^{-1/2}Q\Phi(v_x)z_\parallel\rangle
\nonumber\\
&\quad=d_\theta\left\|A_Q^{1/2}z_\perp
-\frac{\alpha^{-1}}{d_\theta}
A_Q^{-1/2}Q\Phi(v_x)z_\parallel\right\|^2
-\frac{\alpha^{-2}}{4d_\theta}
\langle u_z,\Phi K\Phi u_z\rangle.
\end{align}
Dropping the nonnegative square and keeping the contributions from the number operator for both electron components, we obtain
\begin{align}
\alpha^2\langle z,(W(\alpha\phi)^*H_\alpha W(\alpha\phi)-e^{\rm Pek})z\rangle
&\geq
\langle u_z,Nu_z\rangle
+\langle Qz,NQz\rangle
-\frac{1}{4d_\theta}\langle u_z,\Phi K\Phi u_z\rangle.
\end{align}
Since $d_\theta^{-1}-1=O(\sqrt\theta)$, the bound \eqref{eq:trace-field-bound} gives
\begin{align}
\frac{1}{4d_\theta}\langle u_z,\Phi K\Phi u_z\rangle
&\leq
\frac14\langle u_z,\Phi K\Phi u_z\rangle
+C\sqrt\theta\langle u_z,(N+1)u_z\rangle.
\end{align}
Together with \eqref{eq:free-quadratic}, this proves \eqref{eq:electron-square-comparison}.
\end{proof}

The preceding lower bound applies to any state satisfying the assumed cutoff on the number of phonon fluctuations around the centered Pekar field. As we show below, the difficulty with this bound is that the translational zero modes of the Pekar Hessian give rise to free kinetic operators in $\mathbb B$. As a consequence, all min-max values of $\mathbb B$ coincide with the bottom of its spectrum. Thus, a direct application of the min-max principle does not resolve the internal excitation energies. For a suitable class of low-energy states, however, the additional estimate \eqref{eq:density-moment-hypothesis} allows us to control the quadratic field contribution associated with these modes. At the cost of an explicit energy shift, we thereby obtain a coercive quadratic lower bound.

To this end, we introduce the modified quadratic Bogoliubov operator
\begin{align}\label{eq:bogoliubov}
\mathbb B_0
&:=
\mathbb B+\frac14\Phi\Pi\Phi
=
N-\frac14\Phi(K-\Pi)\Phi.
\end{align}
By Lemma~\ref{lem:pekar-hessian}, we have $0\leq K-\Pi\leq(1-\omega^2)I$ and $K-\Pi\in\mathfrak S_1$. Hence \eqref{eq:trace-field-bound} gives
\begin{align}\label{eq:B-domain}
\omega^2\ip{u}{Nu}
-\frac12\Tr(K-\Pi)\norm{u}^2
&\leq
\ip{u}{\mathbb B_0u}
\leq
\ip{u}{Nu}.
\end{align}
In particular, $\mathbb B_0$ is coercive in the sense that, for sufficiently large $L>0$, there exists a constant $C\geq1$ such that
\begin{align}\label{eq:number-by-B0}
C^{-1}(N+1)
&\leq
\mathbb B_0+L
\leq
C(N+1)
\end{align}
as quadratic forms on $\mathcal Q(N)$.

\begin{corollary}\label{cor:coercive-comparison}
Let $\Psi$ satisfy the assumptions of Lemma~\ref{lem:condensation} and in addition the bound \eqref{eq:density-moment-hypothesis}. Let further $z$ be defined by \eqref{eq:theta-choice} and consider its electron-ground-state component $u_z \in \mathcal F$ defined by $Pz =\psi\otimes u_z$. Then there exists a constant $C>0$ such that, for all sufficiently large $\alpha$,
\begin{align}\label{eq:coercive-comparison}
\alpha^2\langle z,
(W(\alpha\phi)^*H_\alpha W(\alpha\phi)-e^{\rm Pek})z\rangle
&\geq
(1-C\alpha^{-1/58})
\langle u_z,\mathbb B_0u_z\rangle
-\frac34-C\alpha^{-1/58}.
\end{align}
\end{corollary}

\begin{proof}
By Proposition~\ref{prop:electron-comparison} and the definition of $\mathbb B_0$, one finds
\begin{align}
\alpha^2\langle z,
(W(\alpha\phi)^*H_\alpha W(\alpha\phi)-e^{\rm Pek})z\rangle
&\geq
\langle u_z,\mathbb B_0u_z\rangle
-\frac14\langle u_z,\Phi\Pi\Phi u_z\rangle
\nonumber\\
&\quad+
\langle Qz,NQz\rangle
-C\alpha^{-1/58}
\langle u_z,(N+1)u_z\rangle.
\end{align}
Since $\Phi\Pi\Phi$ is nonnegative and acts only on the phonons, its expectation on the electron-ground-state component is bounded above by its expectation on $z$. Thus, Lemma~\ref{lem:translation-constraint} gives
\begin{align}
\frac14\langle u_z,\Phi\Pi\Phi u_z\rangle
\leq \frac14\langle z,\Phi\Pi\Phi z\rangle
&\leq
\frac34+
C\alpha^{-1/58}\langle z,(N+1)z\rangle.
\end{align}
Using the orthogonal decomposition $z=Pz+Qz$ and $\norm{z}=1$, we therefore obtain
\begin{align}
\alpha^2\langle z,
(W(\alpha\phi)^*H_\alpha W(\alpha\phi)-e^{\rm Pek})z\rangle
&\geq
\langle u_z,\mathbb B_0u_z\rangle
-\frac34
-C\alpha^{-1/58}\langle u_z,(N+1)u_z\rangle
\nonumber\\
&\quad+
(1-C\alpha^{-1/58})\langle Qz,NQz\rangle
-C\alpha^{-1/58}.
\end{align}
For sufficiently large $\alpha$, the number operator contribution from the electron-orthogonal component is nonnegative and can be dropped. Finally, \eqref{eq:number-by-B0} allows us to absorb the remaining number-dependent error into $\mathbb B_0$, proving \eqref{eq:coercive-comparison}.
\end{proof}

\subsection{Spectrum of the Bogoliubov operator}
\label{subsec:bogoliubov-spectrum}

We now determine the low-lying spectrum of the quadratic Bogoliubov operator $\mathbb B_0$. Recall that $\mathbb B_0$ and the operator $\mathbb B$ from \eqref{eq:free-quadratic} differ by the quadratic term $\frac14\Phi\Pi\Phi$ associated with the three zero modes of the Pekar Hessian.

To understand the difference between the two operators, we decompose the phonon number operator as $N=N_\perp+\sum_{j=1}^3a^*(\zeta_j)a(\zeta_j)$, where $N_\perp=\mathrm d\Gamma(I-\Pi)$ and $\zeta_j$ are the normalized translational zero modes from \eqref{eq:translation-quadratures}. Since $\Pi$ is the orthogonal projection onto $\ker(I-K)$, we have $K\Pi=\Pi K=\Pi$ and hence
\begin{align}\label{eq:B:explicit:form}
\mathbb B
&=
N_\perp-\frac14\Phi(K-\Pi)\Phi
+\sum_{j=1}^3
\left(
a^*(\zeta_j)a(\zeta_j)
-\frac14\Phi(\zeta_j)^2
\right),\\
\mathbb B_0
&=
N_\perp-\frac14\Phi(K-\Pi)\Phi
+\sum_{j=1}^3a^*(\zeta_j)a(\zeta_j).
\end{align}
The internal part is therefore identical in both operators. In the first line, we compute
\begin{align}
a^*(\zeta_j)a(\zeta_j)-\frac14\Phi(\zeta_j)^2
&=
\frac14\bigl(i(a^*(\zeta_j)-a(\zeta_j))\bigr)^2
-\frac12.
\end{align}
Thus, up to a constant energy shift, the translational modes contribute three free kinetic operators to $\mathbb B$, whereas their contribution to $\mathbb B_0$ consists of three number operators with excitation gap one. In this sense, replacing $\mathbb B$ by $\mathbb B_0$ effectively turns the three free translational degrees of freedom into harmonic oscillators. The free kinetic operators have purely continuous spectrum, which implies that the spectrum of $\mathbb B$ is entirely continuous and all its min-max values coincide with the bottom of its spectrum. In contrast, the excitation energies of $\mathbb B_0$ below one coincide precisely with the internal excitation energies $\Lambda_n$ introduced in \eqref{eq:excitation-levels}.

In the next statement, we compute the min-max values of $\mathbb B_0$. For that, we recall the constant $c_{\rm Bog}$ from \eqref{eq:constants} and the excitation levels $\Lambda_n\in[0,1)$ from \eqref{eq:excitation-levels}.

\begin{proposition}\label{prop:quadratic-levels}
Consider $\mathbb B_0$ as in \eqref{eq:bogoliubov}, and let $\mathsf S_0=\sqrt{I-K+\Pi}$ act on $L^2(\R^3)$. There exists a unitary Bogoliubov transformation $\mathbb U$ on $\mathcal F$ such that
\begin{align}\label{eq:diagonalization}
\mathbb U\mathbb B_0\mathbb U^*
&=
\mathrm d\Gamma(\mathsf S_0)+c_{\rm Bog}+\frac32.
\end{align}
Moreover, for every $n\geq1$,
\begin{align}\label{eq:quadratic-levels}
\mu_n(\mathbb B_0)
&=
c_{\rm Bog}+\frac32+\Lambda_n.
\end{align}
\end{proposition}

\begin{proof}
Set $\Theta=(I-K+\Pi)^{1/4}$ and
\begin{align}
\mathsf A
&=
\frac{\Theta^{-1}+\Theta}{2},
&
\mathsf C
&=
\frac{\Theta^{-1}-\Theta}{2}.
\end{align}
Since $K-\Pi$ is trace class and $I-K+\Pi$ is strictly positive, the operator $\mathsf C$ is Hilbert--Schmidt. The corresponding Bogoliubov transformation is therefore unitarily implementable. Thus, there exists a unitary $\mathbb U$ on $\mathcal F$ such that
\begin{align}
\mathbb U a(f)\mathbb U^*
&=
a(\mathsf A f)+a^*(\mathsf C\overline{f}).
\end{align}
The diagonalization is then obtained by the same explicit computation as in \cite[Lemma~2.3]{MMS} and \cite[Lemma~2.4]{MS}, which gives
\begin{align}
\mathbb U\mathbb B_0\mathbb U^*
&=
\mathrm d\Gamma(\mathsf S_0)
+\frac12\Tr(\mathsf S_0-I).
\end{align}
Since $\Pi$ is the orthogonal projection onto $\ker(I-K)$, we have $\mathsf S_0=\sqrt{I-K}+\Pi$ and hence
\begin{align}
\frac12\Tr(\mathsf S_0-I)
&=
\frac12\Tr\bigl(\sqrt{I-K}-I\bigr)
+\frac12\Tr\Pi
=
c_{\rm Bog}+\frac32.
\end{align}
This proves \eqref{eq:diagonalization}.

Moreover, $\mathsf S_0$ acts as the identity on $\Ran\Pi$ and agrees with $\sqrt{I-K}$ on $\Ran(I-\Pi)$. Thus, the translational modes have excitation energy one, while the internal modes remain unchanged. Consequently, the eigenvalues of $\mathrm d\Gamma(\mathsf S_0)$ below one coincide, including multiplicities, with the internal excitation energies $\Lambda_n$ defined in \eqref{eq:excitation-levels}. Since $0\le \Lambda_n<1$ for every $n\geq1$, we obtain
\begin{align}
\mu_n(\mathbb B_0)
&=
c_{\rm Bog}+\frac32+\Lambda_n,
\end{align}
which completes the proof of \eqref{eq:quadratic-levels}.
\end{proof}

\section{The Gaussian lift and its interaction cost}
\label{sec:lift}

In this section, we construct a Gaussian lift from low-energy fiber states to electron-field states and verify the hypotheses of Corollary~\ref{cor:coercive-comparison} for the lifted states. The construction uses the collective center $B(\rho)$ from Section~\ref{subsec:center}.

We first establish the exact norm, kinetic-energy and phonon-number identities for the lift, together with a preliminary $O(\alpha^{-2})$ bound on its interaction cost. We then evaluate the fourth-degree centering observable on the lifted states and establish centered condensation through Lemma~\ref{lem:condensation}. This allows us to determine the leading constant in the second moment of the empirical-density observable $\int f\,\dd\rho_\alpha$, thereby verifying the additional assumption of Lemma~\ref{lem:translation-constraint}. Finally, we determine the leading interaction cost of the lift.

We choose the Gaussian width $\ell^2=(2G\alpha^2)^{-1}$. For this choice, the interaction cost will be $3/(4\alpha^2)$ to leading order, while the density observable estimate gives the constant $3/4$ in the rescaled bound on the translational zero modes. Together, these contributions add up to an energy subtraction of $3/(2\alpha^2)$ in the final estimate, which cancels precisely the additional constant $3/2$ in the spectrum of $\mathbb B_0$.

\subsection{Definition and basic properties of the lift}
\label{subsec:lift-definition}
Throughout this section, we fix a sufficiently small $\delta>0$, independent of $\alpha$, such that
\begin{align}
0<\delta<\min\{\delta_0/4,\norm{\phi}^2/2\},
\end{align}
where $\delta_0$ is the radius from Lemma~\ref{lem:center}. We impose one further smallness condition on $\delta$ in Section~\ref{subsec:lift-density}.

We introduce the closed subspace
\begin{align}\label{eq:tube-space}
\mathcal G_{\delta,\alpha}
&=
\left\{
u\in\F:
u_n(Y)=0
\text{ for a.e.\ }Y
\text{ with }d(\rho_\alpha(Y))\geq\delta
\right\}.
\end{align}
Thus, $\mathcal G_{\delta,\alpha}$ consists of fiber states supported on configurations whose empirical measures lie in the $\delta$-neighborhood of the Pekar manifold. By Lemma~\ref{lem:fixed-tube-cutoff}, it contains the localized low-energy fiber states used below.

Since the constant function $1$ is an admissible bounded--Lipschitz test function, the condition $d(\rho_\alpha(Y))<\delta$ implies
\begin{align}
\left|\alpha^{-2}n-\norm{\phi}^2\right|
&\leq\delta.
\end{align}
Hence every vector in $\mathcal G_{\delta,\alpha}$ satisfies the spectral phonon-number bounds
\begin{align}\label{eq:tube-number-support}
(\norm{\phi}^2-\delta)\alpha^2
&\leq N\leq
(\norm{\phi}^2+\delta)\alpha^2.
\end{align}
In particular, these vectors have no vacuum component.

We use the notation $Y-x$ introduced in \eqref{eq:Y-x:notation} and set
\begin{align}\label{eq:gaussian}
\ell^2
&=\frac{1}{2G\alpha^2},
&
\gamma_\ell(q)
&=(\pi\ell^2)^{-3/4}
\exp\!\left(-\frac{|q|^2}{2\ell^2}\right).
\end{align}
We define the Gaussian lift $J_\alpha:\mathcal G_{\delta,\alpha}\to\mathcal H$ by
\begin{align}\label{eq:lift}
(J_\alpha u)_n(x,Y)
&=
\gamma_\ell(B(\rho_\alpha(Y)))u_n(Y-x).
\end{align}
The collective center appearing in \eqref{eq:lift} is well-defined on the support of $u_n(Y-x)$. Indeed, after setting $Z=Y-x$ and using $\rho_\alpha(Y)=\tau_x\rho_\alpha(Z)$ and the translation invariance of $d$, one finds
\begin{align}
d(\rho_\alpha(Y))
&=d(\rho_\alpha(Z))<\delta
\end{align}
whenever $u_n(Z)\neq0$. Moreover, the translation covariance of the collective center from Lemma~\ref{lem:center} gives
\begin{align}\label{eq:lift-center-covariance}
B(\rho_\alpha(Y))
&=B(\rho_\alpha(Z))+x.
\end{align}

The following lemma shows that, under the lifted state, the collective center is Gaussian distributed and independent of the recentered empirical phonon measure. For that, recall that $\tau_a$ denotes translation of a measure by $a\in\R^3$. We will use this lemma repeatedly in the remainder of this section.

\begin{lemma}\label{lem:gaussian-averaging}
Let $u\in\mathcal G_{\delta,\alpha}$. For $d(\rho_\alpha(Z))<\delta$, set
\begin{align}\label{eq:recentered-gaussian}
\sigma_Z&=\tau_{-B(\rho_\alpha(Z))}\rho_\alpha(Z).
\end{align}
Then $\sigma_Z\in\mathcal U_{\delta_0}$, $B(\sigma_Z)=0$ and $\norm{\sigma_Z-\rho_0}_{\BL}\leq C\delta$ for some constant $C>0$ independent of $\delta$, $\alpha$ and $Z$. Moreover, for every bounded measurable functional $\mathfrak G$ on $\mathcal U_{\delta_0}$, we have
\begin{align}\label{eq:gaussian-averaging}
\sum_{n\geq0}\int |(J_\alpha u)_n(x,Y)|^2
\mathfrak G(\rho_\alpha(Y))\dd x\dd Y
&=\sum_{n\geq0}\int |u_n(Z)|^2\dd Z
\int_{\R^3}|\gamma_\ell(q)|^2
\mathfrak G(\tau_q\sigma_Z)\dd q.
\end{align}
The same identity holds for nonnegative measurable functionals if either side is finite.
\end{lemma}

\begin{proof}
The properties of $\sigma_Z$ follow immediately from Lemma~\ref{lem:center}. On the support of $u$, we set $Z=Y-x$ and $q=B(\rho_\alpha(Z))+x$. By translation covariance, $\rho_\alpha(Y)=\tau_q\sigma_Z$ and $B(\rho_\alpha(Y))=q$. The identity for nonnegative functionals now follows from \eqref{eq:lift} and Tonelli's theorem.
\end{proof}

We next establish the basic properties of the Gaussian lift. In particular, we show that it preserves the norm as well as the kinetic-energy and phonon-number expectations. Hence, the energy cost of the lift arises entirely from the interaction term. We also compute the second moment of the collective center coordinate, which will be used in Section~\ref{subsec:response-matrix}.

\begin{lemma}\label{lem:isometry}
For $u\in\mathcal G_{\delta,\alpha}$, we have
\begin{align}\label{eq:isometry}
\norm{J_\alpha u}^2
&=\norm{u}^2 \qquad \text{and} \qquad
\norm{N^{1/2}J_\alpha u}^2
=\norm{N^{1/2}u}^2.
\end{align}
If also $u\in D(P_f)$, then
\begin{align}\label{eq:lift-kinetic}
\norm{\nabla_xJ_\alpha u}^2
&=\norm{P_fu}^2.
\end{align}
Moreover, $J_\alpha$ maps $\mathcal G_{\delta,\alpha}\cap\mathcal Q(H_\alpha(0))$ into $\mathcal Q(H_\alpha)$ and satisfies
\begin{align}\label{eq:center-moment}
\sum_{n\geq0}\int
|B(\rho_\alpha(Y))|^2
|(J_\alpha u)_n(x,Y)|^2
\dd x\dd Y
&=\frac{3}{4G\alpha^2}\norm{u}^2.
\end{align}
\end{lemma}

\begin{proof}
Applying Lemma~\ref{lem:gaussian-averaging} with $\mathfrak G\equiv1$ and $\mathfrak G(\rho)=\rho(\R^3)$, respectively, and using $\norm{\gamma_\ell}=1$ and the translation invariance of the total mass, we obtain both identities in \eqref{eq:isometry}. 

For $Z=Y-x$, the definition of $\sigma_Z$ in \eqref{eq:recentered-gaussian} and translation covariance give
\begin{align}
B(\tau_q\sigma_Z)
&=B\left(\tau_{q-B(\rho_\alpha(Z))}\rho_\alpha(Z)\right)
=B(\rho_\alpha(Z))+q-B(\rho_\alpha(Z))
=q.
\end{align}
Hence, applying Lemma~\ref{lem:gaussian-averaging} with $\mathfrak G(\rho)=|B(\rho)|^2$, we obtain
\begin{align}
\sum_{n\geq0}\int |B(\rho_\alpha(Y))|^2
|(J_\alpha u)_n(x,Y)|^2\dd x\dd Y
&=\norm{u}^2\int |q|^2|\gamma_\ell(q)|^2\dd q
=\frac{3}{4G\alpha^2}\norm{u}^2.
\end{align}

For the kinetic-energy identity, let $u\in\mathcal G_{\delta,\alpha}\cap D(P_f)$. Since $d(\rho_\alpha(Y+a))=d(\rho_\alpha(Y))$ for every $a\in\R^3$, the closed subspace $\mathcal G_{\delta,\alpha}$ is invariant under joint translations of the phonon coordinates. As $P_f$ generates translations, each component of $P_fu$ also belongs to $\mathcal G_{\delta,\alpha}$. Moreover, since the Gaussian factor in \eqref{eq:lift} is independent of $x$, the identity $(P_f-i\nabla_x)u_n(Y-x)=0$ gives
\begin{align}
\nabla_x(J_\alpha u)_n(x,Y)
&=-i\gamma_\ell(B(\rho_\alpha(Y)))(P_fu)_n(Y-x)
=-i(J_\alpha P_fu)_n(x,Y).
\end{align}
Applying the isometry to $P_fu$ therefore yields
\begin{align}
\norm{\nabla_xJ_\alpha u}^2
&=\norm{J_\alpha P_fu}^2
=\norm{P_fu}^2,
\end{align}
which proves the identity in \eqref{eq:lift-kinetic}. The statement concerning the form domains follows from \eqref{eq:isometry} and \eqref{eq:lift-kinetic}.
\end{proof}

For normalized $u\in\mathcal G_{\delta,\alpha}$, applying Lemma~\ref{lem:gaussian-averaging} to any nonnegative translation invariant measurable functional $\mathfrak G$ gives
\begin{align}\label{eq:invariant-expectation}
\E_{J_\alpha u}[\mathfrak G(\rho_\alpha)]
&=\E_u[\mathfrak G(\rho_\alpha)].
\end{align}
The response matrix $A_\rho$ defined in \eqref{eq:center-estimates} is translation invariant. Indeed, by the translation covariance of $B$ from Lemma~\ref{lem:center}, we have
\begin{align}\label{eq:response-invariance}
A_{\tau_a\rho}
&=
\int Df(y-B(\tau_a\rho))\,\dd(\tau_a\rho)(y)
=\int Df(z-B(\rho))\,\dd\rho(z)
=A_\rho.
\end{align}
In particular, applying \eqref{eq:invariant-expectation} to the functional $\rho\mapsto\norm{A_\rho-I_3}^2$, we obtain
\begin{align}\label{eq:response-expectation}
\E_{J_\alpha u}\left(\norm{A_{\rho_\alpha}-I_3}^2\right)
&=\E_u\left(\norm{A_{\rho_\alpha}-I_3}^2\right).
\end{align}

\subsection{Weighted interactions under the lift}
\label{subsec:coarse-interaction}

The interaction couples neighboring phonon-number sectors. Under the Gaussian lift, the localization profiles in two adjacent sectors produce an overlap determined by the change of the collective center when a single phonon is added. 

Following our convention of suppressing the sector index in $Y$, we define, for $n\geq0$, $Y=(y_1,\ldots,y_n)\in(\R^3)^n$ satisfying $\rho_\alpha(Y)\in\mathcal U_{\delta_0/4}$ and $y\in\R^3$,
\begin{align}\label{eq:overlap}
\mathsf d_n(Y,y)
&=B(\rho_\alpha(Y)+\alpha^{-2}\delta_y)-B(\rho_\alpha(Y)),
&
\eta_n(Y,y)
&=1-C_\ell(\mathsf d_n(Y,y)),
\end{align}
where
\begin{align}\label{eq:def:C:ell}
C_\ell(r)
&=
\exp\!\left(-\frac{|r|^2}{4\ell^2}\right),
\qquad r\in\R^3.
\end{align}
For sufficiently large $\alpha$, the increment $\mathsf d_n(Y,y)$ is well-defined by Lemma~\ref{lem:center}. We set $\eta_n(Y,y)=0$ whenever $\rho_\alpha(Y)\notin\mathcal U_{\delta_0/4}$.

The following lemma relates weighted interaction terms in the electron-field space to the corresponding terms in the zero-momentum fiber. We will apply it both here and in Section~\ref{subsec:sharp-interaction}. For the definitions of the weighted annihilation operators $a_R$ and $\mathfrak a_R$, we refer to \eqref{eq:weighted-annihilation} and \eqref{eq:weighted-full-map}, respectively. Here $v_\cdot$ denotes the form factor $x\mapsto v_x$ defined in \eqref{eq:form:factor}.

\begin{lemma}\label{lem:weighted-lift}
Let $R=(R_n)_{n\geq0}$ be a uniformly bounded family of weights satisfying the assumptions of Appendix~\ref{app:weighted-maps}, including the translation covariance \eqref{eq:weighted-covariance-early}. Then, for all $u\in\mathcal G_{\delta,\alpha}\cap\mathcal Q(H_\alpha(0))$, we have
\begin{align}\label{eq:weighted-lift}
\ip{J_\alpha u}{\mathfrak a_R(v_\cdot)J_\alpha u}
&=
\ip{u}{a_{R(1-\eta)}(v)u},
\end{align}
where $R(1-\eta)$ denotes the family of weights $R_n(Y,y)(1-\eta_n(Y,y))$.
\end{lemma}

\begin{proof}
We first replace $v$ by its ultraviolet cutoff $v_{\leq\Lambda}$. By the definition of the weighted annihilation operator and \eqref{eq:lift}, we have
\begin{align}
\ip{J_\alpha u}{\mathfrak a_R(v_{\leq\Lambda,\cdot})J_\alpha u}
&=
\sum_{n\geq0}\sqrt{n+1}
\int \dd x\,\dd Y\,\dd y\,
\gamma_\ell(B(\rho_\alpha(Y)))
\gamma_\ell(B(\rho_\alpha(Y)+\alpha^{-2}\delta_y))
\nonumber\\
&\quad\times
\overline{u_n(Y-x)}\,R_n(Y,y)v_{\leq\Lambda}(y-x)\,
u_{n+1}(Y-x,y-x).
\end{align}
Setting $Y=Z+x$ and $y=z+x$, the translation covariance of the collective center gives
\begin{align}
B(\rho_\alpha(Y))
&=B(\rho_\alpha(Z))+x,\\
B(\rho_\alpha(Y)+\alpha^{-2}\delta_y)
&=B(\rho_\alpha(Z)+\alpha^{-2}\delta_z)+x.
\end{align}
Moreover, $R_n(Y,y)=R_n(Z,z)$ by \eqref{eq:weighted-covariance-early}. Hence
\begin{align}
\ip{J_\alpha u}{\mathfrak a_R(v_{\leq\Lambda,\cdot})J_\alpha u}
&=
\sum_{n\geq0}\sqrt{n+1}
\int \dd Z\,\dd z\,
\overline{u_n(Z)}\,R_n(Z,z)v_{\leq\Lambda}(z)\,u_{n+1}(Z,z)
\nonumber\\
&\quad\times
\int \dd x\,
\gamma_\ell(B(\rho_\alpha(Z))+x)
\gamma_\ell(B(\rho_\alpha(Z)+\alpha^{-2}\delta_z)+x).
\end{align}
The last integral is the overlap of two normalized Gaussians whose centers differ by $\mathsf d_n(Z,z)$. Consequently,
\begin{align}
\int
\gamma_\ell(B(\rho_\alpha(Z))+x)
\gamma_\ell(B(\rho_\alpha(Z)+\alpha^{-2}\delta_z)+x)
\dd x
&=
C_\ell(\mathsf d_n(Z,z))
=1-\eta_n(Z,z)
\end{align}
on the support of $u_n$. Substituting this identity into the preceding expression proves \eqref{eq:weighted-lift} with $v$ replaced by $v_{\leq\Lambda}$. Since $\eta_n$ is translation invariant by the translation covariance of the collective center, both $R$ and $R(1-\eta)$ satisfy the assumptions of Lemma~\ref{lem:weighted}. The tail estimates \eqref{eq:tail-bound-full} and \eqref{eq:tail-bound} therefore allow us to pass to the limit $\Lambda\to\infty$.
\end{proof}

We now apply Lemma~\ref{lem:weighted-lift} with the trivial weight $R_n\equiv1$ to obtain a preliminary bound on the interaction cost of the lift.

\begin{lemma}\label{lem:lift-interaction}
For $u\in\mathcal G_{\delta,\alpha}\cap\mathcal Q(H_\alpha(0))$, we have
\begin{align}\label{eq:interaction-identity}
\ip{J_\alpha u}{H_\alpha J_\alpha u}
-\ip{u}{H_\alpha(0)u}
&=
2\alpha^{-1}\Rea\ip{u}{a_\eta(v)u},
\end{align}
where $\eta=(\eta_n)_{n\geq0}$ is defined in \eqref{eq:overlap}. Moreover, for every $D_1>0$, there is a constant $C>0$ such that
\begin{align}\label{eq:coarse-lift}
\left|
\ip{J_\alpha u}{H_\alpha J_\alpha u}
-\ip{u}{H_\alpha(0)u}
\right|
&\leq C\alpha^{-2}
\end{align}
for all normalized $u\in\mathcal G_{\delta,\alpha}\cap\mathcal Q(H_\alpha(0))$ satisfying $\ip{u}{H_\alpha(0)u}\leq D_1$.
\end{lemma}
\begin{proof}
By Lemma~\ref{lem:isometry}, the kinetic-energy and phonon-number expectations are unchanged by the lift. Applying Lemma~\ref{lem:weighted-lift} with $R_n\equiv1$, we therefore obtain
\begin{align}
\ip{J_\alpha u}{H_\alpha J_\alpha u}
-\ip{u}{H_\alpha(0)u}
&=
2\alpha^{-1}\Rea\left(
\ip{u}{a(v)u}
-\ip{u}{a_{1-\eta}(v)u}
\right)\nonumber\\
&=
2\alpha^{-1}\Rea\ip{u}{a_\eta(v)u},
\end{align}
which proves \eqref{eq:interaction-identity}.

By \eqref{eq:center-increment}, the boundedness of $f$ and the uniform bound on $A_\rho^{-1}$ from Lemma~\ref{lem:center}, we have
\begin{align}
|\mathsf d_n(Y,y)|
&\leq C\alpha^{-2}
\end{align}
whenever $\rho_\alpha(Y)\in\mathcal U_{\delta_0/4}$. Using $\ell^2=(2G\alpha^2)^{-1}$, we thus obtain
\begin{align}
0\leq\eta_n(Y,y)
&=
1-\exp\!\left(-\frac{| \mathsf d_n(Y,y)|^2}{4\ell^2}\right)
\leq\frac{|\mathsf d_n(Y,y)|^2}{4\ell^2}
\leq C\alpha^{-2}.
\end{align}
Since $\eta_n = 0$ for $\rho_\alpha(Y) \notin \mathcal U_{\delta_0/4}$, the bound holds uniformly in $n$, $Y$ and $y$. Applying Lemma~\ref{lem:weighted}, we then obtain
\begin{align}
\left|\alpha^{-1}\ip{u}{a_\eta(v)u}\right|
&\leq
C\alpha^{-2}\alpha^{-1}\norm{(N+1)^{1/2}u}
\bigl(\norm{P_fu}+\norm{u}\bigr).
\end{align}
The assumed energy bound together with \eqref{eq:coercivity} gives $\norm{P_fu}+\alpha^{-1}\norm{N^{1/2}u}\leq C$, which proves the desired estimate \eqref{eq:coarse-lift}.
\end{proof}

\subsection{Centered condensation for lifted states}
\label{subsec:lift-density}

For a finite nonnegative measure $\rho$, we define
\begin{align}\label{eq:lift-observables}
F(\rho)&=\int f\,\dd\rho,
&S(\rho)&=\int\phi^2\,\dd\rho,
&\mathcal P(\rho)&=P_4(F(\rho),S(\rho)).
\end{align}
Here $f$ and $P_4$ are defined in \eqref{eq:scores} and \eqref{eq:polynomial}, respectively.

The following lemma expresses the second moment of $F(\rho_\alpha)$ on Gaussian-lifted states in terms of the response matrix $A_{\rho_\alpha}$ defined in \eqref{eq:center-estimates}. It also provides the upper bound on the expectation of $\mathcal P(\rho_\alpha)$ needed to verify the criterion for centered condensation established in Section~\ref{subsec:centered-class} for Gaussian-lifted low-energy fiber states.

\begin{lemma}\label{lem:lift-density} There is a constant $C>0$ such that, for every normalized $u\in\mathcal G_{\delta,\alpha}$, we have
\begin{align}
\left| \mathbb E_{J_\alpha u}\bigl(|F(\rho_\alpha)|^2\bigr) - \frac{1}{4G\alpha^2}
\mathbb E_u\bigl(\Tr(A_{\rho_\alpha}^{\mathsf T}A_{\rho_\alpha})\bigr) \right| & \le C \alpha^{-3} , 
\label{eq:lift-density-moment}\\[1mm]
\mathbb E_{J_\alpha u}\bigl(\mathcal P(\rho_\alpha)\bigr)
&\leq C\alpha^{-2}.
\label{eq:lift-polynomial}
\end{align}
If, in addition, $D_0>0$, $u\in\mathcal Q(H_\alpha(0))$ and $\ip{u}{H_\alpha(0)u}\leq e^{\rm Pek}+D_0\alpha^{-2}$, then $J_\alpha u$ satisfies the assumptions of Lemma~\ref{lem:condensation}, with constants depending only on $D_0$ and $\delta$.
\end{lemma}

\begin{proof}
Let $\sigma_Z$ be the recentered empirical measure defined in \eqref{eq:recentered-gaussian}. By Lemma~\ref{lem:gaussian-averaging}, we have $B(\sigma_Z)=0$ and $\norm{\sigma_Z-\rho_0}_{\BL}\leq C\delta$ on the support of $u$. Applying \eqref{eq:gaussian-averaging} with $\mathfrak G=|F|^2$, we thus obtain
\begin{align}
\E_{J_\alpha u}\bigl(|F(\rho_\alpha)|^2\bigr)
&=\sum_{n\geq0}\int |u_n(Z)|^2\,\dd Z
\int_{\R^3}|\gamma_\ell(q)|^2|F(\tau_q\sigma_Z)|^2\,\dd q.
\end{align}
The first expansion in \eqref{eq:center-expansion} gives
\begin{align}\label{eq:lift-score-expansion}
F(\tau_q\sigma_Z)&=A_{\sigma_Z}q+O(|q|^2).
\end{align}
Since $D^2f$ is globally bounded and the total mass of $\sigma_Z$ is uniformly bounded by \eqref{eq:tube-number-support}, this expansion holds for all $q\in\R^3$, with a remainder uniform in $Z$.  Using $A_{\sigma_Z}=A_{\rho_\alpha(Z)}$ by \eqref{eq:response-invariance} and the Gaussian second moments
\begin{align}
\int_{\R^3}q_iq_j|\gamma_\ell(q)|^2\,\dd q
&=\frac{\ell^2}{2}\delta_{ij},
\end{align}
we obtain
\begin{align}
\int_{\R^3}|\gamma_\ell(q)|^2|F(\tau_q\sigma_Z)|^2\,\dd q
&=\frac{\ell^2}{2}\Tr\left(A_{\rho_\alpha(Z)}^{\mathsf T}A_{\rho_\alpha(Z)}\right)
+O(\ell^3+\ell^4).
\end{align}
Substituting $\ell^2=(2G\alpha^2)^{-1}$ and taking the expectation with respect to the fiber state $u$ proves \eqref{eq:lift-density-moment}. In particular, by the uniform boundedness of $A_\rho$, we also find
\begin{align}
\mathbb E_{J_\alpha u}\bigl(|F(\rho_\alpha)|^2\bigr)
&\leq C\alpha^{-2}.
\end{align}

We next estimate the expectation of the centering polynomial. The second expansion in \eqref{eq:center-expansion} gives
\begin{align}
S(\tau_q\sigma_Z)&=\int\phi^4\,\dd y+O(\delta+|q|)
\end{align}
uniformly for $q$ in a fixed neighborhood of the origin. Choosing $\delta$ sufficiently small, we may therefore fix $r>0$, independent of $\alpha$ and $Z$, such that
\begin{align}
\left|S(\tau_q\sigma_Z)-\int\phi^4\,\dd y\right|
&\leq\gamma,\qquad |q|\leq r,
\end{align}
where $\gamma>0$ is the constant appearing in \eqref{eq:polynomial}. By the definition of $P_4$, this implies
\begin{align}
\mathcal P(\tau_q\sigma_Z)
&\leq |F(\tau_q\sigma_Z)|^2,
\qquad |q|\leq r.
\end{align}
Since $f$ and $\phi^2$ are bounded and the total mass of $\sigma_Z$ is uniformly bounded by \eqref{eq:tube-number-support}, both $F(\tau_q\sigma_Z)$ and $S(\tau_q\sigma_Z)$ are uniformly bounded. Consequently, by \eqref{eq:lift-observables},
\begin{align}
|\mathcal P(\tau_q\sigma_Z)|
&=\left|P_4\bigl(F(\tau_q\sigma_Z),S(\tau_q\sigma_Z)\bigr)\right|
\leq C
\end{align}
uniformly in $q$, $Z$ and $\alpha$.  Applying Lemma~\ref{lem:gaussian-averaging} with $\mathfrak G=\mathcal P$, we therefore obtain
\begin{align}
\E_{J_\alpha u}\bigl(\mathcal P(\rho_\alpha)\bigr)
&\leq
\E_{J_\alpha u}\bigl(|F(\rho_\alpha)|^2\bigr)
+C\int_{|q|>r}|\gamma_\ell(q)|^2\,\dd q
\nonumber\\
&\leq C\alpha^{-2}+Ce^{-c\alpha^2},
\end{align}
which proves \eqref{eq:lift-polynomial}.

Finally, the lift preserves the spectral phonon-number bound \eqref{eq:tube-number-support}, and Lemma~\ref{lem:lift-interaction} gives
\begin{align}
\ip{J_\alpha u}{H_\alpha J_\alpha u}
&\leq e^{\rm Pek}+C\alpha^{-2}.
\end{align}
Together with \eqref{eq:lift-polynomial}, this verifies the assumptions of Lemma~\ref{lem:condensation}.
\end{proof}

\subsection{Mean-square control of the response matrix}
\label{subsec:response-matrix}

By Lemma~\ref{lem:lift-density}, Gaussian-lifted low-energy fiber states satisfy the assumptions of Lemma~\ref{lem:condensation}. We can therefore apply the fluctuation estimates from Section~\ref{subsec:fixed-observables}. Together with the Gaussian localization of the collective center, these estimates allow us to show that the response matrix $A_{\rho_\alpha}$ is close to the identity in mean square distance. Inserting this information into \eqref{eq:lift-density-moment} yields the sharp second-moment estimate required in Lemma~\ref{lem:translation-constraint}.

\begin{lemma}\label{lem:response-matrix}
Fix $D_0>0$. For normalized $u\in\mathcal G_{\delta,\alpha}\cap\mathcal Q(H_\alpha(0))$ satisfying $\ip{u}{H_\alpha(0)u}\leq e^{\rm Pek}+D_0\alpha^{-2}$, we have
\begin{align}
\E_u\left(\norm{A_{\rho_\alpha}-I_3}^2\right)
&\leq C\alpha^{-2/29},
\label{eq:response-matrix}\\[1mm]
\left|
\E_{J_\alpha u}\left(|F(\rho_\alpha)|^2\right)
-\frac{3}{4G\alpha^2}
\right|
&\leq C\alpha^{-2-1/29}.
\label{eq:sharp-density-moment}
\end{align}
The constant $C$ depends only on $D_0$ and $\delta$.
\end{lemma}

\begin{proof}Set $\Psi=J_\alpha u$. By Lemma~\ref{lem:lift-density}, $\Psi$ satisfies the assumptions of Lemma~\ref{lem:condensation}. We may therefore apply Lemma~\ref{lem:observable-variance} to the bounded functions $\partial_k f_j$, $j,k=1,2,3$. Since the calibration identities \eqref{eq:calibration} give $\int Df\dd\rho_0=I_3$, we obtain
\begin{align}\label{eq:variance:estimate}
\E_\Psi
\left\|
\int Df(y)\dd\rho_\alpha(y)-I_3
\right\|^2
&\leq C\alpha^{-2/29}.
\end{align}
By the definition of $A_\rho$ in \eqref{eq:center-estimates},
\begin{align}
A_\rho-\int Df(y)\dd\rho(y)
&=
\int\bigl(Df(y-B(\rho))-Df(y)\bigr)\dd\rho(y).
\end{align}
Since $Df$ is Lipschitz, we further have
\begin{align}
\left\|
A_\rho-\int Df(y)\dd\rho(y)
\right\|
&\leq C|B(\rho)|\,\rho(\R^3).
\end{align}
Since the lift preserves the spectral phonon-number bound \eqref{eq:tube-number-support}, we have
\begin{align}
\rho_\alpha(Y)(\R^3)
&=\alpha^{-2}n
\leq\norm{\phi}^2+\delta
\qquad \textnormal{for all} \qquad (x,Y)\in\textnormal{supp}\Psi_n.
\end{align}
Hence we get
\begin{align}
\left\|
A_{\rho_\alpha(Y)}
-\int Df(y)\dd\rho_\alpha(Y)(y)
\right\|
&\leq C|B(\rho_\alpha(Y))|.
\end{align}
Using \eqref{eq:center-moment}, we thus find
\begin{align}
\E_\Psi
\left\|
A_{\rho_\alpha}
-\int Df(y)\dd\rho_\alpha(y)
\right\|^2
&\leq C\E_\Psi\!\left[|B(\rho_\alpha)|^2\right]
\leq C\alpha^{-2}.
\end{align}
Together with \eqref{eq:variance:estimate} and \eqref{eq:response-expectation}, this yields
\begin{align}
\E_u\norm{A_{\rho_\alpha}-I_3}^2
&=\E_\Psi\norm{A_{\rho_\alpha}-I_3}^2
\leq C\alpha^{-2/29},
\end{align}
which proves \eqref{eq:response-matrix}.

Finally, the uniform boundedness of $A_\rho$ gives
\begin{align}
\left|\Tr(A_\rho^{\mathsf T}A_\rho)-3\right|
&=
\left|\left\langle A_\rho-I_3,A_\rho+I_3\right\rangle_{\rm HS}\right|
\leq C\norm{A_\rho-I_3}.
\end{align}
Therefore, by the Cauchy--Schwarz inequality and \eqref{eq:response-matrix}, we obtain
\begin{align}
\left|
\E_u\left(
\Tr(A_{\rho_\alpha}^{\mathsf T}A_{\rho_\alpha})-3
\right)
\right|
&\leq C\E_u\norm{A_{\rho_\alpha}-I_3} \leq C\left(
\E_u\norm{A_{\rho_\alpha}-I_3}^2
\right)^{1/2}
\leq C\alpha^{-1/29}.
\end{align}
Inserting this into \eqref{eq:lift-density-moment} proves the bound in \eqref{eq:sharp-density-moment}.
\end{proof}

\subsection{Evaluation of the weighted interaction}
\label{subsec:sharp-interaction}

We now evaluate the leading contribution to the interaction cost of the Gaussian lift. To this end, we use the center-increment formula \eqref{eq:center-increment}, which describes the change of the collective center when a single phonon is added.

We fix $D_0>0$, and consider normalized $u\in\mathcal G_{\delta,\alpha}\cap\mathcal Q(H_\alpha(0))$ satisfying $\ip{u}{H_\alpha(0)u}\leq e^{\rm Pek}+D_0\alpha^{-2}$.

For $Y=(y_1,\ldots,y_n)\in(\R^3)^n$ satisfying $\rho_\alpha(Y)\in\mathcal U_{\delta_0/4}$, we define the translation invariant weight
\begin{align}\label{eq:score-kernel}
R_n^{(0)}(Y,y)
&=
\left|
A_{\rho_\alpha(Y)}^{-1}
f(y-B(\rho_\alpha(Y)))
\right|^2,
\qquad y\in\R^3,
\end{align}
and set $R_n^{(0)}(Y,y)=0$ otherwise. The uniform invertibility of $A_\rho$ from Lemma~\ref{lem:center}, together with the boundedness of $f$, implies that $R_n^{(0)}$ is uniformly bounded.

Recalling the definition of $\mathsf d_n$ in \eqref{eq:overlap}, we can apply \eqref{eq:center-increment} to obtain 
\begin{align}
\mathsf d_n(Y,y)
&=
\alpha^{-2}
A_{\rho_\alpha(Y)}^{-1}
f(y-B(\rho_\alpha(Y)))
+O(\alpha^{-4}),
\end{align}
uniformly for $\rho_\alpha(Y)\in\mathcal U_{\delta_0/4}$ and $y\in\R^3$. Hence
\begin{align}
\frac{|\mathsf d_n(Y,y)|^2}{4\ell^2}
&=
\frac{G}{2\alpha^2}R_n^{(0)}(Y,y)
+O(\alpha^{-4}),
\end{align}
where we used $\ell^2=(2G\alpha^2)^{-1}$. Since the left-hand side is of order $O(\alpha^{-2})$, expanding the exponential in \eqref{eq:def:C:ell} yields
\begin{align}\label{eq:overlap-expansion}
\eta_n(Y,y)
&=
\frac{G}{2\alpha^2}R_n^{(0)}(Y,y)+\mathcal R_n(Y,y) \quad \text{with} \quad
\sup_{n\geq0}\, \norm{\mathcal R_n}_\infty
\leq C\alpha^{-4}.
\end{align}
Since both $\eta_n$ and $R_n^{(0)}$ are translation invariant and vanish outside the prescribed neighborhood, the same holds for the remainder $\mathcal R_n$.

Let us write $R^{(0)}=(R_n^{(0)})_{n\geq0}$ and $\mathcal R=(\mathcal R_n)_{n\geq0}$ and set
\begin{align}
I_\alpha(u)
&=
\alpha^{-1}\Rea\ip{u}{a_{R^{(0)}}(v)u}.
\end{align}
Inserting \eqref{eq:overlap-expansion} into \eqref{eq:interaction-identity}, we obtain
\begin{align}
\ip{J_\alpha u}{H_\alpha J_\alpha u}
-\ip{u}{H_\alpha(0)u}
&=
G\alpha^{-2}I_\alpha(u)
+2\alpha^{-1}\Rea\ip{u}{a_{\mathcal R}(v)u}.
\end{align}
To bound the remainder, we invoke Lemma~\ref{lem:weighted}. With \eqref{eq:overlap-expansion}, this gives
\begin{align}
\left|\alpha^{-1}\ip{u}{a_{\mathcal R}(v)u}\right|
&\leq
C\alpha^{-4}
\alpha^{-1}\norm{(N+1)^{1/2}u}
\bigl(\norm{P_fu}+\norm{u}\bigr)
\leq C\alpha^{-4},
\end{align}
where the last inequality follows from the assumed energy bound and \eqref{eq:coercivity}. Consequently,
\begin{align}\label{eq:weighted-cost}
\ip{J_\alpha u}{H_\alpha J_\alpha u}
-\ip{u}{H_\alpha(0)u}
&=
G\alpha^{-2}I_\alpha(u)+O(\alpha^{-4}).
\end{align}
It thus remains to determine the leading-order contribution in $I_\alpha(u)$.

\begin{lemma}\label{lem:weighted-evaluation}
For every $D_0>0$, there is a $C>0$ such that, for all sufficiently large $\alpha$,
\begin{align}\label{eq:weighted-evaluation}
\left|I_\alpha(u)-\frac{3}{4G}\right|
&\leq C\alpha^{-1/58}
\end{align}
for all normalized $u\in\mathcal G_{\delta,\alpha}\cap\mathcal Q(H_\alpha(0))$ satisfying $\ip{u}{H_\alpha(0)u}\leq e^{\rm Pek}+D_0\alpha^{-2}$.
\end{lemma}
\begin{proof}
Set $\Psi=J_\alpha u$. We first transfer the weighted interaction to the lifted state, for which the centered condensation estimates are available. Applying Lemma~\ref{lem:weighted-lift} with $R=R^{(0)}$, we obtain
\begin{align}
\alpha^{-1}\Rea\ip{\Psi}{\mathfrak a_{R^{(0)}}(v_\cdot)\Psi}
&=
\alpha^{-1}\Rea\ip{u}{a_{R^{(0)}(1-\eta)}(v)u}.
\end{align}
Consequently,
\begin{align}
I_\alpha(u)
&=
\alpha^{-1}\Rea\ip{\Psi}{\mathfrak a_{R^{(0)}}(v_\cdot)\Psi}
+
\alpha^{-1}\Rea\ip{u}{a_{R^{(0)}\eta}(v)u}.
\end{align}
Since $R^{(0)}$ is uniformly bounded and $\sup_n\norm{\eta_n}_\infty\leq C\alpha^{-2}$, Lemma~\ref{lem:weighted} and \eqref{eq:coercivity} give
\begin{align}\label{eq:transfer-weight}
I_\alpha(u)
&=
\alpha^{-1}\Rea\ip{\Psi}{\mathfrak a_{R^{(0)}}(v_\cdot)\Psi}
+O(\alpha^{-2}).
\end{align}

We next replace the configuration-dependent weight $R^{(0)}$ by its limiting value. To this end, we abbreviate
\begin{align}
m(y)
&=|f(y)|^2,
&
h(Y)
&=\norm{A_{\rho_\alpha(Y)}-I_3}.
\end{align}
Since $A_\rho$ is uniformly invertible on the fixed neighborhood of the Pekar manifold,
\begin{align}
\norm{A_\rho^{-1}-I_3}
&=
\norm{A_\rho^{-1}(I_3-A_\rho)}
\leq C\norm{A_\rho-I_3}.
\end{align}
Using also the boundedness and Lipschitz continuity of $f$, we obtain, on the support of $\Psi$,
\begin{align}\label{eq:score-replacement}
|R_n^{(0)}(Y,y)-m(y)|
&\leq C\norm{A_{\rho_\alpha(Y)}^{-1}-I_3}
+C\abs{f(y-B(\rho_\alpha(Y)))-f(y)}
\nonumber\\[1mm]
&\leq C\bigl(h(Y)+|B(\rho_\alpha(Y))|\bigr).
\end{align}
Moreover, $|R_n^{(0)}(Y,y)-m(y)|\leq C$ uniformly in $n$, $Y$ and $y$.

To estimate the corresponding interaction form, we split the Fröhlich interaction into low and high momenta, $v=v_{\leq\Lambda}+v_{>\Lambda}$. For the low-frequency part, we have $\norm{v_{\leq\Lambda}}_2\leq C\Lambda^{1/2}$. With the aid of the sectorwise Cauchy--Schwarz estimate used in the proof of \eqref{eq:creation-bounds}, together with \eqref{eq:score-replacement}, one finds
\begin{align}\label{eq:score-low-frequency}
\left|
\alpha^{-1}
\ip{\Psi}
{\mathfrak a_{R^{(0)}-m}(v_{\leq\Lambda,\cdot})\Psi}
\right|
&\leq
C\Lambda^{1/2}
\bigl(
\norm{h\Psi}
+
\norm{B(\rho_\alpha)\Psi}
\bigr)
\alpha^{-1}\norm{N^{1/2}\Psi}.
\end{align}
By \eqref{eq:response-expectation} and \eqref{eq:response-matrix},
\begin{align}
\norm{h\Psi}^2
&=
\E_\Psi\norm{A_{\rho_\alpha}-I_3}^2
=
\E_u\norm{A_{\rho_\alpha}-I_3}^2
\leq C\alpha^{-2/29}.
\end{align}
Moreover, \eqref{eq:center-moment} gives
\begin{align}
\norm{B(\rho_\alpha)\Psi}
&\leq C\alpha^{-1},
\end{align}
while the spectral phonon-number bound \eqref{eq:tube-number-support} implies $\alpha^{-1}\norm{N^{1/2}\Psi}\leq C$. Hence
\begin{align}
\left|
\alpha^{-1}
\ip{\Psi}
{\mathfrak a_{R^{(0)}-m}(v_{\leq\Lambda,\cdot})\Psi}
\right|
&\leq C\Lambda^{1/2}\alpha^{-1/29}.
\end{align}

For the high-frequency part, we use only the uniform boundedness of $R_n^{(0)}-m$. The tail estimate \eqref{eq:tail-bound-full}, together with the kinetic-energy and phonon-number bounds on $\Psi$, directly gives
\begin{align}
\left|
\alpha^{-1}
\ip{\Psi}
{\mathfrak a_{R^{(0)}-m}(v_{>\Lambda,\cdot})\Psi}
\right|
&\leq C\Lambda^{-1/2}.
\end{align}
By choosing $\Lambda=\alpha^{1/29}$, we balance the two errors and find
\begin{align}\label{eq:fixed-score}
\alpha^{-1}\Rea
\ip{\Psi}{\mathfrak a_{R^{(0)}}(v_\cdot)\Psi}
&=
\alpha^{-1}\Rea
\ip{\Psi}{\mathfrak a_m(v_\cdot)\Psi}
+O(\alpha^{-1/58}).
\end{align}
Combining this with \eqref{eq:transfer-weight}, we obtain
\begin{align}
I_\alpha(u)
&=
\alpha^{-1}\Rea
\ip{\Psi}{\mathfrak a_m(v_\cdot)\Psi}
+O(\alpha^{-1/58}).
\end{align}

It remains to evaluate the expectation of $\mathfrak a_m(v_{\cdot})$ with $m= |f|^2$. We set $w=W(\alpha\phi)^*\Psi$ and use the Weyl conjugation  to write
\begin{align}\label{eq:scalar-potential}
\alpha^{-1}\Rea\ip{\Psi}{\mathfrak a_m(v_\cdot)\Psi}
&=
\ip{w}{U_mw}
+
\alpha^{-1}\Rea\ip{w}{\mathfrak a_m(v_\cdot)w},
\end{align}
with the electron potential
\begin{align}
U_m(x)
&=
\int v_x(y)m(y)\phi(y)\dd y.
\end{align}
We first note that $U_m$ is bounded. Splitting the integral into $|x-y|\leq1$ and $|x-y|>1$ gives
\begin{align}
|U_m(x)|
&\leq
\norm{m\phi}_\infty
\int_{|y|\leq1}|v(y)|\dd y
+
\left(
\int_{|x-y|>1}|v_x(y)|^2\dd y
\right)^{1/2}
\norm{m\phi}_2.
\end{align}
The first term is bounded since $v$ is locally integrable, while the second one is bounded due to $v\one_{\{|\,\cdot\,|>1\}}\in L^2(\R^3)$.

For completeness, we justify \eqref{eq:scalar-potential} by first replacing $v$ with its ultraviolet cutoff $v_{\leq\Lambda}$. After Weyl conjugation, the scalar term is
\begin{align}
U_{m,\Lambda}(x)
&=
\int v_{\leq\Lambda,x}(y)m(y)\phi(y)\dd y.
\end{align}
Since $\widehat v(k)=c_v|k|^{-1}$ and $m\phi\in H^2(\R^3)$, we have
\begin{align}
\sup_x|U_m(x)-U_{m,\Lambda}(x)|
&\leq
C\int_{|k|>\Lambda}
|k|^{-1}|\widehat{m\phi}(k)|\dd k
\leq
C\Lambda^{-3/2}\norm{m\phi}_{H^2}.
\end{align}
Hence $U_{m,\Lambda}\to U_m$ uniformly as $\Lambda\to\infty$. For the second term, the tail estimate \eqref{eq:tail-bound-full} gives
\begin{align}
\left|
\alpha^{-1}
\ip{w}{\mathfrak a_m(v_{>\Lambda,\cdot})w}
\right|
&\leq
C\Lambda^{-1/2}\alpha^{-1}
\norm{(N+1)^{1/2}w}\norm{\nabla_xw},
\end{align}
which tends to zero as $\Lambda\to\infty$. Since the same estimate applies to $\Psi$ on the left-hand side of \eqref{eq:scalar-potential}, this proves the identity.

We next estimate the second term in \eqref{eq:scalar-potential}. Applying Lemma~\ref{lem:weighted} gives
\begin{align}
\left|
\alpha^{-1}
\ip{w}{\mathfrak a_m(v_\cdot)w}
\right|
&\leq
C\alpha^{-1}
\norm{(N+1)^{1/2}w}
\bigl(\norm{\nabla_xw}+\norm{w}\bigr).
\end{align}
By \eqref{eq:condensation}, we also have
\begin{align}
\alpha^{-2}\ip{w}{Nw}
&\leq C\alpha^{-2/29}.
\end{align}
Together with the kinetic-energy bound in Lemma~\ref{lem:condensation} and $\norm{w}=1$, this yields
\begin{align}
\left|
\alpha^{-1}
\ip{w}{\mathfrak a_m(v_\cdot)w}
\right|
&\leq C\alpha^{-1/29}.
\end{align}

Finally, recall that $P=|\psi\rangle\langle\psi|$ and $Q=I-P$. Since $U_m$ is bounded, expanding $w=Pw+Qw$, estimating the mixed terms by the Cauchy--Schwarz inequality and using $\norm{Pw}^2=1-\norm{Qw}^2$, we obtain
\begin{align}
\left|
\ip{w}{U_mw}
-\ip{\psi}{U_m\psi}
\right|
&\leq C\norm{Qw}
\leq C\alpha^{-1/58},
\end{align}
where the last inequality follows from \eqref{eq:condensation}. By definition of $U_m$ and Tonelli's theorem,
\begin{align}
\ip{\psi}{U_m\psi}
&=
\int m(y)\phi(y)
\left(
\int v_x(y)\psi(x)^2\dd x
\right)\dd y.
\end{align}
The Pekar equation \eqref{eq:pekar} implies $\int v_x(y)\psi(x)^2\dd x=\phi(y)$. Since $\rho_0=\phi^2\dd y$ and $m=|f|^2$, it follows that
\begin{align}
\ip{\psi}{U_m\psi}
&=
\int m(y)\phi(y)^2\dd y
=
\int |f|^2\dd\rho_0.
\end{align}
Combining \eqref{eq:transfer-weight}, \eqref{eq:fixed-score}, \eqref{eq:scalar-potential} and the preceding estimates thus leads to
\begin{align}
I_\alpha(u)
&=
\int |f|^2\dd\rho_0
+O(\alpha^{-1/58}).
\end{align}
Finally, the calibration identity \eqref{eq:calibration} yields $\int|f|^2\dd\rho_0=3/(4G)$, which proves \eqref{eq:weighted-evaluation}.
\end{proof}
\subsection{The sharp energy cost of the lift}
\label{subsec:sharp-lift}

We can now determine the leading energy cost of the Gaussian lift.

\begin{proposition}\label{prop:sharp-lift}
For every $D_0>0$, there is a constant $C>0$ such that, for all sufficiently large $\alpha$,
\begin{align}\label{eq:sharp-lift}
\left|\ip{J_\alpha u}{H_\alpha J_\alpha u}
-\ip{u}{H_\alpha(0)u}
-\frac{3}{4\alpha^2}\right|
&\leq C\alpha^{-(2+1/58)}
\end{align}
for all normalized $u\in\mathcal G_{\delta,\alpha}\cap\mathcal Q(H_\alpha(0))$ satisfying $\ip{u}{H_\alpha(0)u}\leq e^{\rm Pek}+D_0\alpha^{-2}$.
\end{proposition}

\begin{proof}
Combining \eqref{eq:weighted-cost} with \eqref{eq:weighted-evaluation}, we obtain
\begin{align}
\ip{J_\alpha u}{H_\alpha J_\alpha u}
-\ip{u}{H_\alpha(0)u}
&=\frac{G}{\alpha^2}I_\alpha(u)+O(\alpha^{-4})
\nonumber\\
&=\frac{3}{4\alpha^2}+O(\alpha^{-(2+1/58)}),
\end{align}
which proves \eqref{eq:sharp-lift}.
\end{proof}

\section{Proof of the main theorem}\label{sec:main-proof}

The preceding sections provide the ingredients for the final estimates on the min-max values. Corollary~\ref{cor:coercive-comparison} establishes a quadratic lower bound for the electron-field Hamiltonian in terms of $\mathbb B_0$, subject to suitable centering conditions. In Section~\ref{sec:lift}, we constructed a Gaussian lift of low-energy fiber states and verified these conditions for the lifted states. Proposition~\ref{prop:sharp-lift} further determines the interaction cost introduced by the lift.

We now combine these results to prove the main theorem. Starting from a low-energy fiber trial space, we first apply the phonon-number cutoff from Lemma~\ref{lem:coarse-number} and the fixed-tube cutoff from Lemma~\ref{lem:fixed-tube-cutoff}. The resulting states are mapped into the electron-field space by the Gaussian lift $J_\alpha$ defined in \eqref{eq:lift}. We then apply the Weyl transformation, the fluctuation-number cutoff from Lemma~\ref{lem:shifted-cutoff}, and projection onto the Pekar electron state to obtain trial states for the field operator $\mathbb B_0$. Here and below, $\delta>0$ denotes the fixed radius chosen in Section~\ref{sec:lift}. The successive spaces and linear maps are
\begin{align}
 \mathcal V
 &\xrightarrow{\,L_{\delta,\alpha}\circ\chi_0\,}
 \widetilde{\mathcal V}
 \xrightarrow{\,J_\alpha\,}
 \mathcal L
 \xrightarrow{\,T_\alpha\,}
 \mathcal U\subset\mathcal F,
\end{align}
where $\mathcal V,\widetilde{\mathcal V},\mathcal U\subset\mathcal F$ are Fock-space trial spaces and $\mathcal L\subset\mathcal H$ is the space of lifted states. The map $T_\alpha$, defined explicitly below, denotes the composition of the Weyl transformation, the fluctuation-number cutoff and the electron projection.

The injectivity of the first mapping follows from Lemmas~\ref{lem:coarse-number} and \ref{lem:fixed-tube-cutoff}, while $J_\alpha$ is an isometry by \eqref{eq:isometry}. It therefore remains to verify that $T_\alpha$ is injective on $\mathcal L$. Combining the corresponding energy bounds with the min-max principle for $\mathbb B_0$ then yields the desired lower bound. We provide the details in the following proof.

\begin{proof}[Proof of Theorem~\ref{thm:main}]
We fix $D_0>\max\{c_{\rm Bog}+2,1\}$. By the essential-spectrum identity \eqref{eq:inf:essential} and the ground-state energy asymptotics \eqref{eq:ground-second-order-intro}, there is $\alpha_0\geq1$, independent of $n$, such that
\begin{align}\label{eq:uniform-minmax-bound}
\mu_n(H_\alpha(0))
&\leq E_\alpha+\alpha^{-2}
\leq e^{\rm Pek}+D_0\alpha^{-2}
\end{align}
for every $n\geq1$ and $\alpha\geq\alpha_0$. For such $\alpha$, fix $n\geq1$ and choose an $n$-dimensional subspace $\mathcal V\subset\mathcal Q(H_\alpha(0))$ such that every normalized $u\in\mathcal V$ satisfies
\begin{align}
 \langle u,H_\alpha(0)u\rangle
 &\leq\mu_n(H_\alpha(0))+\alpha^{-4}.
\end{align}

\noindent \emph{Preparation of the fiber space.}
Apply first $\chi_0$ from Lemma~\ref{lem:coarse-number} and then $L_{\delta,\alpha}$ from Lemma~\ref{lem:fixed-tube-cutoff}. Both cutoffs are injective on the successive low-energy images and each has normalized energy cost $O(\alpha^{-4})$. Moreover, the first cutoff imposes a spectral number cutoff, which is preserved by the second cutoff. Consequently, the subspace
\begin{align}
 \widetilde{\mathcal V}
 :=( L_{\delta,\alpha}\circ \chi_0) \mathcal V
 \subset\mathcal G_{\delta,\alpha}\cap\mathcal Q(H_\alpha(0))
\end{align}
with $\mathcal G_{\delta,\alpha}$ defined in \eqref{eq:tube-space} has dimension $n$, and every normalized $u\in\widetilde{\mathcal V}$ satisfies
\begin{align}\label{eq:final-localized-fiber}
 \langle u,H_\alpha(0)u\rangle
 &\leq\mu_n(H_\alpha(0))+C\alpha^{-4}
\end{align}
for some constant $C>0$. In particular, for sufficiently large $\alpha$, these vectors lie in the fixed low-energy window required for the estimates below.\medskip

\noindent \emph{The lifted space.}
Define $\mathcal L:=J_\alpha\widetilde{\mathcal V}\subset\mathcal Q(H_\alpha)$. Since $J_\alpha$ is an isometry, $\dim\mathcal L=n$. Every normalized $\Psi\in\mathcal L$ is of the form $\Psi=J_\alpha u$ with normalized $u\in\widetilde{\mathcal V}$. Lemma~\ref{lem:lift-density} verifies the assumptions of Lemma~\ref{lem:condensation} for such vectors, uniformly on the unit sphere of $\mathcal L$, while \eqref{eq:sharp-density-moment} supplies the additional estimate \eqref{eq:density-moment-hypothesis}. Thus, Corollary~\ref{cor:coercive-comparison} applies to every normalized vector in $\mathcal L$.\medskip

\noindent \emph{The trial space for $\mathbb B_0$.}
With $\theta=\alpha^{-1/29}$, define $T_\alpha:\mathcal L\to\mathcal F$ by
\begin{align}\label{eq:final-injective-map}
 T_\alpha\Psi
 &=(\langle\psi|\otimes I)
   \chi\bigl(N/(\theta\alpha^2)\bigr)W(\alpha\phi)^*\Psi,
\end{align}
and set $\mathcal U:=T_\alpha\mathcal L\subset\mathcal F$. We first show that $T_\alpha$ is injective on $\mathcal L$. For normalized $\Psi\in\mathcal L$, set
\begin{align}
z&=\frac{\chi(N/(\theta\alpha^2))w}
          {\|\chi(N/(\theta\alpha^2))w\|} \qquad \text{with}\qquad  w=W(\alpha\phi)^*\Psi.
\end{align}
By Lemma~\ref{lem:shifted-cutoff}, the fluctuation-number cutoff satisfies $
 \|\chi(N/(\theta\alpha^2))w\|^2
 \geq1-C\alpha^{-1/29}$,
while the electron condensation estimate gives $\|Qz\|^2
 \leq C\alpha^{-1/29}$. Consequently, we obtain
\begin{align}
 \|T_\alpha\Psi\|^2
 &=
 \|\chi(N/(\theta\alpha^2))w\|^2
 (1-\|Qz\|^2)
 \geq\frac12
\end{align}
for sufficiently large $\alpha$. Since $T_\alpha$ is linear, this proves injectivity on $\mathcal L$. We therefore have
\begin{align}
 \dim\mathcal V=\dim\widetilde{\mathcal V}
 =\dim\mathcal L=\dim\mathcal U=n.
\end{align}

\noindent \emph{Energy comparison and min-max argument.}
Let $u\in\widetilde{\mathcal V}$ be normalized and set $\Psi=J_\alpha u$. With $z$ as above, write
\begin{align}
 v&=(\langle\psi|\otimes I)z,
 &
 E_z&=\langle z,W(\alpha\phi)^*H_\alpha W(\alpha\phi) z\rangle.
\end{align}
Then $\|v\|^2=1-\|Qz\|^2 \ge 1 - C \alpha^{-1/29}$. By Corollary~\ref{cor:coercive-comparison}, we have
\begin{align}
 \alpha^2(E_z-e^{\rm Pek})
 &\geq
 (1-C\alpha^{-1/58})\langle v,\mathbb B_0v\rangle
 -\frac34-C\alpha^{-1/58}.
\end{align}

The ground-state lower bound gives $E_z\geq e^{\rm Pek}-C\alpha^{-2}$. On the other hand, Lemma~\ref{lem:shifted-cutoff} and the low-energy assumption on $\Psi$ yield $E_z\leq e^{\rm Pek}+C\alpha^{-2}$. Thus
\begin{align}
 |\alpha^2(E_z-e^{\rm Pek})|
 &\leq C.
\end{align}
We then divide the above quadratic estimate by $(1-C\alpha^{-1/58})\|v\|^2$ to obtain
\begin{align}
\frac{\langle v,\mathbb B_0v\rangle}{\|v\|^2}
&\leq
\alpha^2(E_z-e^{\rm Pek})
+\frac34+C\alpha^{-1/58}.
\end{align}

By Lemma~\ref{lem:shifted-cutoff}, we further have
\begin{align}
 E_z
 &\leq
 \langle\Psi,H_\alpha\Psi\rangle
 +C\left(
 \alpha^{-(2+1/29)}
 +\alpha^{-(4-2/29)}
 \right).
\end{align}
We conclude that
\begin{align}
 \alpha^{-2}
 \frac{\langle T_\alpha\Psi,\mathbb B_0T_\alpha\Psi\rangle}
      {\|T_\alpha\Psi\|^2}
 &\leq
 \langle\Psi,H_\alpha\Psi\rangle-e^{\rm Pek}
 +\frac{3}{4\alpha^2}
 +C\alpha^{-(2+1/58)},
\end{align}
where we used that $v$ is a nonzero scalar multiple of $T_\alpha\Psi$.

Combining this estimate with the sharp lift comparison of Proposition~\ref{prop:sharp-lift} and \eqref{eq:final-localized-fiber}, we obtain
\begin{align}
 \alpha^{-2}
 \frac{\langle T_\alpha J_\alpha u,\mathbb B_0T_\alpha J_\alpha u\rangle}
      {\|T_\alpha J_\alpha u\|^2}
 &\leq\langle J_\alpha u,H_\alpha J_\alpha u\rangle-e^{\rm Pek}
       +\frac{3}{4\alpha^2}+C\alpha^{-(2+1/58)}
 \notag\\
 &\leq\langle u,H_\alpha(0)u\rangle-e^{\rm Pek}
       +\frac{3}{2\alpha^2}+C\alpha^{-(2+1/58)}
 \notag\\
 &\leq\mu_n(H_\alpha(0))-e^{\rm Pek}
       +\frac{3}{2\alpha^2}+C\alpha^{-(2+1/58)}.
\end{align}
Since $T_\alpha J_\alpha$ is injective on $\widetilde{\mathcal V}$, its image $\mathcal U$ is $n$-dimensional. The preceding inequality therefore bounds the Rayleigh quotient of $\mathbb B_0$ on every nonzero vector of $\mathcal U$. By the min-max principle, this implies that
\begin{align}
 \alpha^{-2}\mu_n(\mathbb B_0)
 &\leq\mu_n(H_\alpha(0))-e^{\rm Pek}
       +\frac{3}{2\alpha^2}+C\alpha^{-(2+1/58)}.
\end{align}
Finally, use \eqref{eq:quadratic-levels}, namely $\mu_n(\mathbb B_0)=c_{\rm Bog}+3/2+\Lambda_n$, to conclude
\begin{align}
 \mu_n(H_\alpha(0))
 &\geq e^{\rm Pek}+\alpha^{-2}(c_{\rm Bog}+\Lambda_n)
       -C\alpha^{-(2+1/58)}.
\end{align}

Since \eqref{eq:uniform-minmax-bound} holds uniformly in $n$ and all subsequent estimates are independent of the dimension of the trial spaces, both $C$ and the lower bound on $\alpha$ can be chosen independently of $n$. This completes the proof.
\end{proof}

\appendix

\section{Weighted annihilation operators and Lieb--Yamazaki bounds}
\label{app:weighted-maps}

The localization maps and the Gaussian lift
give rise to interaction terms with coefficients depending both on
the phonon configuration and on the position of the phonon being
created or annihilated. To treat these terms in a unified way, we
introduce weighted annihilation operators.

Let $R=(R_n)_{n\geq 0}$ be a family of measurable functions
$R_n:\R^{3n}\times\R^3\to\mathbb C$, symmetric in their first $n$
variables, such that
\begin{align*}
r:=\sup_{n\geq 0}\|R_n\|_\infty<\infty.
\end{align*}
For $g\in L^2(\R^3)$, we define on finite-particle vectors
\begin{align}\label{eq:weighted-annihilation}
(a_R(g)u)_n(Y)
=
\sqrt{n+1}
\int
\overline{g(y)}R_n(Y,y)u_{n+1}(Y,y)\dd y,
\end{align}
where $Y=(y_1,\ldots,y_n)$. The corresponding creation operator is
given by
\begin{align*}
(a_R(g)^*u)_{n+1}(Y)
=
\frac{1}{\sqrt{n+1}}
\sum_{j=1}^{n+1}
g(y_j)\overline{R_n(Y^{\widehat j},y_j)}
u_n(Y^{\widehat j}),
\end{align*}
where $Y^{\widehat j}$ denotes the configuration $Y$ with $y_j$
removed. By Cauchy--Schwarz and the symmetry of the phonon wave
functions, we obtain
\begin{align}\label{eq:creation-bounds}
\|a_R(g)u\|
\leq r\|g\|\|N^{1/2}u\|,
\qquad
\|a_R(g)^*u\|
\leq r\|g\|\|(N+1)^{1/2}u\|.
\end{align}
Although the weighted creation and annihilation operators do not
satisfy the canonical commutation relations in general, they do satisfy
the usual commutation relations with the number operator,
\begin{align}\label{eq:weighted-number-shift}
[N,a_R(g)]=-a_R(g),
\qquad
[N,a_R(g)^*]=a_R(g)^*.
\end{align}

For the estimates in the fiber Fock space, we shall additionally
assume that the weights are invariant under simultaneous translations,
\begin{align}\label{eq:weighted-covariance-early}
R_n(Y+a,y+a)=R_n(Y,y)
\qquad\text{for all}\qquad a\in\R^3.
\end{align}
Writing $U_a=e^{-ia\cdot P_f}$, we then have
\begin{align}\label{eq:weighted-translation-early}
U_a a_R(g)U_a^*
=
a_R(g(\cdot-a)).
\end{align}
For $g\in H^1(\R^3)$, differentiation at $a=0$ yields
\begin{align}\label{eq:weighted-Pf-commutator-early}
[P_{f,j},a_R(g)]
=
-i\,a_R(\partial_jg),
\qquad j=1,2,3.
\end{align}
In particular, the derivative acts only on $g$ and no regularity
of the weights $R_n$ is required.

For a measurable family $x\mapsto g_x\in L^2(\R^3)$ with
$\sup_x\|g_x\|<\infty$, we define the corresponding operator on
the electron-field space by
\begin{align}\label{eq:weighted-full-map}
(\mathfrak a_R(g_\cdot)\Psi)(x)
=
a_R(g_x)\Psi(x).
\end{align}
Applying \eqref{eq:creation-bounds} at fixed $x$ and integrating
over the electron variable gives
\begin{align}\label{eq:full-creation-bounds}
\|\mathfrak a_R(g_\cdot)\Psi\|
\leq r\sup_x\|g_x\|\|N^{1/2}\Psi\|,
\qquad
\|\mathfrak a_R(g_\cdot)^*\Psi\|
\leq r\sup_x\|g_x\|\|(N+1)^{1/2}\Psi\|.
\end{align}
The commutation relations \eqref{eq:weighted-number-shift} hold
analogously for the electron-field operators.

We next extend the Lieb--Yamazaki bounds \cite{LiebYamazaki} to
the weighted annihilation operators. To this end,
we decompose the Fr\"ohlich interaction in Fourier space according to
\begin{align}\label{eq:fourier-split}
\widehat v_{\leq\Lambda}
=
\widehat v\,\one_{\{|k|\leq\Lambda\}},
\qquad
\widehat v_{>\Lambda}
=
\widehat v\,\one_{\{|k|>\Lambda\}},
\end{align}
and use the notation $g_x(y)=g(y-x)$ for translates of a function $g$.

\begin{lemma}\label{lem:weighted}
Let $R$ be a family of weights as described above. There exists a constant
$C>0$ such that, for all $\Lambda\geq 1$,
\begin{align}
\left|\ip{\Psi}{\mathfrak a_R(v_\cdot)\Psi}\right|
&\leq
Cr\|(N+1)^{1/2}\Psi\|
\bigl(\|\nabla_x\Psi\|+\|\Psi\|\bigr),
\label{eq:weighted-bound-full}\\
\left|\ip{\Psi}{\mathfrak a_R(v_{>\Lambda,\cdot})\Psi}\right|
&\leq
Cr\Lambda^{-1/2}\|(N+1)^{1/2}\Psi\|
\|\nabla_x\Psi\|.
\label{eq:tail-bound-full}
\end{align}
If, in addition, $R$ satisfies
\eqref{eq:weighted-covariance-early}, then
\begin{align}
\left|\ip{u}{a_R(v)u}\right|
&\leq
Cr\|(N+1)^{1/2}u\|
\bigl(\|P_fu\|+\|u\|\bigr),
\label{eq:weighted-bound}\\
\left|\ip{u}{a_R(v_{>\Lambda})u}\right|
&\leq
Cr\Lambda^{-1/2}\|(N+1)^{1/2}u\|
\|P_fu\|.
\label{eq:tail-bound}
\end{align}
\end{lemma}

\begin{proof}Setting
\begin{align*}
\widehat w_{\Lambda,j}(k)
=
-ik_j|k|^{-2}\widehat v(k)\one_{\{|k|>\Lambda\}},
\qquad j=1,2,3,
\end{align*}
we have
\begin{align}\label{eq:divergence}
v_{>\Lambda}
=
\sum_{j=1}^3\partial_jw_{\Lambda,j},
\qquad
\|v_{\leq\Lambda}\|_2\leq C\Lambda^{1/2},
\qquad
\sum_{j=1}^3\|w_{\Lambda,j}\|_2
\leq C\Lambda^{-1/2}.
\end{align}
Since $\partial_{x_j}w_{\Lambda,j}(y-x)
=-(\partial_jw_{\Lambda,j})(y-x)$, we obtain in the electron-field
space
\begin{align*}
\mathfrak a_R(v_{>\Lambda,\cdot})
=
-i\sum_{j=1}^3
[-i\partial_{x_j},\mathfrak a_R(w_{\Lambda,j,\cdot})].
\end{align*}
Similarly, under the additional assumption
\eqref{eq:weighted-covariance-early}, we obtain from
\eqref{eq:weighted-Pf-commutator-early}
\begin{align*}
a_R(v_{>\Lambda})
=
i\sum_{j=1}^3[P_{f,j},a_R(w_{\Lambda,j})].
\end{align*}
Using the elementary inequality
\begin{align*}
|\ip{u}{[A,B]u}|
\leq
\|Au\|\bigl(\|Bu\|+\|B^*u\|\bigr)
\end{align*}
for self-adjoint $A$, the estimates \eqref{eq:tail-bound-full}
and \eqref{eq:tail-bound} follow directly from
\eqref{eq:full-creation-bounds}, \eqref{eq:creation-bounds}
and \eqref{eq:divergence}.

The low-frequency part is estimated directly by
\eqref{eq:full-creation-bounds} and \eqref{eq:creation-bounds},
using $\|v_{\leq 1}\|_2\leq C$. Combining these estimates with
the corresponding tail bounds at $\Lambda=1$ proves
\eqref{eq:weighted-bound-full} and \eqref{eq:weighted-bound}.
\end{proof}

\section{IMS formula and exterior gap estimates}
\label{app:configuration-ims}

We first state and prove an IMS-type localization estimate that applies to both the phonon-number and the empirical-density cutoffs. Since the interaction couples neighboring phonon-number sectors, the localization error can be controlled in terms of the increments of the localization functions upon adding a single phonon.

\begin{lemma}\label{lem:configuration-ims}
Let $\ell_{i,n}:\R^{3n}\to\R$, $i=1,2$, be symmetric measurable functions satisfying
\begin{align}\label{eq:partition:ell}
\ell_{1,n}(Y)^2+\ell_{2,n}(Y)^2=1
\end{align}
and, for some $\kappa\geq0$,
\begin{align}\label{eq:cutoff-increment}
\sum_{i=1}^2\left|\ell_{i,n+1}(Y,y)-\ell_{i,n}(Y)\right|^2\leq\kappa
\end{align}
for every $n\geq0$ and almost every $(Y,y)$. Denote by $L_i$ on $\F$ and $\mathcal L_i$ on $\mathcal H$ the corresponding multiplication operators,
\begin{align}\label{eq:cutoff-operators}
(L_i u)_n(Y)=\ell_{i,n}(Y)u_n(Y),\qquad
(\mathcal L_i\Psi)_n(x,Y)=\ell_{i,n}(Y)\Psi_n(x,Y).
\end{align}
Then, for every $\Psi\in\mathcal Q(H_\alpha)$ and all $\alpha\ge1$, we have
\begin{align}\label{eq:ims-full}
\left|\sum_{i=1}^2\ip{\mathcal L_i\Psi}{H_\alpha\mathcal L_i\Psi}-\ip{\Psi}{H_\alpha\Psi}\right|
\leq C\kappa\left(\|\nabla_x\Psi\|^2+\alpha^{-2}\|N^{1/2}\Psi\|^2+\|\Psi\|^2\right).
\end{align}
If, in addition, the localization functions are invariant under simultaneous translations, i.e.,
\begin{align}
\ell_{i,n}(Y+a)=\ell_{i,n}(Y)
\end{align}
for all $a\in\R^3$, then, for every $u\in\mathcal Q(H_\alpha(0))$ and all $\alpha\ge1$, we have
\begin{align}\label{eq:ims}
\left|\sum_{i=1}^2\ip{L_i u}{H_\alpha(0)L_i u}-\ip{u}{H_\alpha(0)u}\right|
\leq C\kappa\left(\|P_fu\|^2+\alpha^{-2}\|N^{1/2}u\|^2+\|u\|^2\right).
\end{align}
\end{lemma}

\begin{proof}
Since the operators $\mathcal L_i$ commute with both the electron kinetic energy and the number operator, the localization error arises solely from the interaction. Using the weighted annihilation operators introduced in Appendix~\ref{app:weighted-maps}, we obtain
\begin{align}
\sum_{i=1}^2\ip{\mathcal L_i\Psi}{\Phi(v_x)\mathcal L_i\Psi}-\ip{\Psi}{\Phi(v_x)\Psi}
&=2\Rea\ip{\Psi}{\mathfrak a_R(v_\cdot)\Psi},
\end{align}
where, by \eqref{eq:partition:ell}, the weights $R_n$ are given by
\begin{align}
R_n(Y,y)
&=\sum_{i=1}^2\ell_{i,n}(Y)\ell_{i,n+1}(Y,y)-1 =-\frac12\sum_{i=1}^2\left|\ell_{i,n+1}(Y,y)-\ell_{i,n}(Y)\right|^2.
\end{align}
In particular, $\sup_n\|R_n\|_\infty\leq\kappa/2$ by \eqref{eq:cutoff-increment}. Applying Lemma~\ref{lem:weighted}, we obtain
\begin{align}
\alpha^{-1}\left|\ip{\Psi}{\mathfrak a_R(v_\cdot)\Psi}\right|
&\leq C\kappa\alpha^{-1}\|(N+1)^{1/2}\Psi\|\bigl(\|\nabla_x\Psi\|+\|\Psi\|\bigr)\\
&\leq C\kappa\left(\|\nabla_x\Psi\|^2+\alpha^{-2}\|N^{1/2}\Psi\|^2+\|\Psi\|^2\right),
\end{align}
where in the second inequality we used $2ab\leq a^2+b^2$ and $\alpha\geq1$. This proves \eqref{eq:ims-full}.

Under the additional assumption of translation invariance, the operators $L_i$ commute with $P_f$ and the weights $R_n$ satisfy \eqref{eq:weighted-covariance-early}. Hence the same argument, using the fiber estimate in Lemma~\ref{lem:weighted}, proves \eqref{eq:ims}.
\end{proof}

We next establish a general consequence of the IMS estimate in the presence of an exterior spectral gap. It provides simultaneous control of the mass lost under localization and the energy of the normalized localized state.

\begin{lemma}\label{lem:gap-localization}
Let $T$ be a lower-bounded self-adjoint operator and let $X$ and $Y$ be bounded self-adjoint operators preserving the form domain $\mathcal Q(T)$ and satisfying $ X^2 + Y^2 = 1 $. Suppose that further $T\geq E-a$ and that a normalized vector $u\in\mathcal Q(T)$ satisfies
\begin{align}
\ip{u}{Tu}&\leq E+d,\\
\ip{Yu}{TYu}&\geq (E+g)\norm{Yu}^2,\\
\ip{Xu}{TXu}+\ip{Yu}{TYu}&\leq\ip{u}{Tu}+\varepsilon,
\end{align}
for some $a,d,\varepsilon\geq0$ and $g>d$. Then
\begin{align}\label{eq:abstract-localized-mass}
\norm{Yu}^2\leq\frac{a+d+\varepsilon}{g+a}.
\end{align}
If $d+\varepsilon<g$, then $Xu\neq0$ and
\begin{align}\label{eq:abstract-localized-energy}
\frac{\ip{Xu}{TXu}}{\norm{Xu}^2}\leq\ip{u}{Tu}+\varepsilon.
\end{align}
In particular, if the assumptions hold uniformly on the unit sphere of a trial space with $d+\varepsilon<g$, then $X$ is injective on that space.
\end{lemma}

\begin{proof}
Combining the lower bound $T\geq E-a$ with the three assumptions on $u$ and using $\norm{Xu}^2+\norm{Yu}^2=1$, we obtain
\begin{align}
E-a+(g+a)\norm{Yu}^2
\leq\ip{Xu}{TXu}+\ip{Yu}{TYu}
\leq E+d+\varepsilon,
\end{align}
which proves \eqref{eq:abstract-localized-mass}.

If $d+\varepsilon<g$, then \eqref{eq:abstract-localized-mass} implies $\norm{Yu}^2<1$ and hence $Xu\neq0$. Moreover, since $\ip{u}{Tu}+\varepsilon<E+g$, we have
\begin{align}
\ip{Xu}{TXu}
&\leq\ip{u}{Tu}+\varepsilon-(E+g)\norm{Yu}^2\notag\\
&\leq\bigl(\ip{u}{Tu}+\varepsilon\bigr)\bigl(1-\norm{Yu}^2\bigr) = \bigl(\ip{u}{Tu}+\varepsilon\bigr)\norm{Xu}^2,
\end{align}
which proves \eqref{eq:abstract-localized-energy}. The injectivity statement follows immediately.
\end{proof}

\section{Separating measures via finite-body kernels}
\label{app:finite-body-detection}

The next lemma is used in Section~\ref{subsec:orbit-concentration} to pass from control of translation-invariant finite-body observables to concentration near the Pekar manifold. It shows that a single observable suffices to distinguish a reference probability measure from all probability measures whose bounded--Lipschitz distance from its translation orbit exceeds a fixed threshold.

\begin{lemma}\label{lem:finite-body-detection}
Let $\nu_*$ be a probability measure on $\R^3$, and for $q\in\R^3$ set $\nu_*^q=\tau_q\nu_*$. For every $t>0$ there exist an integer $k\geq1$, a bounded real translation-invariant kernel $
F \in C_b\bigl((\R^3)^k\bigr)$, and a constant $c_t>0$ such that every probability measure $\nu$ satisfying
\begin{align}
\inf_{q\in\R^3}\norm{\nu-\nu_*^q}_{\BL}&>t
\end{align}
obeys
\begin{align}\label{eq:finite-body-detection}
\abs{\mathfrak G_F(\nu)-\mathfrak G_F(\nu_*)}
&\geq c_t.
\end{align}
\end{lemma}

\begin{proof}
We fix $t>0$ and choose a nonnegative $h\in C_c^\infty(\R^3)$ with $\int h=1$ and $\operatorname{supp}h\subset B_{t/8}(0)$. We further choose $R>0$ such that $\int_{B_R^c}h*\nu_*<t/8$. For a probability measure $\nu$, we define
\begin{align}
\Delta(\nu)&=\inf_{q\in\R^3}\norm{h*\nu-h*\nu_*^q}_2.
\end{align}
Since $h*\nu$ and $h*\nu_*^q$ are nonnegative and both have mass one, we have
\begin{align}
\int_{B_R(q)^c}h*\nu
&\leq\int_{B_R^c}h*\nu_*+\int_{B_R(q)}|h*\nu-h*\nu_*^q|.
\end{align}
Consequently, for every $q\in\R^3$,
\begin{align}
\norm{h*\nu-h*\nu_*^q}_1
&\leq2\int_{B_R(q)}|h*\nu-h*\nu_*^q|+2\int_{B_R^c}h*\nu_*\notag\\
&\leq2|B_R|^{1/2}\norm{h*\nu-h*\nu_*^q}_2+\frac t4.
\end{align}
Moreover, for every probability measure $\nu$ and every bounded Lipschitz function $g$ with $\norm{g}_\infty+\Lip(g)\leq1$, we have
\begin{align}
\left|\int g(x)(h*\nu)(x)\,\dd x-\int g\,\dd\nu\right|
&\leq\iint |g(y+z)-g(y)|h(z)\,\dd z\,\dd\nu(y)\notag\\
&\leq\int|z|h(z)\,\dd z\leq\frac t8.
\end{align}
Hence, by the triangle inequality,
\begin{align}
\inf_q\norm{\nu-\nu_*^q}_{\BL}
&\leq\frac t2+2|B_R|^{1/2}\Delta(\nu).
\end{align}
In particular, the hypothesis implies $\Delta(\nu)>\eta:=t/(4|B_R|^{1/2})$.

For an integer $k\geq1$, define
\begin{align}
F(x_1,\ldots,x_k)
&=\inf_q\left\|
\frac1k\sum_{i=1}^k h(\,\cdot-x_i)-h*\nu_*^q\right\|_2^2.
\end{align}
This kernel is real, symmetric, invariant under simultaneous translations, and bounded by $4\norm{h}_2^2$. Its continuity follows from the continuity of translations in $L^2$ and the Lipschitz continuity of the distance to a fixed subset of $L^2$.

Let $X_1,\ldots,X_k$ be independent random variables with common law $\nu$, and denote their empirical measure by $\nu^{(k)}=k^{-1}\sum_{i=1}^k\delta_{X_i}$. Writing $\mathbb E_\nu$ for expectation with respect to these variables, the variance identity gives
\begin{align}
\mathbb E_\nu\norm{h*(\nu^{(k)}-\nu)}_2^2
&=\frac{\norm{h}_2^2-\norm{h*\nu}_2^2}{k}
\leq\frac{\norm{h}_2^2}{k}=:e_k.
\end{align}
By the triangle inequality, we have
$\Delta(\nu)\leq\Delta(\nu^{(k)})+\norm{h*(\nu^{(k)}-\nu)}_2$.
Squaring and taking expectations thus gives
\begin{align}
\mathfrak G_F(\nu)
&=\mathbb E_\nu[\Delta(\nu^{(k)})^2]
\geq\frac12\Delta(\nu)^2-e_k.
\end{align}
For $\nu=\nu_*$, choosing $q=0$ leads to $\mathfrak G_F(\nu_*)\leq e_k$. Now choose $k\geq8\norm{h}_2^2/\eta^2$. Then every $\nu$ satisfying the hypothesis obeys
\begin{align}
\mathfrak G_F(\nu)-\mathfrak G_F(\nu_*)
&\geq\frac{\eta^2}{2}-2e_k\geq\frac{\eta^2}{4}.
\end{align}
This proves the lemma with $c_t=\eta^2/4$.
\end{proof}

We now extend the preceding statement to finite positive measures.

\begin{corollary}\label{cor:finite-measure-detection}
Let $\rho_*$ be a nonzero finite positive measure on $\R^3$ and set $m=\rho_*(\R^3)$. For every $\delta>0$, there exist an integer $k\geq1$, a bounded continuous real translation-invariant kernel $F:(\R^3)^k\to\R$, and $c_\delta>0$ such that every finite positive measure $\rho$ with $\inf_q\norm{\rho-\tau_q\rho_*}_{\BL}>\delta$ satisfies
\begin{align}
\max\left\{\abs{\rho(\R^3)-m},
\abs{\mathfrak G_F(\rho)-\mathfrak G_F(\rho_*)}\right\}
&\geq c_\delta.
\end{align}
\end{corollary}

\begin{proof}
Set $\nu_*=\rho_*/m$. Apply Lemma~\ref{lem:finite-body-detection} with $t=\delta/(2m)$, and denote the corresponding kernel by $F$, its degree by $k$, and its separation constant by $c>0$.

We then write $M=\rho(\R^3)$ and choose $0<\eta<\min\{m/2,\delta/2\}$, to be fixed below. If $|M-m|\geq\eta$, the mass observable gives the required separation. Otherwise, define $\nu=\rho/M$. Since
\begin{align}
\inf_q\norm{\rho-\tau_q\rho_*}_{\BL}
&\leq |M-m|+m\inf_q\norm{\nu-\tau_q\nu_*}_{\BL},
\end{align}
the hypothesis implies $\inf_q\norm{\nu-\tau_q\nu_*}_{\BL}>\delta/(2m)$, and hence $|\mathfrak G_F(\nu)-\mathfrak G_F(\nu_*)|\geq c$. Consequently,
\begin{align}
|\mathfrak G_F(\rho)-\mathfrak G_F(\rho_*)|
&\geq M^kc-|M^k-m^k|\,|\mathfrak G_F(\nu_*)| \geq(m/2)^kc-C\eta,
\end{align}
where $C$ is independent of $\eta<m/2$. We choose $\eta$ small enough so that the last expression is at least $\frac12(m/2)^kc$, and then set $c_\delta=\min\{\eta,\frac12(m/2)^kc\}$.
\end{proof}

\section{The Lean formalization}\label{app:lean}

In this appendix, we describe the Lean~4 formalization of Theorem~\ref{thm:main}. We briefly explain the definitions entering the formal statement and how they correspond to the mathematical objects in the paper. The source files and verification instructions are available in the repository
\begin{center}
\url{https://github.com/PolaronFormalization/Lower-bounds-excitation-spectrum}.
\end{center}
The Lean command
\begin{center}
\texttt{\#print axioms ExcitationLowerBound.excitation\_lower\_bound}
\end{center}
lists all axioms on which the proof of the main theorem depends. The verification compiles every source module and audits every declaration, permitting only the three standard foundational axioms \texttt{propext}, \texttt{Classical.choice}, and \texttt{Quot.sound}. The verification is also run automatically through GitHub Actions. Instructions for running it locally are given in the README of the repository.

A Lean~4 formalization of the $P$-dependent upper bounds on the min-max values obtained in \cite{MS}, which for zero total momentum reduce to \eqref{eq:upper}, is available in the repository
\begin{center}
\url{https://github.com/PolaronFormalization/Upper-bounds-excitation-spectrum}.
\end{center}
Detailed accounts of both formalizations can be found in the README files.

\definecolor{leankeyword}{RGB}{25,75,145}
\newcommand{\leankw}[1]{\textcolor{leankeyword}{\textbf{#1}}}
\definecolor{leansymbol}{RGB}{158,78,25}
\newcommand{\leansym}[1]{\textcolor{leansymbol}{#1}}
\definecolor{leanbracket}{RGB}{180,70,140}
\newcommand{\leanbr}[1]{\textcolor{leanbracket}{#1}}

\definecolor{leanbackground}{RGB}{243,244,246}
\newtcolorbox{leanexcerpt}{
  colback=leanbackground,colframe=leanbackground,
  boxrule=0pt,arc=2pt,outer arc=2pt,
  boxsep=0pt,left=7pt,right=7pt,top=6pt,bottom=6pt,
  before skip=9pt,after skip=9pt,
  fontupper=\small\ttfamily\raggedright
}

\subsection{From the checked theorem to its mathematical meaning}

When evaluating a formalized proof, it is important to distinguish two aspects.

First, the Lean kernel checks that the proof establishes the stated formal proposition. Assuming the correctness of the kernel and the validity of the underlying axioms, a successfully checked proof establishes the formal statement without the need to examine the individual proof steps. In the present formalization, the main theorem is verified without \texttt{sorry} (a placeholder for a missing proof) and relies only on the foundational axioms \texttt{propext}, \texttt{Classical.choice}, and \texttt{Quot.sound}.

Second, one must verify that the formal statement accurately represents the intended mathematical theorem. In particular, the definitions entering the formal statement must correspond to the mathematical objects considered in the paper. These include the min-max values of the fiber Hamiltonian, the Pekar energy, the Bogoliubov correction to the ground-state energy and the internal excitation energies. We address this  second aspect briefly in the following section.

\subsection{The main theorem in Lean}\label{sec:lean-target}

The main theorem is stated in the file  \path{ExcitationLowerBound/Main.lean}. With the proof omitted, the declaration reads\footnote{The Lean excerpts are typeset with mathematical symbols and line breaks for readability. The notation \texttt{(x : T)} introduces a variable \texttt{x} of type \texttt{T}. The keywords \texttt{def} and \texttt{theorem} introduce definitions and proved statements, respectively. In the definitions below, we omit namespace prefixes.}
\vspace{1.5mm}
\begin{leanexcerpt}
\leankw{open} StrongCoupling.Hamiltonian StrongCoupling.MinMax\\
\leankw{namespace} ExcitationLowerBound\\[.5em]
\leankw{theorem} excitation\_lower\_bound \leansym{:}\\
\hspace*{1em}\leansym{$\exists$} C A : $\R$, 0 < C \leansym{$\wedge$} 1 $\le$ A \leansym{$\wedge$} \leansym{$\forall$} n : $\mathbb N$, 1 $\le$ n \leansym{$\to$}\\
\hspace*{2em}\leansym{$\forall$} ($\alpha$ : $\R$) (h$\alpha$ : 0 < $\alpha$), A $\le$ $\alpha$ \leansym{$\to$}\\
\hspace*{3em}StrongCoupling.Pekar.massEnergy 1 + $\alpha$ \textasciicircum{} (-2 : $\R$) *\\
\hspace*{4em}(StrongCoupling.Pekar.bogoliubovCorrection +\\
\hspace*{5em}StrongCoupling.Bogoliubov.occupationLevel (n - 1)) -\\
\hspace*{3em}C * $\alpha$ \textasciicircum{} (-2 - (1 / 58 : $\R$)) $\le$ fiberLevel $\alpha$ h$\alpha$ 0 n
\end{leanexcerpt}
\vspace{2mm}

\noindent Here \texttt{A} corresponds to $\alpha_0$ in Theorem \ref{thm:main}. The argument \texttt{h$\alpha$} supplies the condition $\alpha>0$, which is required in the definition of \texttt{fiberLevel}.   Below, we briefly discuss the declarations used in the theorem. A detailed guide to reading the Lean files is provided in the \href{https://github.com/PolaronFormalization/Lower-bounds-excitation-spectrum\#the-main-theorem-in-lean}{README} of the repository.

\begin{table}[t!]
\centering
\small
\renewcommand{\arraystretch}{1.24}
\begin{tabular*}{\linewidth}{@{\extracolsep{\fill}}lll@{}}
\toprule
\textbf{Quantity} & \textbf{Expression in Lean} & \textbf{Meaning in the paper}\\
\midrule
$\mu_n(H_\alpha(0))$ & \texttt{fiberLevel $\alpha$ h$\alpha$ 0 n} & $n$th min-max value\\
$e^{\rm Pek}$ & \texttt{massEnergy 1} & Pekar energy \eqref{eq:Pekar:energy}\\
$c_{\rm Bog}$ & \texttt{bogoliubovCorrection} & Bogoliubov correction \eqref{eq:constants} \\
$\Lambda_n$ & \texttt{occupationLevel (n - 1)} & Internal levels \eqref{eq:excitation-levels}\\
\bottomrule
\end{tabular*}

\medskip
\begin{tabular*}{\linewidth}{@{\extracolsep{\fill}}lll@{}}
\toprule
\textbf{Result in the paper} & \textbf{Mathematical content} & \textbf{Lean declaration}\\
\midrule
Lemma~\ref{lem:pekar-hessian} & Kernel of the Hessian & \texttt{hessian\_kernel\_eq\_translationSpace}\\
Corollary~\ref{cor:fiber-orbit} & Fiber concentration & \texttt{quantitativeFiberOrbitConcentration}\\
Proposition~\ref{prop:quadratic-levels} & Min-max values of $\mathbb B_0$ & \texttt{quadratic\_levels}\\
Proposition~\ref{prop:sharp-lift} & Cost of the Gaussian lift & \texttt{sharpGaussianLiftBound}\\
\bottomrule
\end{tabular*}
\caption{Expressions entering the theorem declaration \texttt{excitation\_lower\_bound} and selected Lean declarations corresponding to some of the results in the paper.}
\label{tab:lean-declarations}
\end{table}

\medskip\noindent\textbf{The fiber Hamiltonian and its min-max values.}
The declaration \texttt{fiberForm} denotes the quadratic form of the fiber Hamiltonian \eqref{def:fiber:Ham}. In \path{StrongCoupling/Hamiltonian/Fiber.lean}, the min-max values are defined by
\begin{leanexcerpt}
\leankw{def} fiberLevel (n : $\mathbb N$) : $\R$ := embeddedValue (fiberForm $\alpha$ h$\alpha$ P) n
\end{leanexcerpt}
\noindent Here \texttt{embeddedValue} denotes the $n$th min-max value of the quadratic form. Thus, \texttt{fiberLevel $\alpha$ h$\alpha$ 0 n} corresponds to $\mu_n(H_\alpha(0))$.

\medskip\noindent\textbf{The Pekar energy.}
In \path{StrongCoupling/Classical/Functional/Basic.lean}, the Pekar energy at prescribed mass $m$ is defined by
\begin{leanexcerpt}
\leankw{def} massEnergy (m : $\R$) : $\R$ :=\\
\hspace*{1em}sInf (electronEnergy '' \{u : WeakSpace 1 | $\|$u.val (MultiIndex.zero 1)$\|$ \textasciicircum{} 2 = m\})
\end{leanexcerpt}
\noindent Here \texttt{WeakSpace 1} denotes the Sobolev space $H^1(\R^3)$, and \texttt{electronEnergy} is the Pekar functional in the electron variable. The constraint in the definition of \texttt{massEnergy} corresponds to $\norm{u}_2^2=m$. Thus, \texttt{massEnergy 1} denotes the infimum of the Pekar functional over normalized electron wave functions. The identification of this infimum with $e^{\rm Pek}$ as defined in \eqref{eq:Pekar:energy} is established in \texttt{sInf\_fieldEnergy}.

\medskip\noindent\textbf{The Bogoliubov correction.}
In \path{StrongCoupling/Classical/Hessian/Trace.lean}, the Bogoliubov correction $c_{\rm Bog}$ from \eqref{eq:constants} is defined by
\begin{leanexcerpt}
\leankw{def} bogoliubovCorrection : $\R$ :=\\
\hspace*{1em}-(1/2 : $\R$) * ((ContinuousLinearMap.id $\mathbb C$ \_ -\\
\hspace*{3em}complexHessianSquareRoot).orthonormalTrace).toReal
\end{leanexcerpt}
\noindent Here \texttt{ContinuousLinearMap.id} denotes the identity operator, \texttt{complexHessianSquareRoot} corresponds to $\sqrt{I-K}$, and \texttt{orthonormalTrace} denotes the trace on the entire one-particle space $L^2(\R^3;\mathbb C)$, including the three translational zero modes of $I-K$. The finiteness of the trace of $I-\sqrt{I-K}$ is established in \texttt{response\_and\_defect\_traces\_finite}.

\medskip\noindent\textbf{The internal excitation energies.}
The declaration \texttt{occupationLevel (n - 1)} represents the internal excitation energy $\Lambda_n$ defined in \eqref{eq:excitation-levels}. The relevant definitions in \path{StrongCoupling/Bogoliubov/Occupations.lean} are
\begin{leanexcerpt}
\leankw{def} occupationEnergy (m : Occupation) : $\R$ :=\\
\hspace*{1em}m.sum (fun j k => internalModeFrequency j * k)\\[.5em]
\leankw{def} occupationLevel (n : $\mathbb N$) : $\R$ :=\\
\hspace*{1em}occupationEnergy (orderedOccupation n)
\end{leanexcerpt}
\noindent Here \texttt{Occupation} denotes the type of finitely supported sequences of occupation numbers, and \texttt{internalModeFrequency j} corresponds to the eigenvalue $\nu_{j+1}$ of $S_{\rm int}$ in \eqref{eq:internal-space}. The theorem \texttt{orderedOccupationLevels\_spec} establishes that \texttt{orderedOccupation} enumerates all occupations of energy below  one, in nondecreasing order of their energies. The shift in the index accounts for the fact that the enumeration in Lean starts at zero, with \texttt{occupationLevel 0} corresponding to the vacuum.

\end{spacing}

\end{document}